\documentclass[11pt,a4paper]{article}
\usepackage[T1]{fontenc}
\usepackage{lmodern,amsmath,amssymb,amsthm,mathtools,mathrsfs}
\usepackage[margin=25mm]{geometry}
\usepackage{enumitem,microtype,booktabs}
\usepackage[hidelinks,bookmarksnumbered,bookmarksopen=false,
  pdfauthor={Wenzhe Yang},
  pdftitle={Are visible singularities in stellar collapse driven by matter?}]{hyperref}
\setlist[enumerate]{leftmargin=1.95em,label=\textup{(\roman*)},itemsep=2pt,topsep=3pt}
\setlist[itemize]{leftmargin=1.55em,itemsep=2pt,topsep=3pt}
\numberwithin{equation}{section}
\newtheorem{theorem}{Theorem}[section]
\newtheorem{lemma}[theorem]{Lemma}
\newtheorem{proposition}[theorem]{Proposition}
\newtheorem{corollary}[theorem]{Corollary}
\theoremstyle{definition}
\newtheorem{definition}{Definition}
\newtheorem{conjecture}{Conjecture}
\newtheorem*{hypothesis}{Strip hypothesis}

\newcommand{\sub}[1]{\subsubsection*{#1}}
\newcommand{\lead}[1]{\par\smallskip\noindent\textbf{#1}\enspace}
\newcommand{\Iplus}{\mathscr I^+}
\newcommand{\EE}{\mathcal E}
\newcommand{\D}{\mathcal D}
\newcommand{\OO}{\mathcal O}
\newcommand{\M}{\mathcal M}
\newcommand{\RR}{\mathbb R}
\newcommand{\Rm}{\mathrm{Rm}}
\newcommand{\Ric}{\operatorname{Ric}}
\newcommand{\loc}{\mathrm{loc}}
\newcommand{\dd}{\mathrm d}
\newcommand{\bx}{\mathbf x}
\newcommand{\dv}{\operatorname{div}}
\newcommand{\mink}{\mathsf m}
\newcommand{\pa}{\partial}
\newcommand{\HH}{\mathcal H}
\newcommand{\Q}{\mathcal Q}
\newcommand{\aav}[1]{\left\langle #1\right\rangle}
\newcommand{\G}{\mathsf G}
\newcommand{\Stress}{\mathsf{T}}
\newcommand{\arxiv}[1]{\href{https://arxiv.org/abs/#1}{\mbox{arXiv:#1}}}
\allowdisplaybreaks[1]

\title{Are visible singularities in stellar collapse\\driven by matter?}
\author{Wenzhe Yang\\[4pt]
  \small Sang Shu Wa Dong Zhuang, Lincheng, Hebei, China, 054300\\
  \small\href{mailto:wenzheyang87@gmail.com}{\texttt{wenzheyang87@gmail.com}}\\
  \small\href{https://orcid.org/0000-0002-2456-7453}{ORCID 0000-0002-2456-7453}}
\date{}

\begin{document}
\maketitle

\begin{abstract}
We prove a sharp density inversion theorem for the spherically
symmetric Einstein--Euler equations. Let $D$ be the remaining
proper time at the center and $\rho_c>0$ the central energy
density. Assume $C^2$ regularity near the center and a smooth
barotropic law with $0\le p\le\rho$ and $0<p'(\rho)\le1$ for $\rho>0$.
If $\rho_c$ is unbounded as $D\downarrow0$ and
$\liminf_{D\downarrow0}D^2\rho_c<1/(24\pi)$, then the
density has a strict local minimum at the center on arbitrarily
late slices orthogonal to the flow. Spatially flat Friedmann
collapse with $p=\rho$ attains the threshold.

Consider the cold law $\rho=n+b_0n^2$, $p=b_0n^2$, where $n$
is the particle density and $b_0>0$. Suppose all sufficiently late
outgoing null cones from the center form a regular strip and reach
future null infinity by a common finite Bondi time. Then
$\liminf D^2\rho_c=0$. On the open past cone, the rescaled metric
in radar coordinates converges locally uniformly to the Minkowski
metric. The rescaled curvature in the fluid frame tends to zero
in spacetime $L^q_{\mathrm{loc}}$ for $1\le q<2$.

For a class of asymptotically stiff fluids, we characterize the
central density histories that yield a strong profile. Every
sequence $D_j\downarrow0$ then admits a subsequence along which
the rescaled metric converges in $C^2_{\mathrm{loc}}$ to the
Minkowski metric. Along the same subsequence, the normalized
fluid fields converge in $C^1_{\mathrm{loc}}$ to an Euler flow
whose central density diverges as the rescaled proper time
approaches one. In this regime the density exceeds $\rho_c$ by
a fixed proportion throughout an annulus of radius comparable
to $D$. The times at which this occurs have positive lower
density in logarithmic time.
\end{abstract}
\setlength{\belowdisplayshortskip}{5pt plus 2pt minus 2pt}
\setlength{\abovedisplayskip}{7pt plus 2pt minus 4pt}
\setlength{\belowdisplayskip}{7pt plus 2pt minus 4pt}

\section*{Introduction}
\phantomsection
\addcontentsline{toc}{section}{Introduction}

Suppose light from a collapsing star reaches future null infinity
by a fixed retarded time even as the curvature at emission diverges.
How much of the final compression is due to gravity?

For freely falling particles initially at rest in the fluid frame,
geodesic deviation gives a mean inward acceleration per unit
separation of $\Ric(V,V)/3=4\pi(\rho+3p)/3$ in geometric units.
Here $V$ is the fluid four-velocity, $\rho$ the rest-frame energy
density and $p$ the pressure. The Weyl contribution averages to
zero over spatial directions. For $0\le p\le\rho$, the Ricci
focusing time is of order $\rho^{-1/2}$.

Follow a fluid element whose density diverges as its proper
time $s$ approaches $T<\infty$. Write $D=T-s$. If $D\sqrt\rho\to0$,
the remaining lifetime is negligible compared with the Ricci focusing
time. Now measure length and time in units of $D$ and density in
units of $\rho(s)$. Can the geometry approach a flat limit in
which the fluid becomes singular one unit of proper time later?
This is the idea behind \emph{matter-driven collapse at leading order}.

\begin{conjecture}[Matter-driven stellar collapse]\label{conj}
Fix a barotropic law as in Section~\ref{sec:conj} with
$p'(\rho)\to\kappa\in(0,1]$ as $\rho\to\infty$, and fix a marked
isolated stationary star $\bar\D$ for this law. For each integer
$k\ge4$ there exists $\delta_0>0$ such that in every maximal
globally hyperbolic classical development of data in
$\mathcal S(\{\bar\D\},k,\delta_0)$ (Definition~\ref{def:star}),
every visible curvature endpoint is matter-driven in the sense
of Definitions~\ref{def:visible} and~\ref{def:profile}.
\end{conjecture}

Conjecture~\ref{conj} requires each visible endpoint to have at
least one material representative with the \emph{strong profile
property} of Definition~\ref{def:profile}. It assumes no symmetry.
Even in a spherical star, the conjecture does not specify which
fluid worldline represents the endpoint.

Suppose the central worldline represents the endpoint and has
the strong profile property. Its density $\rho_c$ must tend to
infinity, yet the rescaled Einstein equation forces $D^2\rho_c\to0$
(Proposition~\ref{prop:tests}). With so little time left for
gravity to act, can the pressure gradient continue to oppose
collapse?

Under the local $C^2$ hypotheses of Theorem~\ref{thm:inversion},
the pressure force must repeatedly accelerate neighboring
particles \emph{inward}. On arbitrarily late slices orthogonal to
the flow, the density has a strict local \emph{minimum} at the
center.

Can we prove this prediction without assuming a strong profile?
For the quadratic cold law, we assume that light escapes as
specified by the strip hypothesis of Section~\ref{sec:escape}.
We prove that the central enthalpy is then integrable in proper
time. If $\rho_c$ is unbounded, this bound suffices for density
inversion under the local regularity assumptions above. It also
gives uniform convergence of the rescaled metric on compact
subsets of the open past cone. We then identify the additional
conditions on the central density history that are necessary and
sufficient for a strong profile. None of these spherical results
requires the initial star to be close to equilibrium.

\sub{Relation to weak cosmic censorship}

Wald~\cite[Sec.~2]{Wald} considers nonsingular, asymptotically
flat initial data for Einstein's equations with suitable matter
on a slice $\Sigma\simeq\RR^3\mathbin{\#}K$, where $K$ is a compact
three-manifold. In his formulation, weak cosmic censorship
asserts that for generic data of this kind the maximal Cauchy
development is asymptotically flat at future null infinity
$\Iplus$ and that $\Iplus$ is complete.

Wald leaves the precise meanings of \emph{generic} and
\emph{suitable} open. To distinguish singularities of the matter
equations from those due to gravity, he suggests requiring that
regular initial data for the matter equations always yield
globally regular solutions on any fixed globally hyperbolic
background. He notes that this criterion would exclude fluids
because they can develop shocks or shell crossings.

Conjecture~\ref{conj} asks what happens in the coupled
Einstein--Euler system if a curvature endpoint is visible.
It predicts a flat limit with singular fluid evolution even for
finely tuned data in the stated class. It leaves open whether
visible endpoints occur for generic stellar data and whether
$\Iplus$ is complete.

\sub{What survives the rescaling?}

The density plays two roles in Conjecture~\ref{conj}.
The source in the rescaled Einstein equation depends on
$D^2\rho(s)$. The ratio $\rho(s+D\sigma)/\rho(s)$ records
how much the density changes over a fraction $\sigma$ of the
remaining lifetime. For example, if $\rho(s)\sim C D^{-\beta}$
with $C>0$ and $0<\beta<2$, then
\[
 D^2\rho(s)\longrightarrow0,\qquad
 \frac{\rho(s+D\sigma)}{\rho(s)}
       \longrightarrow(1-\sigma)^{-\beta},
       \qquad 0\le\sigma<1 .
\]
Here $\sim$ denotes asymptotic equivalence. We first let $D\to0$
at fixed $\sigma$. The rescaled source tends to zero at the
reference event, while the limiting density ratio diverges as $\sigma\uparrow1$.
For the slower growth law $\rho(s)\sim C\log^2(D_0/D)$ with
$D_0>0$, the rescaled source again tends to zero, but the ratio tends
to one for every fixed $\sigma<1$. The limiting density along
this trajectory would be constant.

These examples follow a single fluid element. How do we choose
one associated with a visible endpoint? The signals may originate
away from the center or even outside the fluid.
Definition~\ref{def:visible} identifies the endpoint with the
chronological past $P$ of an incomplete causal geodesic along
which curvature is unbounded in a parallel frame. A \emph{material
representative} of $P$ is a future-inextendible fluid worldline
that starts in the interior of the initial star, has chronological
past $P$ and has density tending to infinity in finite proper time.

The conjecture requires one such representative to have the
\emph{strong profile property} (Definition~\ref{def:profile}).
We fix the worldline before choosing the scales. Every sequence
$D_j\downarrow0$ must admit a subsequence along which the rescaled
metric converges in $C^2_{\loc}$ to the Minkowski metric and the
normalized fluid fields converge in $C^1_{\loc}$ on a neighborhood
of the limiting trajectory. At rescaled proper time $\sigma$,
the neighborhood must contain a ball of radius $c_0(1-\sigma)$
centered at the corresponding point of the trajectory, with
$c_0>0$ independent of the sequence.
The limiting flow solves the Euler equations with pressure
equal to $\kappa$ times the energy density.
Its density must diverge along that trajectory as $\sigma\uparrow1$.
Different subsequences may yield different flows.

\sub{Why a strong central profile forces density inversion}

If the central density is unbounded, how small can
$\liminf D^2\rho_c$ be when the pressure gradient always opposes
collapse? We can answer this local question without assuming
that any light signal escapes.

Write $n$ for the particle density and $h=(\rho+p)/n$ for the
specific enthalpy. In spherical symmetry, Euler's equation gives
a local time function $\eta$ whose level sets are orthogonal to
the flow. Along each fluid trajectory $\dd\eta=h\,\dd s$. We say
that \emph{density inversion} occurs if the rest-frame energy
density on some sphere exceeds the central density on the same
level of $\eta$. Kawakami et al.~\cite{KMNT} make a related
comparison using Hubble-normalized densities.

At a regular spherical center, the pressure force vanishes by
symmetry. Its variation across a small material ball determines
whether pressure pushes neighboring particles together or apart.
Write $\ell=n_c^{-1/3}$ for the cube root of the volume per
particle. The central Raychaudhuri equation gives
\[
 \frac{\ddot\ell}{\ell}
 =-\frac{4\pi}{3}(\rho_c+3p_c)
  -\left(\frac{h_{RR}}h\right)_c .
\]
Dots denote derivatives with respect to central proper time, and
$R$ is the areal radius on a level set of $\eta$. Pressure enters
the equation in two ways. Its value contributes to gravitational
attraction. If $h_{RR}>0$ at the center, the pressure increases
with radius nearby and the pressure force points inward.

The following comparison applies to any smooth barotropic law
with $0\le p\le\rho$ and $0<p'(\rho)\le1$ for $\rho>0$.
In spatially flat Friedmann collapse with this law, the remaining
proper time at density $\rho$ is
\[
 H_p(\rho)=\frac1{\sqrt{24\pi}}
       \int_\rho^\infty\frac{\dd z}{(z+p(z))\sqrt z}.
\]
Theorem~\ref{thm:inversion} compares the time left at the center
of the star with this Friedmann time at the same density. For
$C^2$ fields with
$\limsup_{s\uparrow T}\rho_c(s)=\infty$, it gives
\[
 \int^T D\left(\frac{h_{RR}}h\right)_{\!c,+}\dd s<\infty
 \quad\Longrightarrow\quad
 \liminf_{s\uparrow T}\frac{D}{H_p(\rho_c(s))}\ge1 .
\]
The positive part retains only inward pressure focusing. The weight
$D$ measures the time left for this acceleration to affect
displacement. The comparison allows repeated expansion and
contraction. Spatially flat Friedmann collapse attains equality.
Since $p\le\rho$, we have $H_p(\rho)\ge1/\sqrt{24\pi\rho}$.
Hence finiteness of the integral gives
$\liminf D^2\rho_c\ge1/(24\pi)$ whenever $\rho_c$ is unbounded.
If $p/\rho\to\kappa$ at high density, the sharp bound for that
law is $\liminf D^2\rho_c\ge1/[6\pi(1+\kappa)^2]$.

Suppose now that $\rho_c$ is unbounded and
$\liminf D^2\rho_c<1/(24\pi)$. The weighted integral of inward
pressure focusing must diverge, so $h_{RR}>0$ at the center at
arbitrarily late times. Since $h$ increases strictly with density,
the density has a strict local minimum at the center on each
such slice. A strong central profile requires $D^2\rho_c\to0$.
For unbounded $\rho_c$, inversion already follows if
$D^2\rho_c$ stays a fixed amount below the threshold along a
sequence of times approaching $T$.

\sub{What the escape of light implies for the central density}

Consider the cold equation of state
\[
 \rho=n+b_0n^2,\qquad p=b_0n^2,\qquad b_0>0 .
\]
Now $h=1+2b_0n=\sqrt{1+4b_0\rho}$. At the surface $h=1$, so the
fluid clock $\eta$ measures proper time there. In the dense core,
the same change in $\eta$ takes much less proper time.

Assume the \emph{strip hypothesis} of Section~\ref{sec:escape}.
In particular, all sufficiently late outgoing null cones from
the center pass regularly through the same material star and its
Schwarzschild exterior and reach future null infinity by a common
finite Bondi time. The escape condition in Definition~\ref{def:visible}
requires only a sequence of signals. The regular foliation by these
cones is an additional hypothesis.

Along each outgoing light ray, $\eta$ increases from the center
to the surface. We use both families of sound rays to bound
the stellar radius (Theorem~\ref{thm:shell}).
The Schwarzschild metric then bounds the elapsed proper time at
the surface. Comparing the surface clock with the central clock
gives the estimate of Proposition~\ref{prop:clock},
\[
                         \int^T h_c(s)\,\dd s<\infty ,
\]
where the subscript $c$ denotes evaluation at the center.
It follows that $\liminf D^2\rho_c=0$. A positive lower limit
would give $h_c\gtrsim D^{-1}$ near $T$, contradicting the
integral bound. If $\rho_c$ is unbounded and the fields are
$C^2$ near the center, Theorem~\ref{thm:inversion} now gives
a strict local density minimum at the center on arbitrarily
late slices. This argument requires no hypothesis on the
limiting geometry or fluid flow.

\sub{The geometry between two light signals}

The enthalpy estimate still allows high, narrow peaks in
$\rho_c$. Can these peaks focus light enough to prevent the
rescaled geometry from approaching the Minkowski metric?

\begin{figure}[!ht]
\centering
\setlength{\unitlength}{0.95pt}
\begin{picture}(228,151)
\thinlines
\put(67,9){\line(0,1){126}}
\put(67,137){\circle{4}}
\put(60,137){\makebox(0,0)[r]{$1$}}
\put(60,25){\makebox(0,0)[r]{$0$}}
\put(67,25){\circle*{3}}
\put(67,40){\circle*{3}}
\put(67,104){\circle*{3}}
\put(60,40){\makebox(0,0)[r]{$t-x$}}
\put(60,104){\makebox(0,0)[r]{$t+x$}}
\put(60,72){\makebox(0,0)[r]{$t$}}
\put(67,40){\line(1,1){32}}
\put(67,104){\line(1,-1){32}}
\put(67,40){\vector(1,1){19}}
\put(99,72){\vector(-1,1){19}}
\put(99,72){\circle*{4}}
\put(106,72){\makebox(0,0)[l]{$(t,x)$}}
\qbezier[16](67,72)(83,72)(99,72)
\qbezier[52](69,135)(132,72)(195,9)
\put(125,99){\makebox(0,0)[l]{$t+x=1$}}
\put(76,137){\makebox(0,0)[l]{\small limiting endpoint}}
\put(60,12){\makebox(0,0)[r]{\small center}}
\end{picture}
\caption{Radar coordinates in a radial section of the past cone.
The signal is reflected at $(t,x)$ and returns before the
singularity if $t+x<1$.}
\label{fig:radar}
\end{figure}
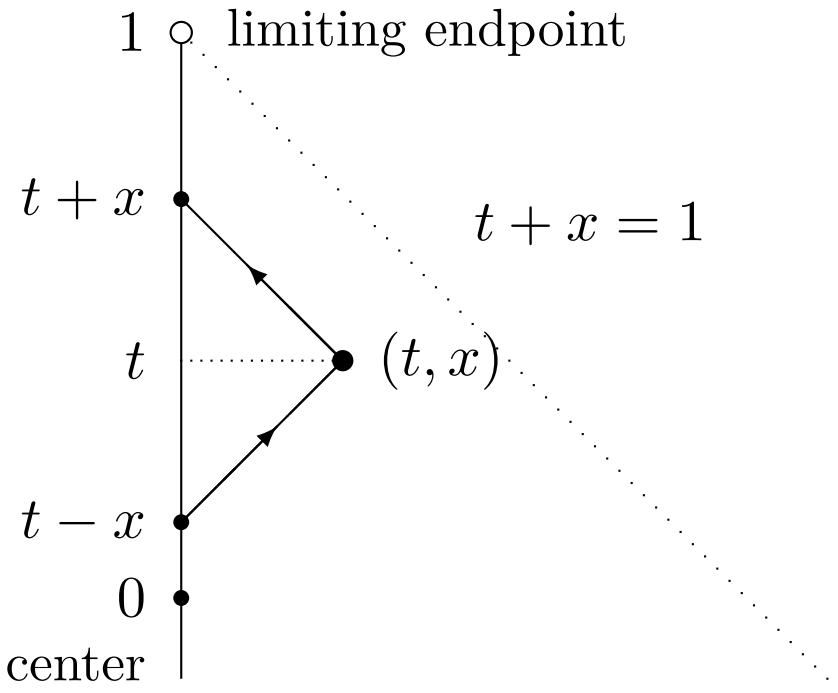

A radial light signal leaves the center at $s_-$, reflects off a
sphere and returns to the center at $s_+$~\cite{Perlick}.
Subtracting $s=T-D$ from the two clock readings and dividing by
$D$ gives $t-x$ and $t+x$, respectively. Here $t$ and $x$ are
the rescaled radar time and distance of the reflection event
(Figure~\ref{fig:radar}).

Radial light rays have slope $\pm1$ by construction. Their slopes
alone determine neither the area of a sphere nor the proper time
elapsed along a worldline at fixed radar distance. In the rescaled
metric
\[
 g_D=\Omega^2(-\dd t^2+\dd x^2)+r^2\dd\omega^2
\]
the area determines the rescaled areal radius $r=R/D$, and the rate
of a clock at fixed radar position determines the conformal factor
$\Omega$. Here $\dd\omega^2$ is the metric on the unit sphere. In
Minkowski spacetime $r=x$ and $\Omega=1$.

For $K$ compactly contained in the open past cone $t+|\bx|<1$,
with $x=|\bx|$, choose $A_K>1$ sufficiently large and set
\[
 I_{D,K}=\int_{T-A_KD}^{T}h_c(s')\,\dd s' .
\]

Integrability of the central enthalpy gives $I_{D,K}\to0$ as
$D\to0$. Under the strip hypothesis, the proof of
Theorem~\ref{thm:weakgeom} yields
\[
 \sup_K\bigl(|\Omega-1|+|r/x-1|+2m/r\bigr)
       \le C_K I_{D,K}^2 \longrightarrow0 ,
\]
where $m$ is the rescaled Misner--Sharp mass~\cite{MS} and the
ratios are extended to the center by continuity. Particle
conservation bounds the amount of matter between the rays, and the
null Einstein equations then control the focusing of the rays. On
each such compact set, the metric converges uniformly and the
spatial $L^1$ norm of the rescaled curvature in the radar frame
tends to zero uniformly in radar time. In the fluid frame we obtain
spacetime $L^q$ decay for $1\le q<2$. These estimates still allow
curvature to concentrate on small sets and hence fall short of the
$C^2$ convergence required by the conjecture.

For the cold law, suppose in addition that $\rho_c\to\infty$
and that $\log n_c$ has a uniform Dini modulus of continuity in
logarithmic time near the endpoint. Theorem~\ref{thm:dini} then
gives $C^2_{\loc}$ convergence of the metric.

\sub{When does a singular fluid profile survive?}

Even with $C^2_{\loc}$ convergence of the metric, we still have
to show that the normalized fluid fields converge along subsequences
and that the limiting density diverges along the central trajectory.
The example of logarithmic growth illustrates the second difficulty.
For a class of asymptotically stiff fluids, we can characterize the
strong profile property in terms of the central density history.
This local criterion requires no visibility assumption.

Each time $D$ is halved, the logarithmic time $y=\log(D_0/D)$
increases by $\log 2$. Let $a(y)=\dd\log n_c/\dd y$ denote the
compression rate in logarithmic time. Suppose that the sound speed
$c$ tends to one and $\dd c/\dd\log n\to0$ at high density.
Under the local geometric and regularity hypotheses of
Theorem~\ref{thm:axis}, the central density tends to infinity and
the central worldline has the strong profile property if and only
if $D^2\rho_c\to0$, $a$ is bounded and uniformly continuous on
some half-line $[y_0,\infty)$, and
\[
             \liminf_{y\to\infty}\int_y^{y+L}a(z)\,\dd z>0
             \quad\text{for some }L>0 .
\]

The integral is the net change in $\log n_c$ over an interval
of length $L$. Together with the bound on $a$, this uniform gain
ensures that the density diverges along the central trajectory
of every limiting flow, even if the fluid sometimes expands.
For the cold law, boundedness of $a$ and the finite enthalpy
integral already give $D^2\rho_c\to0$ (Lemma~\ref{lem:clock}).

The limiting equations explain how to reconstruct the fluid away
from the center. In Minkowski spacetime the potential of a
spherically symmetric stiff fluid satisfies the radial wave
equation~\cite{BCGN}. Its gradient is timelike. Normalize the
potential $\phi$ so that the limiting energy density is
$Z=\phi_t^2-\phi_x^2$ and $\phi_t>0$. At the center, set
$F(t)=\phi_t(t,0)=\sqrt{Z(t,0)}$.
At the reflection event we have
\[
         \phi_t(t,x)=\frac{1}{2x}\int_{t-x}^{t+x}F(z)\,\dd z .
\]
The limits of integration are the rescaled readings of the central
clock. Thus $\phi_t$ at the reflection event is the average of
$\phi_t$ at the center between emission and return.
Section~\ref{sec:proof} justifies this reconstruction for the
coupled equations as the sound cones approach the light cones.

The sharp comparison alone leaves open how far from the center
the density excess extends. Could it be confined to radii much
smaller than $D$? Under the strong profile criterion above,
Theorem~\ref{thm:annular} gives constants $0<\xi_1<\xi_2$
and $c_*>0$. Consider the times at which the density on the
fluid slice through the center exceeds the central value by at
least $c_*\rho_c$ throughout the annulus $\xi_1 D\le R\le\xi_2 D$.
The theorem shows that this set has positive lower density in
logarithmic time. It leaves open whether the density has a local
minimum at the center at those same times.
With $C^2$ regularity near the center, the inward component of
pressure focusing also has a positive lower mean in logarithmic
time (Corollary~\ref{cor:pressuremean}).

\sub{The role of the earlier gravitational field}

In Wald's proposed test, the background metric is prescribed.
In Conjecture~\ref{conj}, the Minkowski metric arises as a limit
of the coupled evolution. Could smooth data in Minkowski spacetime
generate the full spherical stiff-fluid profile on the open past
cone? As
$x\uparrow1-t$ in the averaging formula, the return time approaches
the singular time. Section~\ref{sec:autonomy} shows that the
limiting density and velocity cannot both extend in $C^1$ across
this incoming null boundary. Thus no smooth fluid data on a
neighborhood of the closed unit ball at $t=0$ can generate the
full profile. The incoming wave can retain information about the
earlier gravitational evolution.

The limiting law above is stiff, with $\kappa=1$. For every
linear law $p=\kappa\rho$ with $0<\kappa<1$, Shao, Wei and
Zhang~\cite[Theorem~1.1]{SWZ} construct self-similar implosions
on Minkowski spacetime in three spatial dimensions. Their
solutions are smooth away from the implosion point.

\sub{Does a strong profile select a density exponent?}

For the cold law, two effects determine how accurately a stiff
fluid in flat spacetime can approximate the collapsing fluid.
Increasing $n_c$ at fixed $D$ brings the sound speed closer to the
speed of light, since $1-c^2=1/h$, but increases the gravitational
source $D^2\rho_c$. Under the hypotheses of
Theorem~\ref{thm:response}, fix a radar triangle whose axial
interval contains zero. Assume that every limiting trace is
nonconstant on this interval. At each scale we approximate both
normalized null components of the enthalpy current in the same
radar frame by those of a radial stiff fluid in Minkowski spacetime.
We may choose a different positive $C^1$ trace on the axis at
each scale. The infimum of the uniform error over all such
traces is of order
\[
                         D^2n_c^2+n_c^{-1}
\]
in fixed units, by \eqref{eq:sharpmatch} and \eqref{eq:bestflat}.
The two terms balance at $n_c\asymp D^{-2/3}$, or
$\rho_c\asymp D^{-4/3}$. Among power laws for the energy density,
the exponent $4/3$ gives the fastest decay of the error in this
norm.

The strong profile property alone leaves the exponent undetermined.
For every exponent in $(0,2)$,
Theorem~\ref{thm:tube} constructs a local analytic solution with
a strong profile on an inner portion of the past cone.
It remains open whether these solutions can arise from
regular stellar data and whether light from the core can
escape to infinity.

\sub{Comparison with other collapse models}

The condition $D^2\rho_c\to0$ distinguishes the proposed central
profile from several familiar collapse mechanisms
(Table~\ref{tab:scaling}).
Suppose a one-parameter group of homotheties preserves the central
worldline and its future endpoint. A homothety that multiplies
proper time by $b$ sends $D$ to $bD$ and multiplies the energy
density by $b^{-2}$. Thus $D^2\rho_c$ is constant.
Under discrete self-similarity, $D^2\rho_c$ need only repeat
at successive echoes. Even without self-similarity,
a visible dust focus can have $\rho_c\sim1/(6\pi D^2)$~\cite{CD,OS}.
At a shell crossing in marginally bound dust, neighboring shells
lose their radial separation while their area stays positive.
For a nonzero mass gradient this gives $\rho\sim C D^{-1}$.

\begin{table}[!ht]
\centering
\small
\setlength{\tabcolsep}{3pt}
\renewcommand{\arraystretch}{1.14}
\begin{tabular*}{\linewidth}{@{\extracolsep{\fill}}lcll@{}}
\toprule
Model & $\beta$ & $D^2\rho$ & Setting\\
\midrule
Cold core, $n_c\sim A D^{-2/3}$ & $4/3$ & $\sim b_0 A^2 D^{2/3}$ & Balanced corrections\\
Cold core, $n_c\sim A D^{-\alpha}$ & $2\alpha$ & $\sim b_0 A^2 D^{2-2\alpha}$ & Local solutions, $0<\alpha<1$\\
\addlinespace[3pt]
Dust shell crossing~\cite{YSM,Nolan} & $1$ & $\sim C D$ & Off center, marginally bound\\
Flat homogeneous dust & $2$ & $1/(6\pi)$ & Homogeneous reference\\
Visible dust focus~\cite{CD,OS} & $2$ & $\to1/(6\pi)$ & Finite cloud\\
Counterrotating cluster~\cite{HIN,KHI} & $2$ & $1/(6\pi)$ & Anisotropic stress\\
Self-similar fluid~\cite{OP,GHJ} & $2$ & $C>0$ & Constant sound speed\\
Self-similar scalar field~\cite{Chr,Singh} & $2$ & $k_\varphi^2/2$ & Continuous scaling\\
Scalar field with echoes~\cite{RT,MG} & \textemdash & $P(\log(D_0/D))$ & Discrete scaling\\
\bottomrule
\end{tabular*}
\caption{Energy density as a function of the remaining proper time
$D$. Except at the shell crossing, we evaluate the density at the
center. For a pure power law, $\rho\sim C D^{-\beta}$. The first
two rows use $\rho=n+b_0n^2$ with central particle density $n_c$
(Section~\ref{sec:balance} and Theorem~\ref{thm:tube}).
The positive constants $A$ and $C$ depend on the solution, and
$k_\varphi$ is the logarithmic amplitude in the scalar field
normalization of Appendix~\ref{sec:examples}. In the last row, a
nonconstant periodic factor $P$ precludes a pure power law.
Appendix~\ref{sec:examples} derives the entries for the other
collapse models and distinguishes local from global visibility.}
\label{tab:scaling}
\end{table}

The exponent $\beta$ describes density growth along one worldline.
The critical exponent for black hole mass describes how that mass
varies across a family of initial data~\cite{Chop,GHM}. The
self-similar perfect fluids of Ori and Piran~\cite{OP} and Guo,
Had\v zi\'c and Jang~\cite{GHJ} have constant positive sound speed,
whereas the physical vacuum condition requires the sound speed to
vanish at the stellar surface.

Dust has zero sound speed. Appendix~\ref{sec:zero} rules out a
strong profile at a spherical center even for laws whose sound
speed is positive at every finite positive density but tends to
zero at high density. In the putative dust limit, the ratio
$\rho_c(T-D/2)/\rho_c(T-D)$ would tend to eight. Thus halving
$D$ would asymptotically double $D^2\rho_c$, contradicting its
decay to zero.

\sub{What remains to be proved}

For the cold law, the strip hypothesis rules out a self-similar
core with $\rho_c\sim C D^{-2}$. For $0<\kappa<1$, the enthalpy
grows more slowly with density, and the same rate of collapse is
compatible with $\int^T h_c\,\dd s<\infty$
(Section~\ref{sec:scope}). Numerical work on critical stellar
collapse~\cite{NC} suggests a test of Conjecture~\ref{conj}.
Fix the law, the equilibrium and $k\ge4$. Can data arbitrarily
close to this equilibrium in the sense of Definition~\ref{def:star}
produce a visible self-similar core with $D^2\rho_c$ bounded
away from zero? Such a core would exclude a strong profile
at the center. To refute the conjecture by this mechanism, one
would need a sequence of perturbations tending to zero. Each
would have to produce a visible endpoint admitting no material
representative with a strong profile.

Even for a spherical cold star, we do not know whether arbitrarily
small perturbations of a fixed equilibrium can produce a visible
curvature endpoint. If one occurs, can we deduce the strip
hypothesis from the sequence of signals in
Definition~\ref{def:visible}?

Suppose a strip exists in a globally hyperbolic development
and its first vertex lies in the chronological past $P$ of the
geodesic witnessing visibility. A tail of the geodesic then
lies in the strip, and its Bondi time tends to the limiting
arrival time $q_*$ (Section~\ref{sec:endpoint}).
Theorem~\ref{thm:pp} shows that the enclosed particle number
tends to zero along the geodesic and that the areal radius
has a finite limit. This leaves open whether that limit is zero
and whether $P=I^-(\gamma_c)$, where $\gamma_c$ is
the central worldline.

Why does the choice of worldline matter? Any material
representative of $P$ eventually lies in the strip
(Lemma~\ref{lem:diamonds}). Its shell label is constant there.
If the label were positive, Theorem~\ref{thm:shell}
would bound the density along this worldline. Hence the label
must be zero and the representative must follow the center.
A representative can therefore exist only if $P=I^-(\gamma_c)$
and $\rho_c\to\infty$
(Section~\ref{sec:identify}).

Suppose $P=I^-(\gamma_c)$ and the metric and fluid are $C^2$
near the center. By Theorem~\ref{thm:shared}, there are arbitrarily
late fluid slices on which the density on some sphere exceeds
the central value. The radii of these spheres can be chosen to
tend to zero. This remains true even if $\rho_c$ stays bounded.
In that case there is no material representative, and the theorem
leaves the sign of the central density Hessian undetermined.

What more is needed to establish Conjecture~\ref{conj} at this
endpoint? Assume also that $\gamma_c$ starts in the initial star.
Corollary~\ref{cor:route} characterizes the strong profile
property at the center by two estimates. Since any material
representative must eventually coincide with the center, these
estimates are also necessary and sufficient for $P$ to be
matter-driven.

First, the signed integral of $D^2(h_{RR}/h)_c$ over short
intervals of logarithmic time must tend to zero with the interval
length, uniformly over all sufficiently late starting times.
Inward and outward contributions can cancel in this integral.
The sharp comparison concerns only the positive part. Second,
there must be some $L>0$ such that the central particle density
increases by at least a fixed factor greater than one over every
sufficiently late interval of length $L$. The first estimate
controls rapid changes in compression. The second ensures that
the singularity survives in the limiting flow. Deriving both
estimates from stellar evolution remains open.

\lead{Disclosure of AI assistance.}
The author used OpenAI's ChatGPT to develop and check mathematical
arguments, including the comparison in Theorem~\ref{thm:inversion},
Corollary~\ref{cor:pressuremean} and the obstruction
in Appendix~\ref{sec:zero}. ChatGPT also assisted with symbolic
checks, literature comparisons, drafting, proofreading and
\LaTeX{} preparation. The author is responsible
for the mathematical claims and the final manuscript.

\section{From a regular star to a visible singularity}\label{sec:conj}

We specify the initial stellar data, define visibility from
infinity and describe the limiting flow near a fluid element
approaching a visible endpoint. Only the definition of the initial
data refers to equilibrium.

\subsection{The fluid and the initial star}
We work in $3+1$ dimensions with $G=c_{\rm light}=1$, zero
cosmological constant and signature $(-,+,+,+)$. Write $\mink$
for the Minkowski metric and $\G=\Ric-\tfrac12\operatorname{Scal}\,g$
for the Einstein tensor, with $\Ric$ the Ricci tensor and
$\operatorname{Scal}$ its trace. For an isentropic fluid the
Einstein--Euler equations are
\begin{equation}\label{eq:EE}
 \G[g]=8\pi\Stress,\qquad
 \Stress=(\rho+p)V^\flat\otimes V^\flat+p g,\qquad
 \nabla_a \Stress^{ab}=0,\qquad g(V,V)=-1 .
\end{equation}
Here $\Stress$ is the stress-energy tensor and $\rho$ is the
rest-frame energy density. We write $V$ for the future-directed
fluid four-velocity and $V^\flat=g(V,\cdot)$ for its metric dual.
The pressure $p=p(\rho)$ is smooth for $\rho>0$ and satisfies
$p(0)=0$ and $0\le p\le\rho$. In the fluid interior the squared
sound speed satisfies $0<c^2=p'(\rho)\le1$. To compare the
initial data in Definition~\ref{def:star}, we use $w=c^2$ and
assume that $\rho\mapsto w$ has a smooth inverse on a single branch
covering the densities in the reference star and its perturbations.
The evolution may leave this branch. The local results below use the
thermodynamic variables directly.

For the particle density $n$ and the specific enthalpy $h$, we use
the isentropic identities~\cite{Gour}
\begin{equation}\label{eq:thermo}
 \dd\log n=\frac{\dd\rho}{\rho+p},\qquad
 h=\frac{\rho+p}{n},\qquad
 \dd\log h=\frac{\dd p}{\rho+p}.
\end{equation}
Choosing a unit of particle number fixes the normalizations of $n$
and $h$. Since $1\le\dd\log\rho/\dd\log n=1+p/\rho\le2$, the
particle density $n$ tends to infinity if and only if $\rho$ does.
Projecting $\nabla_a\Stress^{ab}=0$ along $V$ gives particle
conservation, $\dv_g(nV)=0$. The orthogonal projection gives the
acceleration $\nabla_V V=-\nabla_\perp\log h$, where $\nabla_\perp$
is the spatial gradient in the fluid frame.

\begin{definition}[Ordinary star]\label{def:star}
Let $\EE$ be a nonempty family of isolated stationary stars for
this law. Mark each star by fixing a slice and an asymptotic end.
Require the data on the chosen slice to satisfy (i) and (ii)
below. For an integer $k\ge4$ and $\delta>0$, the class
$\mathcal S(\EE,k,\delta)$ consists of data
$\D=(\Sigma,g_\Sigma,K,\Omega_0,w,v)$ satisfying the following conditions.
\begin{enumerate}
\item The initial slice $\Sigma\simeq\RR^3$ is complete, one-ended
and asymptotically flat. The induced metric $g_\Sigma$ and second
fundamental form $K$ satisfy the Einstein constraints with this
fluid source. No closed surface in $\Sigma$ has both future null
expansions everywhere nonpositive. Relative to the future unit
normal $\nu_\Sigma$, the spatial velocity $v$ satisfies
$|v|_{g_\Sigma}<1$ and
$V=(\nu_\Sigma+v)/\sqrt{1-|v|_{g_\Sigma}^2}$.
\item The fluid region $\Omega_0=\{\rho>0\}$ is the interior
of its closure. The closure is diffeomorphic to a closed three-ball.
The stellar surface is smooth and the exterior is vacuum.
The data are smooth up to the surface on each side, with
$g_\Sigma$ at least $C^2$ and $K$ at least $C^1$ across it.
There is no surface layer. At the surface $w=0$ and
$0<-\partial_\nu w<\infty$, where $\nu$ is the outward unit normal
to the surface in $\Sigma$ and the derivative is taken from the interior.
\item The distance to $\EE$ in \eqref{eq:cost} is less than $\delta$.
\end{enumerate}
\end{definition}

With $K=-\tfrac12\mathcal L_{\nu_\Sigma}g_\Sigma$, the constraints are
\[
 \operatorname{Scal}_{g_\Sigma}+(\operatorname{tr}K)^2-|K|^2
 =16\pi\Stress(\nu_\Sigma,\nu_\Sigma),\qquad
 \operatorname{div}K-\dd\operatorname{tr}K=-8\pi\Stress(\nu_\Sigma,\cdot)|_{T\Sigma}.
\]
By condition (ii), $c^2$ vanishes linearly with the distance to the
surface on the fluid side. This is the physical vacuum condition.
For the free-boundary Euler problem on Minkowski spacetime, see Disconzi,
Ifrim and Tataru~\cite{DIT}. We assume separately that the coupled
system admits a classical development.

\sub{Distance from equilibrium}
Stars of equal mass can have very different velocity and density
profiles. We compare all the fields, including the exterior
gravitational field. Bars denote the reference star's data. Fix an
asymptotically Euclidean chart on each marked end. Use the
reference volume radius $L=(3\,\mathrm{Vol}_{\bar g_\Sigma}(\bar\Omega_0)/(4\pi))^{1/3}$
as the length unit for both sets of data. For each diffeomorphism
from the reference slice to $\Sigma$ that matches the fluid domains
and is asymptotic to a Euclidean motion, pull back the fields
$(L^{-2}g_\Sigma,L^{-1}K,w,Lv)$. Write
$(\Delta g_\Sigma,\Delta K,\Delta w,\Delta v)$ for the differences
from the corresponding dimensionless reference fields. Condition
(iii) means
\begin{equation}\label{eq:cost}
\begin{aligned}
  &\inf_{\bar\D\in\EE}d_k(\D,\bar\D)<\delta,\\
  &d_k(\D,\bar\D)=\inf_{\rm maps}\big(
    \|\Delta g_\Sigma\|_{k,-1}+\|\Delta K\|_{k-1,-2}
    +\|\Delta w\|_{C^{k-1}}+\|\Delta v\|_{C^{k-1}}\big).
\end{aligned}
\end{equation}
We compute all norms with the dimensionless reference metric and
its connection $\bar\nabla$. For a smooth nonnegative function $r$
that agrees with the dimensionless coordinate radius near infinity, set
$\|A\|_{m,-q}=\sum_{i=0}^m\sup(1+r)^{q+i}|\bar\nabla^i A|$, taking
derivatives separately on the two sides of the surface. For the
$C^m$ norms we omit the weights and take each supremum over the
closure of the reference fluid region.
The factor $L$ in $Lv$ preserves the speed measured with the
rescaled metric.

We use $d_k$ only to define neighborhoods of a fixed reference
star, so we do not require symmetry in its two arguments. The
infimum allows spatial relabeling, but the marking fixes the slice.
In particular, one cannot move to a later stage of the evolution to
obtain a closer match. The definition allows exterior radiation,
rotation and unstable equilibria. For radial stability along
families of equilibria, see Had\v zi\'c and Lin~\cite{HL}.

\subsection{Visibility and the choice of endpoint}\label{sec:visible}

Consider a maximal globally hyperbolic classical development
$(\M,g,\rho,V)$ of these data with a regular asymptotically flat
end. We assume that the metric is at least $C^1$ everywhere and
$C^2$ away from the material interface, with $C^1$ fluid fields in
the interior. The equations hold pointwise in the fluid and in
vacuum, and there is no surface layer. We do not prescribe a weak
continuation through shocks. Fix a Bondi time coordinate
$u_B$~\cite{MW} on the available portion of future null infinity
$\Iplus$. A limiting cut need not belong to this portion.

A singularity need not be a point of $\M$. Following the causal
boundary approach~\cite{GKP,DR}, we specify an endpoint by the
chronological past of a curve approaching it. We write $x\ll z$ if
a future-directed timelike curve joins $x$ to $z$. Then $I^-(z)$
is the set of all such $x$, and $I^+(x)$ is the set of all such
$z$. We denote the causal future and past by $J^+$ and $J^-$,
respectively, allowing locally Lipschitz causal curves.
We use global hyperbolicity in the form of strong
causality and compactness of causal diamonds~\cite{Samann}. Our
metrics are locally Lipschitz even across the stellar surface. The
push-up property therefore applies~\cite[Cor.~1.17 and
Prop.~1.23]{CG}. In particular, the endpoints of a causal path that
contains a timelike segment are chronologically related.

\begin{definition}[Visible curvature endpoint]\label{def:visible}
Let $\lambda:[0,a_*)\to\M$ be a future-directed, future-inextendible
causal geodesic with $a_*<\infty$. Let $a$ denote proper time in
the timelike case and an affine parameter in the null case.
The chronological past $P=I^-(\lambda)=\bigcup_{0\le a<a_*}I^-(\lambda(a))$
is a \emph{visible curvature endpoint of stellar collapse} if
$P\cap\Omega_0\ne\varnothing$ and there exists a sequence
$a_j\uparrow a_*$ such that
\[
 \big|\Rm(\lambda(a_j))\big|_{\rm pp}\longrightarrow\infty,\qquad
 \lambda(a_j)\ \xrightarrow{\ \text{outgoing light}\ }\ q_j\in\Iplus,
 \qquad\sup_j u_B(q_j)<\infty.
\]
Here $\Rm$ is the Riemann tensor and $|\cdot|_{\rm pp}$ is the
Euclidean norm of its components in a parallel-transported
orthonormal tetrad along $\lambda$. Changing the initial tetrad
transforms the components by a fixed invertible linear map and thus
preserves divergence of the norm. We evaluate curvature only where
it is defined. At an interface we use the common trace if the two
traces agree. Each arrow denotes a future-directed null geodesic
from $\lambda(a_j)$ to $q_j$ at the marked end.
\end{definition}

We impose only an upper bound on the arrival times. The
reception points $q_j$ need not converge, and no ray need
originate at the singularity. The condition
$P\cap\Omega_0\ne\varnothing$ places part of the initial star in
the chronological past of the endpoint. It leaves open what caused
the curvature to diverge. In particular, the emission events need
not lie on a single fluid worldline. They may even lie outside
the fluid.

A \emph{material representative} of $P$ is a future-inextendible
worldline $\gamma$ in the regular fluid interior, starting at
$\gamma(0)\in\Omega_0$ and parametrized by proper time $s$, with
\[
 \dot\gamma=V,\qquad 0\le s<T<\infty,\qquad
 I^-(\gamma)=P,\qquad \rho(\gamma(s))\longrightarrow\infty
 \quad (s\uparrow T).
\]
For each $s<T$, the event $\gamma(s)$ lies in the chronological
past of a later event on the same worldline. Hence $\gamma(s)\in P$.
By the push-up property, $\gamma(s)\ll\lambda(a_j)$ for all
sufficiently large $j$. A signal from the fluid element can
therefore reach infinity via one of these emission events. Its
arrival time satisfies the same upper bound. The combined path
need not be a single null geodesic. If $\lambda$ is null, some of its points
may lie on the boundary of $P$.

\subsection{The view from a collapsing fluid element}\label{sec:limit}

Measuring both energy density and pressure in units of $E$ gives
the rescaled law $p_E(z)=p(Ez)/E$. We assume
\[
 p_E\longrightarrow p_\infty\quad\text{in } C^1_{\loc}((0,\infty))
 \qquad(E\to\infty).
\]
Set $\kappa=p_\infty(1)$. Then $p_E(z)=z p_{Ez}(1)$ gives
$p_\infty(z)=\kappa z$, and
$p'(E)=p_E'(1)\to\kappa\in[0,1]$. Conversely, if $p'\to\kappa$,
then $p'(Ez)\to\kappa$ uniformly for $z$ in compact subintervals
of $(0,\infty)$ and $p(\rho)/\rho\to\kappa$ by integration. Together
these limits give the stated convergence.

Near any regular event, the metric is approximately flat on
sufficiently small scales. In the next definition the remaining
proper time fixes both the scale and the length of the trajectory
that the chart must accommodate.

\begin{definition}[Strong profile and matter-driven endpoint]\label{def:profile}
Let $\gamma$ be a fluid worldline of finite proper lifetime $T$ with
$\rho(\gamma(s))\to\infty$ as $s\uparrow T$. We say that $\gamma$
has the \emph{strong profile property} if there exists a constant
$c_0>0$ such that the following construction is possible for
\emph{every} sequence $s_j\uparrow T$. Write $D_j=T-s_j$,
$x_j=\gamma(s_j)$ and $E_j=\rho(x_j)$.

After passing to a subsequence, we require a connected open set
$\OO\subset\RR^{1+3}$ containing the origin and smooth coordinate
embeddings $F_j:\OO_j\to\M$ into the regular fluid. Each $\OO_j$
is an open neighborhood of the origin in $\RR^{1+3}$, and each
compact subset of $\OO$ must lie in $\OO_j$ for all sufficiently
large $j$. We impose $F_j(0)=x_j$. The differential $\dd F_j(0)$
must map the standard basis to $D_j$ times an orthonormal tetrad
with future time axis $V(x_j)$. In these charts set
\[
 g_j=D_j^{-2}F_j^*g,\qquad V_j=D_jF_j^*V,\qquad
 Z_j=E_j^{-1}\rho\circ F_j .
\]
The vector pullback uses $(\dd F_j)^{-1}$, so $g_j(V_j,V_j)=-1$.
On compact subsets of $\OO$ we require
\[
 g_j\to\mink\ \text{in }C^2,\qquad
 (V_j,Z_j)\to(V_*,Z)\ \text{in }C^1,\qquad Z>0 .
\]
On every compact subinterval of $[0,1)$, the trajectories
$X_j(\sigma)=F_j^{-1}(\gamma(s_j+D_j\sigma))$ must be defined for
all sufficiently large $j$ and converge in $C^1$ to a trajectory
$X:[0,1)\to\OO$. Then $X'=V_*(X)$, $X(0)=0$ and $Z(0)=1$. We
further require
\[
 \operatorname{dist}_{\rm Eucl}(X(\sigma),\partial\OO)\ge c_0(1-\sigma),
 \qquad X(\sigma)\to Q\in\partial\OO,\quad
 Z(X(\sigma))\to\infty \quad(\sigma\uparrow1).
\]
An endpoint is \emph{matter-driven at leading order} if it has
a material representative with this property.
\end{definition}

Both the material representative and $c_0$ are fixed before the
sequence of scales is chosen. The subsequence, the charts, the
limiting domain and the limiting flow may depend on that sequence.
For every $0\le\sigma<1$ the distance bound ensures that the
limiting domain contains the open ball of radius $c_0(1-\sigma)$
about $X(\sigma)$. For instance, the Euclidean distance from
$(\sigma,0)$ to the boundary of the Minkowski cone $t+|\bx|<1$ is
$(1-\sigma)/\sqrt2$. The definition allows accelerated trajectories
and imposes no convergence condition on the boundary of $\OO$.

In the rescaled variables the conservation law reads
\[
 \nabla^{g_j}_a\!\left[(Z_j+p_{E_j}(Z_j))V_j^a V_j^b
                     +p_{E_j}(Z_j)g_j^{ab}\right]=0 .
\]
Indeed, a constant rescaling of the metric leaves its connection
unchanged, and the pulled-back contravariant stress tensor has
the common factor $E_j/D_j^2$.
On each compact subset of $\OO$, the values of $Z_j$
eventually lie in a common compact subinterval of $(0,\infty)$.
Hence $p_{E_j}(Z_j)\to\kappa Z$ in $C^1$ there, and the connections
of the metrics $g_j$ converge to the flat connection. The limiting equations
are
\[
 \partial_a\!\left[(Z+p_\infty(Z))V_*^a V_*^b+p_\infty(Z)\mink^{ab}\right]=0,
 \qquad \mink(V_*,V_*)=-1 .
\]
The incoming data may still reflect the earlier gravitational
field. A stronger requirement would be that the limiting solution
arise from smooth data on Minkowski spacetime prescribed on a
neighborhood of the closed base ball of the past cone of $Q$
(Section~\ref{sec:autonomy}). For the kinetic analogue, one could
also require the initial momentum support to lie in a common
compact set over the entire base. Smoothness alone does not
imply this bound. For the local limit in Appendix~\ref{sec:kin}, we
need to control the tails of the scaled momentum integrals uniformly
on compact subsets of spacetime.

\lead{Estimates.}
We write $A\lesssim B$ for $A\le C B$ with $C$ independent of
the limiting parameter, and $A\asymp B$ for two-sided bounds.
Subscripts on constants indicate allowed dependence.
The notation $K\Subset\OO$ denotes a compact subset of $\OO$.

\subsection{What would disprove the conjecture?}\label{sec:scope}

To disprove Conjecture~\ref{conj}, one must exhibit counterexamples
arbitrarily close to the \emph{same} marked equilibrium for a fixed
equation of state and a fixed $k$. The neighborhood radius may
depend on the equilibrium. With the reference star, admissible maps
and weights fixed, the cost of each map in \eqref{eq:cost} is
nondecreasing in $k$. Taking infima gives $d_k\ge d_4$. Thus
a radius valid for $k=4$ suffices for every $k\ge4$.

For a given development, a visible curvature endpoint with no
material representative already violates the conclusion. If the
endpoint has material representatives, the conclusion fails there
precisely when, for every such representative and every $c_0>0$,
there is a sequence of scales tending to zero along which no
subsequence satisfies Definition~\ref{def:profile} with that $c_0$.
The sequence may depend on both choices.

\lead{Softer equations of state.}
For the cold law \eqref{eq:cold}, finiteness of the central
enthalpy integral implies that $\int^T\sqrt{\rho_c}\,\dd s$ is
finite. This implication can fail for $0<\kappa<1$. Indeed,
\eqref{eq:thermo} gives
\[
 \frac{\dd\log h}{\dd\log\rho}
   =\frac{p'(\rho)}{1+p(\rho)/\rho}\longrightarrow
       \frac{\kappa}{1+\kappa}.
\]
If $\rho_c\sim C D^{-2}$, then $h_c=D^{-2\kappa/(1+\kappa)+o(1)}$
in fixed units. Since $2\kappa/(1+\kappa)<1$, the central enthalpy
integral is finite even though the rescaled Ricci curvature does
not vanish. The homogeneous solution of Section~\ref{sec:inversion}
exhibits this behavior locally but has no stellar surface.

\lead{Critical collapse.}
In a self-similar core with $D^2\rho_c$ bounded away from zero,
the central worldline cannot have the strong profile property
(Proposition~\ref{prop:tests}). If the endpoint is visible and the
central worldline is its only material representative, the
conclusion of Conjecture~\ref{conj} fails there. To disprove
the conjecture by this mechanism, one would need such examples
arbitrarily close to a single fixed equilibrium.

Noble and Choptuik~\cite{NC} found numerical evidence for type~II
critical behavior in inwardly perturbed Tolman--Oppenheimer--Volkoff
stars with adiabatic index two. Their gamma-law evolution permits
shocks, and the prescribed inward velocities need not be small.
It remains open whether, under the cold law, the classical
evolution of arbitrarily small perturbations of a fixed equilibrium
can produce such a visible core.

\section{Necessary conditions along a fluid worldline}\label{sec:necessary}

Follow a fluid element along a worldline $\gamma$ of finite
proper lifetime $T$. In this section a subscript $c$ denotes
evaluation on $\gamma$. We assume neither symmetry nor visibility.
By particle conservation, the compression $a$ per unit logarithmic
time satisfies
\begin{equation}\label{eq:a}
 D=T-s,\qquad y=\log(D_0/D),\qquad
 a(y)=-D(\dv_g V)_c(T-D)=\frac{\dd}{\dd y}\log n_c(T-D),
\end{equation}
where $s$ is proper time and $D_0>0$ fixes the origin of $y$.
Each halving of $D$ increases $y$ by $\log 2$. An exact power
law $n_c=A D^{-\alpha}$ gives constant compression $a=\alpha$.
An asymptotic power law alone does not force $a$ to converge.

\begin{proposition}[Three necessary conditions]\label{prop:tests}
Assume the interior barotropic bounds of Section~\ref{sec:conj}
and the $C^1_{\loc}$ convergence of the rescaled pressure laws
in Section~\ref{sec:limit}. We allow $\kappa=0$. Every worldline
with the strong profile property satisfies the following conditions.
\begin{enumerate}
\item $D^2\rho_c(T-D)\to0$ as $D\downarrow0$.
\item $a$ is bounded and uniformly continuous on some half-line $[y_0,\infty)$.
\item There are constants $L>0$, $\Lambda>1$ and $D_1>0$ such that
\begin{equation}\label{eq:gain}
 n_c(T-e^{-L}D)\ge\Lambda n_c(T-D) \qquad(0<D<D_1).
\end{equation}
\end{enumerate}
\end{proposition}

Condition (iii) allows temporary expansion but requires a net
increase in particle density over \emph{every} sufficiently late
interval of length $L$ in logarithmic time.

\begin{proof}
\textit{Rescaled curvature.}
The covariant Einstein tensor is unchanged by a constant
rescaling of the metric. In the charts of Definition~\ref{def:profile},
\[
 \mathsf G[g_j]_{ab}=8\pi D_j^2 E_j
 \left[(Z_j+p_{E_j}(Z_j))(V_j)_a(V_j)_b+
                   p_{E_j}(Z_j)(g_j)_{ab}\right],
\]
where indices are lowered with $g_j$. At the origin $Z_j=1$, so
evaluating the right-hand side on $(V_j,V_j)$ gives
$8\pi D_j^2 E_j$. This tends to zero by $C^2$ convergence of
the metric to $\mink$. Since every sequence admits such a
subsequence, (i) follows.

\textit{Compactness of the compression histories.}
Increasing $y$ by $\ell\ge0$ advances proper time by a fraction
$\sigma=1-e^{-\ell}$ of the remaining lifetime. Thus, for
$y_j=\log(D_0/D_j)$,
\begin{equation}\label{eq:expand}
 a(y_j+\ell)=-e^{-\ell}(\dv_{g_j} V_j)(X_j(\sigma)).
\end{equation}
The map $\ell\mapsto X(1-e^{-\ell})$ sends each compact
interval in $[0,\infty)$ to a compact subset of $\OO$. By uniform
convergence of the trajectories, the corresponding segments of
$X_j$ lie in a common compact subset of $\OO$ for large $j$.
Thus $C^1$ convergence of the fields gives locally uniform
convergence of $a(y_j+\cdot)$ on $[0,\infty)$ along the chosen
subsequence. In particular, there can be no sequence $y_j\to\infty$
with $|a(y_j)|\to\infty$. If uniform continuity failed on
a half-line $[y_0,\infty)$ in the domain of $a$, we could find
pairs $y_j,y_j+d_j$ there with $d_j\downarrow0$ and $|a(y_j+d_j)-a(y_j)|\ge\epsilon$ for
some fixed $\epsilon>0$. Continuity on compact intervals forces
$y_j\to\infty$. Passing to a subsequence as above
would contradict uniform convergence to a continuous limit
on $[0,1]$. This proves (ii).

\textit{What a singular limit requires.}
Changing the scale translates the compression history in $y$.
Let $\HH$ be the set of all limits of $a(y_j+\cdot)$ in
$C_{\loc}(\RR)$ as $y_j\to\infty$. On each compact interval,
(ii) gives a common bound and modulus of continuity for all
sufficiently late translates. By the Arzel\`a--Ascoli theorem
and a diagonal argument, every sequence of translates with
$y_j\to\infty$ has a locally uniformly convergent subsequence on
$\RR$.
The same bounds apply to the limits. To see that $\HH$ is closed,
let $f_j\in\HH$ tend locally uniformly to $f$. Choose $y_j\ge j$
so large that $a(y_j+\cdot)$ is defined on $[-j,j]$ and differs
from $f_j$ by at most $1/j$ there. These translates converge to
$f$, so $f\in\HH$. Thus $\HH$ is compact. Shifting $y_j$ by a
constant shows that $\HH$ is translation invariant.
For $f\in\HH$ put
\begin{equation}\label{eq:orbit}
 I_f(\ell)=\int_0^\ell f(z)\,\dd z,\qquad
 F_f(t)=\exp I_f(-\log(1-t)),\quad t<1.
\end{equation}
Choose $y_j\uparrow\infty$ with $a(y_j+\cdot)\to f$, and set
$D_j=D_0e^{-y_j}$ and $s_j=T-D_j$. At proper time $s_j+D_jt$
the remaining lifetime is $D_j(1-t)$, so the change in
logarithmic time is $-\log(1-t)$. Integrating \eqref{eq:a} and
using \eqref{eq:thermo}, we obtain the following limits in
$C^1_{\loc}((-\infty,1))$
\[
 \frac{n_c(s_j+D_j t)}{n_c(s_j)}\longrightarrow F_f(t),\qquad
 \frac{\rho_c(s_j+D_j t)}{\rho_c(s_j)}\longrightarrow F_f(t)^{1+\kappa}.
\]
For the second limit, the logarithmic derivative of the energy
density ratio with respect to $t$ is $(1+p/\rho)a(y_j-\log(1-t))/(1-t)$.
The factor $1+p/\rho$ tends uniformly to $1+\kappa$ on compact
intervals of $t$ because the physical density tends to infinity.
Passing to a further subsequence with a strong profile identifies
the second limit with $Z(X(t))$ for $0\le t<1$.
Since $Z(X(t))\to\infty$ as $t\uparrow1$, we conclude that
$I_f(\ell)\to\infty$ as $\ell\to\infty$ for every $f\in\HH$.

\textit{One interval length for all late times.}
For each $f\in\HH$ choose $l>0$ with $I_f(l)>2$.
For this choice of $l$, continuity of $g\mapsto I_g(l)$ ensures
that the inequality holds throughout a neighborhood of $f$. A finite
subcover of $\HH$ gives a finite list of lengths. For every
sufficiently late $y$, some length $l$ on the list satisfies
$\int_y^{y+l}a>1$. Otherwise a sequence of exceptions would
yield a translation limit $f$ with $I_f(l)\le1$ for every listed
length.

Let $l_*$ be the largest of these lengths and $M$ a bound for
$|a|$ at late times. For sufficiently large $y$, subdivide
$[y,y+\ell]$ from the left into intervals of the listed lengths,
choosing each so that the integral over it exceeds one. Stop as soon
as the remainder has length less than $l_*$. The shortest listed
length is positive, so the procedure terminates. There are at least
$\ell/l_*-1$ full intervals, and the integral over the remainder
is at least $-Ml_*$. Hence
\[
 \int_y^{y+\ell} a(z)\,\dd z\ \ge\ \ell/l_* -1-Ml_*,\qquad \ell\ge0 .
\]
Taking $\ell=L$ sufficiently large proves \eqref{eq:gain}.
\end{proof}

Conversely, conditions (ii) and (iii) force both the physical
density and the density in each limiting history to diverge.
Let $M$ bound $|a|$ at late times. For each sufficiently large $y$
and each $\ell\ge0$, dividing $[y,y+\ell]$ into intervals of
length $L$ and a remainder gives
$\int_y^{y+\ell}a\ge(\ell/L-1)\log\Lambda-ML$.
Fixing a sufficiently large $y$ and letting $\ell\to\infty$
shows that $n_c\to\infty$.
The same bound passes to every translation limit, so
$I_f(\ell)\to\infty$ for every $f\in\HH$.

\subsection{Power laws and obstructions to singular profiles}

Condition (i) controls the rescaled Ricci curvature along $\gamma$.
The Weyl curvature and the geometry away from $\gamma$ require
separate estimates. A fluid worldline ending at a shock with
bounded density cannot serve as a material representative.

\begin{corollary}[Power-law test]\label{cor:power}
Under the assumptions of Proposition~\ref{prop:tests}, suppose
the strong profile property holds and $\rho_c\sim A D^{-\beta}$
with $A,\beta>0$. Then, for every limiting profile,
\[
  \beta<2,\qquad Z(X(\sigma))=(1-\sigma)^{-\beta},
  \qquad D\,(\dv_g V)_c\longrightarrow-\frac{\beta}{1+\kappa}.
\]
\end{corollary}
\begin{proof}
Condition (i) gives $\beta<2$. Taking the ratio of the densities
at remaining lifetimes $(1-\sigma)D$ and $D$ gives the formula
for $Z(X(\sigma))$. The power-law asymptotic alone does not
justify differentiation. Instead, the trace formula above gives
$I_f(\ell)=\beta\ell/(1+\kappa)$ for $\ell\ge0$.
Differentiating at zero gives $f(0)=\beta/(1+\kappa)$ for
every $f\in\HH$. Since each sequence $y_j\to\infty$ admits a
subsequence with $a(y_j+\cdot)\to f\in\HH$, we obtain
$a(y)\to\beta/(1+\kappa)$. The claim follows from \eqref{eq:a}.
\end{proof}

The pure powers in Table~\ref{tab:scaling} illustrate this test.
At the borderline exponent $\beta=2$, the factor multiplying
$D^{-2}$ matters. For instance, $\rho_c=D^{-2}y^{-4}$ satisfies (i),
whereas (i) fails if $D^2\rho_c$ is a nonzero periodic function
of $y$. Neither the density test nor the value of $\beta$
determines visibility.

\sub{The time required for the density to double}
Integrability of $\sqrt{\rho_c}$ gives a useful comparison even
when the density is nonmonotone. Suppose $\limsup_{s\uparrow T}\rho_c=\infty$
and $\int^T\sqrt{\rho_c}\,\dd s<\infty$. Fix a regular starting
time. For large $E$, let $b_E$ be the first subsequent time at
which the density reaches $2E$ and $a_E$ the last time before
$b_E$ at which it equals $E$.
Both times approach $T$ as $E\to\infty$, and $\rho_c\ge E$
throughout the intervening interval. Thus
\[
 (b_E-a_E)\sqrt E\ \leq\ \int_{a_E}^{b_E}\sqrt{\rho(\gamma(s))}\,\dd s
 \ \longrightarrow\ 0.
\]
The duration of this rise from $E$ to $2E$ is negligible
compared with the gravitational time scale
$E^{-1/2}$. The density may fall again, so this estimate does
not control the full remaining lifetime in (i).

\section{Strong profiles at a spherical center}\label{sec:cold}

The incoming and outgoing parts of a radial wave must match
smoothly at the center. For a stiff fluid in flat spacetime,
this observation leads to an explicit formula. Under the
conditions below, the same formula describes the limit of a
self-gravitating fluid. From now on the subscript $c$ refers
to the center.

Our main example is the cold law
\begin{equation}\label{eq:cold}
 \rho=n+b_0 n^2,\qquad p=b_0n^2,\qquad b_0>0 .
\end{equation}
Here $h=1+2b_0n$, $h^2=1+4b_0\rho$ and $c^2=1-h^{-1}$.
In the fluid rest frame the sound speed tends to zero at the
surface and to the speed of light at high density.

\subsection{The local domain and the sound speed}

Consider a spherically symmetric classical solution of the
Einstein--Euler equations. Assume that the center remains regular with
positive density as central proper time $s$ approaches a finite
value $T$ from below. In smooth interior charts we initially
assume that the metric is $C^4$ and the fluid fields are $C^3$.
Section~\ref{sec:low} weakens these requirements to $C^2$ and $C^1$, respectively. Across a
vacuum interface we require a continuous density and a $C^1$ metric.
We impose no uniform derivative bounds as $s\uparrow T$.

The radar construction in Figure~\ref{fig:radar} requires each
light signal to travel outward and return to the center. We assume
one of the following geometric conditions.
\begin{enumerate}
\item The spacetime is globally hyperbolic with a smooth rotation
action and a smooth invariant Cauchy slice equivariantly
diffeomorphic to $\RR^3$ with its standard rotations.
\item Every compact interval of sufficiently late central times
below $T$ admits an embedded radar triangle as in
Section~\ref{sec:radar}, with the rotation-equivariant lift to
the spheres. The radial charts agree on overlaps, are at least
$C^1$ up to the edges and have the signed radial regularity
described there when both rays lie in the fluid.
\end{enumerate}
Section~\ref{sec:radar} shows that the first condition implies
the second. In both cases the rays may pass through vacuum.

For the equation of state we require \eqref{eq:thermo}, the interior
bounds of Section~\ref{sec:conj} and the two high-density limits
\begin{equation}\label{eq:stiff}
 c\longrightarrow1,\quad
 \frac{\dd c}{\dd\log n}\longrightarrow0 \qquad(n\to\infty).
\end{equation}
Integrating $p'=c^2$ shows that the first limit implies $p/\rho\to1$.
The second controls how the sound speed responds to changes
in density. We use it when differentiating the characteristic
equations. For the cold law, $\dd c/\dd\log n=c/(2h)$.
To see why the second limit needs a separate hypothesis, fix
density units and extend $p'$ smoothly beyond the initial
density range so that $p'(\rho)=1-(2+\sin\rho)/\rho$ for
large $\rho$. Then $p'\to1$, yet
$\dd c/\dd\log n=(\rho+p)p''/(2c)=-\cos\rho+o(1)$.

\begin{theorem}[Central profile criterion]\label{thm:axis}
Under the preceding hypotheses, including \eqref{eq:stiff},
the following statements are equivalent.
\begin{enumerate}[label=\textup{(\alph*)}]
\item The central density tends to infinity and the central
worldline has the strong profile property of
Definition~\ref{def:profile}.
\item As $D\downarrow0$ one has $D^2\rho_c(T-D)\to0$. The
compression $a$ in \eqref{eq:a} is bounded and uniformly
continuous on some half-line $[y_0,\infty)$, and
\[
 \liminf_{y\to\infty}\int_y^{y+L}a(z)\,\dd z>0
 \qquad\text{for some }L>0 .
\]
\end{enumerate}
When these conditions hold, the domains of the rescaled charts
can be chosen to exhaust the open past cone
$\OO=\{(t,\bx):t+|\bx|<1\}$, with $X(\sigma)=(\sigma,0)$ and
$c_0=1/\sqrt2$. In these charts
\begin{equation}\label{eq:metricrate}
 \|g_j-\mink\|_{C^2(K)}\le C_K\delta_{D_j},\qquad
 \delta_D=D^2\rho_c(T-D),\qquad K\Subset\OO .
\end{equation}
The order $\delta_{D_j}$ is sharp on every compact neighborhood
of the origin. Along any sequence $D_j\downarrow0$ for which
$a(\log(D_0/D_j)+\cdot)\to f$ in $C_{\loc}(\RR)$, the limiting
fluid in radar coordinates is given by \eqref{eq:wave}
and \eqref{eq:fields}.
\end{theorem}

This local criterion makes no assumption about the escape of
light to infinity. Proposition~\ref{prop:tests} gives the implication
from (a) to (b) on taking logarithms in \eqref{eq:gain}.
To prove sufficiency, note first that the last inequality
in (b) gives the uniform gain \eqref{eq:gain}. Since $a$ is
bounded, this gain implies
$n_c\to\infty$ and hence $\rho_c\to\infty$ by
$1\le\dd\log\rho/\dd\log n\le2$. The same gain forces the
limiting density to diverge along the axis for every translation
limit. The remaining step is to recover the fluid and the metric
away from the axis. We construct the candidate profile below
and prove convergence in Section~\ref{sec:proof}.

For the cold law, bounded compression and the clock bound of
Section~\ref{sec:escape} already imply $D^2\rho_c\to0$.
Indeed, if $a$ is bounded, the logarithmic time required for
$D h_c$ to decrease by a fixed factor is bounded away from zero.

\begin{lemma}[Finite enthalpy integral]\label{lem:clock}
Suppose $\int^T h_c\,\dd s<\infty$ and $h\gtrsim\sqrt\rho$ at high
density. Then bounded $a$ implies $D^2\rho_c\to0$.
\end{lemma}
\begin{proof}
Since $\dd s=D\,\dd y$, the function $H(y)=D h_c(T-D)$ is
integrable in $y$. By \eqref{eq:thermo},
$(\log H)'=-1+c_c^2 a$ is bounded, where $c_c$ is the central
sound speed. Thus $H(y)\le C\int_y^{y+1}H(z)\,\dd z\to0$.
For some fixed threshold $\rho_0$, we have
$D^2\rho_c\le D^2\rho_0+C H^2$ at every late time, including
times when the density falls below $\rho_0$.
\end{proof}

\subsection{Reconstruction by a radial wave}\label{sec:wave}

Consider first a spherically symmetric fluid in Minkowski
spacetime with $p_\infty(Z)=Z>0$. Its enthalpy is proportional
to $\sqrt Z$. Write $x=|\bx|$ for the radial coordinate. By
Euler's equation, the contraction of the two-form $\dd(\sqrt Z\,V_*^\flat)$ with $V_*$ vanishes.
Off the axis, the one-form $\sqrt Z\,V_*^\flat$ has only time
and radial components, both independent of angle. Thus its exterior
derivative has only a $tx$ component, which must vanish by
the contraction identity. By continuity the two-form also
vanishes on the axis. We may therefore define a local potential by $\dd\phi=-\sqrt Z\,V_*^\flat$. With this sign $\phi_t>0$ and
$Z=-\mink^{-1}(\dd\phi,\dd\phi)$. Direct substitution gives
\[
 \Stress_* =2\,\dd\phi\otimes\dd\phi-\mink\,\mink^{-1}(\dd\phi,\dd\phi),
 \qquad \pa^a(\Stress_*)_{ab}=2(\Box_{\mink}\phi)\pa_b\phi .
\]
Here $\Box_{\mink}=-\pa_t^2+\Delta_{\bx}$. Conservation of
energy and momentum gives $\Box_{\mink}\phi=0$. Conversely, any solution of
this wave equation with $\phi_t>|\nabla_{\bx}\phi|$ defines a
stiff fluid. The canonically normalized scalar field is
$\sqrt2\,\phi$ up to a sign and an additive constant~\cite{BCGN}.

Assume condition (b) of Theorem~\ref{thm:axis}. For any $D_j\downarrow0$,
put $y_j=\log(D_0/D_j)$ and pass to a subsequence such that
$a(y_j+\cdot)\to f\in\HH$ in $C_{\loc}(\RR)$. Write $F=F_f$
as in \eqref{eq:orbit}. Since $\kappa=1$, the normalized energy
density along the central worldline tends to $F^2$. Symmetry gives
$\phi_x(t,0)=0$, so the potential we seek must satisfy
$\phi_t(t,0)=F(t)$. Choose the additive constant so that
$\phi(t,0)=G(t)=\int_0^t F(z)\,\dd z$.

The two central clock readings $t\pm x$ are both less than $1$
precisely on $\OO$. On this cone we use normalized area measure
on $S^2$ to define the spherical average
\begin{equation}\label{eq:wave}
 \phi(t,\bx)=\aav{G(t+\omega\cdot\bx)}
            =\tfrac12\int_{-1}^1 G(t+\mu x)\,\dd\mu .
\end{equation}
Here $\mu$ is the cosine of the angle between $\omega$ and $\bx$
when $x>0$. Since $G\in C^2$, we may differentiate the plane
waves under the integral, giving $\Box_{\mink}\phi=0$ even at
the center. To see uniqueness among regular radial waves, put
$U=x\phi$. It satisfies $U_{tt}=U_{xx}$ with $U(t,0)=0$ and
$U_x(t,0)=G(t)$. Integrating along the two null rays gives
$U(t,x)=\tfrac12\int_{t-x}^{t+x}G(z)\,\dd z$, as in
\eqref{eq:wave}.

It remains to check that the gradient stays timelike.
In the wave and characteristic equations below, $s=\pm1$ serves
as a direction index. Define the two null derivatives
\[
 W_s=\phi_t-s\phi_x=\tfrac12\int_{-1}^1(1-s\mu)F(t+\mu x)\,\dd\mu.
\]
Both are positive since $F>0$ and the nonnegative weights have
unit average. Thus $\phi_t>|\phi_x|$ throughout $\OO$, giving
\begin{equation}\label{eq:fields}
 Z=W_+W_-,\qquad
 V_*^\flat=-\dd\phi/\sqrt Z,\qquad Z(t,0)=F(t)^2.
\end{equation}
To compare these fields with those of the self-gravitating
fluid, we use the radial wave equation to write
$\pa_x W_s+s\pa_t W_s=s(\phi_{tt}-\phi_{xx})=2s\phi_x/x$.
Hence
\begin{equation}\label{eq:flat}
 (\pa_x+s\pa_t)W_s=(W_{-s}-W_s)/x,\qquad
 W_s(t,0)=F(t).
\end{equation}
The coefficient $1/x$ comes from the growth of the area
$4\pi x^2$. Its sign is important. For $x>0$, the right-hand
side is nonpositive whenever $W_s\ge W_{-s}$. The
coupling retains this sign in the curved spacetime equations.

At the point $X(\sigma)=(\sigma,0)$ on the axis, the Euclidean distance to
$\partial\OO$ is $(1-\sigma)/\sqrt2$, and the gain
\eqref{eq:gain} gives $F(\sigma)^2\to\infty$ as
$\sigma\uparrow1$.

\section{From central data to spacetime convergence}\label{sec:proof}

To reconstruct the fluid from its central history, we trace
both families of sound rays \emph{outward} from the axis.
We follow outgoing rays forward in time and incoming rays
backward in time. We exploit the sign of the coupling in
\eqref{eq:flat} twice, first to compare the amplitudes and
then to compare their time derivatives. The second comparison
uses the high-density limit of $\dd c/\dd\log n$ in
\eqref{eq:stiff}. It requires no bound on the second time
derivative of the central density.

\subsection{Radar coordinates and the domain of reconstruction}\label{sec:radar}

Fix a compact interval of regular central proper times. The
pairs $s_-\le s_+$ in this interval form a closed triangle.
For $s_-<s_+$ we seek the intersection of the outgoing light
ray emitted at $s_-$ and the incoming light ray received at
$s_+$ (Figure~\ref{fig:radar}). To each diagonal pair $(s,s)$
we assign the central event at time $s$. We call the image of
this map in the orbit space a \emph{radar triangle}. We first
justify the construction under the Cauchy slice hypothesis of
Section~\ref{sec:cold}.

The areal radius may fail to be monotone, so we choose an
independent radial label. Average a smooth future-directed
timelike vector field over rotations. The averaged field is
timelike by convexity. Fix a complete auxiliary Riemannian
metric. Take the maximum norm of the averaged field on each
compact rotation orbit and choose a smooth positive majorant
of the resulting continuous function. Averaging the majorant
over rotations gives an invariant bound. Divide the averaged
field by this bound. The resulting invariant field has norm
at most one in the complete metric, so its flow is complete.
Each flow line meets the Cauchy slice once. The flow therefore
transports the coordinates of the slice equivariantly
throughout spacetime. Let $z$ denote flow time, $\xi\ge0$ the
transported radius and $\omega\in S^2$ the direction.

Write the orbit metric as $A\,\dd z^2+2H\,\dd z\,\dd\xi+C\,\dd\xi^2$,
where $A<0$. The null slopes $b_\pm=\dd z/\dd\xi$ satisfy
\[
 b_\pm=(-H\mp\sqrt{H^2-AC})/A,\qquad
 g(\pa_z,b_\pm\pa_z+\pa_\xi)=\mp\sqrt{H^2-AC}.
\]
Let $z_c(s)$ be the flow time of the central event at proper
time $s$. The graph starting at height $z_c(s_-)$ on the axis
with slope $b_+$ follows the future-directed outgoing ray.
The graph starting at $z_c(s_+)$ with slope $b_-$ traces the
incoming ray backward. Since $b_+>b_-$ at any intersection,
the graphs can meet at most once.

Pairs of nearby times give intersections close to the axis.
By transversality, the set of pairs for which the rays meet
is relatively open in the region $s_-<s_+$. To show that this
set is also relatively closed, take a convergent sequence of such
pairs with distinct limiting times. For each pair, both ray
segments lie in the compact causal diamond between the first
and last central events of the fixed interval. Pass to a
subsequence for which the radial labels $\xi_j$ of the
intersections converge to $\xi_*$. Parametrize each pair of graphs by
$\xi=\theta\xi_j$, $0\le\theta\le1$. The slopes $b_\pm$ are
bounded on the diamond, so the heights are uniformly Lipschitz
in $\theta$. A further subsequence converges uniformly.
Passing to the limit in the integral equations for the heights
gives the two null graphs for the limiting data, with a common
height at $\theta=1$. Their distinct initial heights exclude
$\xi_*=0$. Since the region $s_-<s_+$ is connected, the rays
intersect for every such pair.

At fixed $\xi$, the derivative of either graph with respect to
its initial height is $\exp(\int_0^\xi\pa_z b_\pm\,\dd\xi')>0$,
where the integrand is evaluated along the graph. By
transversality the two null labels therefore have independent
differentials. Uniqueness of the rays traced back to the axis
makes the map injective. A $C^1$ metric suffices for this
construction.

\sub{The rescaled radar chart}
For $D=D_j$, write $s_-=T-D+Du$, $s_+=T-D+Dv$ and set
$t=(u+v)/2$, $x=(v-u)/2$, $\bx=x\omega$. Let $\Psi_D$ map
these coordinates into spacetime. If $4\pi R^2$ is the physical
area of a sphere, put $r=R/D$. In the fluid, the rescaled velocity
is $V_D=D\Psi_D^*V$. Since $u,v$ are null coordinates, the
rescaled metric $g_D=D^{-2}\Psi_D^*g$ takes the form
\[
 g_D=e^{2L}(-\dd t^2+\dd x^2)+r^2\dd\omega^2 .
\]
Here $L=\log\Omega$ in the notation of the introduction and
$\dd\omega^2$ is the unit sphere metric.

Wherever both null segments lie in the regular fluid, the
dependence of the graphs on their initial heights has the
same regularity as the metric. By transversality, so does the
intersection map. Near the axis, take signed coordinates $x$
and $\xi$ along a diameter. Reflection $x\mapsto-x$ interchanges
the null labels, so $z(t,x)$ is even and $\xi(t,x)$ is odd in
$x$. Under the second geometric hypothesis we use smooth
coordinates adapted to the rotation action near the axis,
with the same sign convention.

To determine the normalization, write the physical metric on
the axis as
$-A_0\dd z^2+C_0|\dd\boldsymbol\xi|^2$ with $A_0,C_0>0$.
The slopes are $\pm\sqrt{C_0/A_0}$ and
$z_c'(s)=1/\sqrt{A_0}$. Differentiating the two intersection
equations at $x=0$ gives
\[
 z_t=D/\sqrt{A_0},\qquad \xi_x=D/\sqrt{C_0},\qquad z_x=\xi_t=0 .
\]
The signed radius $r$ is $\xi/D$ times the square root of a
transverse Cartesian metric component along the diameter.
Thus $r_x=1$ and $r=r_t=0$ on the axis. Normalization by
proper time gives $L=L_t=0$, and reflection gives $L_x=0$.
The differential in Cartesian coordinates has the normalization
of Definition~\ref{def:profile}.

For a $C^4$ metric the signed maps are $C^4$. Since
$\xi/x=\int_0^1\xi_x(t,\theta x)\,\dd\theta$ is even and $C^3$,
Taylor expansion gives a $C^3$ Cartesian map
$(t,\bx)\mapsto(z,(\xi/x)\bx)$. Section~\ref{sec:low} gives a
separate argument for a $C^2$ metric.

\subsection{The two families of sound characteristics}\label{sec:sound}

Write $\beta$ for the fluid rapidity in the radar frame and
$v_f=\tanh\beta$ for the signed radial velocity. The fluid
four-velocity and the outward radial unit vector in the
fluid rest frame are
\[
 V_D=e^{-L}(\cosh\beta\,\pa_t+\sinh\beta\,\pa_x),\qquad
 e_D=e^{-L}(\sinh\beta\,\pa_t+\cosh\beta\,\pa_x).
\]
Define $\zeta$ up to an additive constant by
$\dd\zeta=c\,\dd\log n$. The sound amplitudes are
\[
 n_*=n_c(T-D),\qquad \zeta_*=\zeta(n_*),\qquad
 w_s=\exp(\zeta-\zeta_*+s\beta),\quad s=\pm1 .
\]
On any compact subset of the positive $(w_+,w_-)$ quadrant, both
$\beta=\tfrac12\log(w_+/w_-)$ and $\zeta-\zeta_*=\tfrac12\log(w_+w_-)$
stay bounded. As $n_*\to\infty$, \eqref{eq:stiff} gives
\begin{equation}\label{eq:acoustic}
 c\to1\ \text{in }C^1(w_+,w_-),\qquad
 \frac{\rho}{\rho(n_*)},\ \frac{p}{\rho(n_*)}\ \longrightarrow\
 w_+w_-\quad\text{in } C^1(w_+,w_-).
\end{equation}
Indeed, $c$ is eventually bounded below by $1/2$. A bounded
change in $\zeta$ therefore keeps $n/n_*$ bounded above and
away from zero for large $n_*$. For each sign,
\[
 \frac{\pa c}{\pa w_s}=\frac{1}{2c w_s}\frac{\dd c}{\dd\log n},
 \qquad
 \frac{\dd\log\rho}{\dd\zeta}=\frac{1+p/\rho}{c}\to2,\qquad
 \frac{\dd p}{\dd\zeta}=c^2\frac{\dd\rho}{\dd\zeta}.
\]
Integrating the middle identity from $\zeta_*$ to $\zeta$
gives the density limit. The three identities then give the
derivative limits. Isotropy gives $\beta(t,0)=0$, so
$w_s(t,0)=F_D(t)$ with
\[
 F_D(t)=\exp[\zeta(n_c(T-D+Dt))-\zeta_*]\longrightarrow F(t)
                          \quad\text{in } C^1_{\loc}(t<1).
\]
Along the chosen subsequence this convergence follows from
\eqref{eq:orbit}, $F_D(0)=1$ and the identity
$F_D'/F_D=c_c(T-D+Dt)\,a(y_j-\log(1-t))/(1-t)$.

Using $\dd\log h=c\,\dd\zeta$, we write Euler's equation and
the particle conservation law as
\[
 V_D\beta+e_D L=-c\,e_D \zeta,\qquad
 V_D\zeta=-c(e_D\beta+V_D L+2V_Dr/r).
\]
The term $2V_Dr/r$ is the fractional rate of change of the area
of a material sphere. Combining the two equations along the
sound directions gives
\[
 (V_D+s c e_D)\log w_s
   =-cV_D L-s e_D L-2c\, V_Dr/r .
\]
For $|v_f|<c$ the radial coefficient $e^{-L}\cosh\beta\,(v_f+s c)$
has sign $s$. Dividing by this coefficient, we obtain two
characteristic equations oriented toward increasing $x$,
\begin{equation}\label{eq:amplitudes}
\begin{aligned}
 (\pa_x+\lambda_s\pa_t)w_s
 &=k_s\,\frac{r_x}{r}(w_{-s}-w_s)+B_s w_s, \\
 \lambda_s&=\frac{1+s c v_f}{v_f+s c},\qquad
 k_s=\frac{c(1+s v_f)}{c+s v_f},\\
 B_s&=-\frac{2c}{v_f+s c}\frac{r_t}{r}
                         -s(L_t+\lambda_s L_x).
\end{aligned}
\end{equation}
The term involving $w_{-s}-w_s$ follows by substituting
$w_{-s}/w_s-1=-2s v_f/(1+s v_f)$ in the area term. Since
$k_s>0$ for both signs, the coupling has the same sign as in
\eqref{eq:flat} wherever $r_x>0$. By \eqref{eq:acoustic},
$\lambda_s\to s$ and $k_s\to1$ in $C^1$ on compact subsets of
the positive amplitude quadrant.

\subsection{Uniform geometric bounds on a radar triangle}\label{sec:bootstrap}

Sound can take longer than light to reach the axis. To allow
for the delay, fix $k>1$, $t_1<t_2<1$ and consider
\[
 \mathcal T_X=\{0\le x\le X,\ t_1+kx\le t\le t_2-kx\},
 \qquad 0\le X\le X_*=(t_2-t_1)/(2k).
\]
Both physical clock readings lie in $[T-D+Dt_1,T-D+Dt_2]$
throughout the triangle. Thus for small $D$ the radar map is
defined on the full triangle. We still have to show that its
image lies in the fluid.
Choose $0<m_0<\min F\le\max F<m_1$ and $M>1+\|F'\|_\infty$
on $[t_1,t_2]$. These constants can be chosen independently of
the translation limit. Indeed,
$|\log F(t)|\le\|a\|_\infty|\log(1-t)|$ and
$|F'(t)|\le F(t)\|a\|_\infty/(1-t)$, where the norm of $a$
is taken over all sufficiently large $y$. Increase $X$ from zero
as long as $\mathcal T_X$ lies in the fluid and
\[
 m_0<w_s<m_1,\quad |\pa_t w_s|<M,\quad
 \max(|L|,|r_t|,|r_x-1|)<1/10 .
\]
For large $j$ the central data give these strict bounds near
$x=0$. Since $v_f=(w_+-w_-)/(w_++w_-)$, the amplitude bounds
keep $|v_f|$ uniformly below one.
By \eqref{eq:acoustic} we then have $|v_f|<c$ and
$|\lambda_s|<k$ for all large $j$. The light rays have slopes
$\pm1$, so both sound and light rays stay in $\mathcal T_X$
when traced to the axis in the direction of decreasing $x$.
We can therefore estimate the fields using only their
regularity in the fluid interior. The constants may depend on the
full triangle and the amplitude range but are uniform in $X$ and
$j$. A subscript $M$ indicates dependence on the derivative bound.

In the rescaled Einstein equation we form the stress tensor
$\widetilde{\Stress}$ from $g_D$, $V_D$,
$\tilde\rho=D^2\rho$ and $\tilde p=D^2p$. The rescaled
Misner--Sharp mass $m$ satisfies
$1-2m/r=e^{-2L}(r_x^2-r_t^2)$~\cite{MS}. In the orthonormal
radar frame $(e^{-L}\pa_t,e^{-L}\pa_x)$, the covariant
$\hat t\hat t$ and $\hat t\hat x$ components of the stress tensor are
\[
 E=(\tilde\rho+\tilde p)\cosh^2\!\beta-\tilde p,\qquad
 J=-(\tilde\rho+\tilde p)\cosh\beta\sinh\beta .
\]
All stress components are $O(\delta_D)$ by \eqref{eq:acoustic}.
For the warped product $g_o+r^2\dd\omega^2$ with orbit metric
$g_o$, the orbit and angular parts of the Ricci tensor are
$\Ric_o-2r^{-1}\nabla_o^2 r$ and
$(1-|\nabla_o r|^2-r\Box_o r)\dd\omega^2$, using the connection
and wave operator of $g_o$~\cite[Ch.~7, Cor.~43]{ONeill}.
Since $(g_D)_{uv}=-e^{2L}/2$, the trace-reversed equations give
\[
 -2L_{uv}-2r_{uv}/r=4\pi e^{2L}\tilde p,\qquad
 2m/r+4re^{-2L}r_{uv}=4\pi r^2(\tilde\rho-\tilde p).
\]
Combining these equations with the two null constraints and
differentiating the defining identity for $m$, we obtain
\begin{align*}
 m_x&=4\pi r^2(E r_x-Jr_t),\\
 L_{uv}&=e^{2L}[m/(2r^3)-\pi(\tilde\rho+\tilde p)],\\
 r_{uv}&=-e^{2L}m/(2r^2)+\pi r e^{2L}(\tilde\rho-\tilde p),\\
 r_{ii}-2L_i r_i&=-4\pi r\,\widetilde{\Stress}_{ii}\quad (i=u,v).
\end{align*}
Here $\widetilde{\Stress}_{ii}$ is a null coordinate component,
with no sum over $i$. The factor $r^2$ in $m_x$ removes the
apparent singularity in $m/r^3$ upon integration from the center.
Writing $\pa$ for derivatives with respect to $t$ and $x$,
we obtain
\begin{equation}\label{eq:errors}
 m/r^3=O(\delta_D),\quad
 |\pa L|+|\pa^2r|\le C\delta_D x,\quad
 |L|+|r_x-1|+|r_t|+|r/x-1|\le C\delta_D x^2 .
\end{equation}
Indeed, $r\asymp x$ gives $m_x=O(\delta_D x^2)$. Integration
from $m(t,0)=0$ at fixed $t$ yields $m=O(\delta_D x^3)$ and hence
$L_{uv}=O(\delta_D)$. Integrating from the axis over a null
coordinate interval of length $2x$ bounds $\pa L$. The last
two field equations then bound $\pa^2 r$. A further integration
at fixed $t$ gives the remaining estimates. In particular,
$B_s=O(\delta_D x)$. None of these bounds requires derivatives
of the stress tensor.

In \eqref{eq:amplitudes} the radial derivative of $w_s$
involves the difference $b=w_+-w_-$ divided by $r$.
Subtracting the two equations at fixed $t$ gives
\begin{equation}\label{eq:gap}
 b_x+(k_++k_-)(r_x/r)b
 =-\lambda_+\pa_t w_++\lambda_-\pa_t w_-+B_+w_+-B_-w_- .
\end{equation}
Write $H_b>0$ for the coefficient of $b$ and $g_b$ for the
right-hand side. The segment at fixed $t$ from $(t,x)$ to the
axis stays in $\mathcal T_X$. For $0<\epsilon<x$ an integrating
factor gives
\[
|b(t,x)|\le |b(t,\epsilon)|e^{-\int_\epsilon^xH_b}
       +\int_\epsilon^x e^{-\int_z^x H_b}|g_b(t,z)|\,\dd z .
\]
Both exponentials are at most one. Let $\epsilon\downarrow0$.
Since $b(t,0)=0$ and $|g_b|\le C_M$, we have $|b|\le C_Mx$,
and \eqref{eq:amplitudes} gives $|\pa_x w_s|\le C_M$.

\subsection{First derivatives of the characteristic fields}\label{sec:comparison}

Since both first derivatives of each amplitude are bounded,
\eqref{eq:acoustic} gives $|\pa\widetilde{\Stress}|\le C_M\delta_D$
for the orbit components. We can now differentiate $m/r^3$
without losing a power of $x$. In the mass integral, express
the radial variable as a fraction $z$ of the final radar
radius $x$ to obtain
\[
 \frac m{r^3}=4\pi\int_0^1 z^2
 \frac{[(r/x)(t,zx)]^2}{[(r/x)(t,x)]^3}
                         (E r_x-Jr_t)(t,zx)\,\dd z .
\]
Since $r/x=\int_0^1r_x(t,zx)\dd z$ has bounded first derivatives,
both $m/r^3$ and $L_{uv}$ are $O_M(\delta_D)$ in $C^1$.
The condition $L_u=L_v=0$ on $u=v$ gives
\[
 L_u(u,v)=\int_u^v L_{uv}(u,z)\,\dd z,\qquad
 L_v(u,v)=-\int_u^v L_{uv}(z,v)\,\dd z .
\]
Differentiating these integrals, including their moving
endpoints, gives $|\pa^2L|\le C_M\delta_D$.

Put $p_s=\pa_t w_s$ and $A_s=k_s x r_x/r$, extending
$x r_x/r$ by continuity to the axis. Uniformly on $\mathcal T_X$,
\[
 A_s\to1,\quad \lambda_s\to s,\quad
 |\pa_t A_s|+|\pa_t\lambda_s|=o_M(1),\quad
 |B_s|+|\pa_t B_s|=O_M(\delta_D).
\]
Indeed, \eqref{eq:errors} gives
\[
 \pa_t(xr_x/r)=xr_{xt}/r-(xr_x/r)r_t/r=O(\delta_D x),\qquad
 \pa_t(r_t/r)=r_{tt}/r-(r_t/r)^2=O(\delta_D).
\]
Also, $\pa_t k_s$ and $\pa_t\lambda_s$ tend to zero by
\eqref{eq:acoustic}. For $C^3$ fluid fields we differentiate
\eqref{eq:amplitudes} with respect to $t$. For $C^1$ fluid
fields we interpret the left-hand side below as a derivative
along the sound ray, as justified in Proposition~\ref{prop:low}.
In either case we obtain
\begin{equation}\label{eq:diff}
\begin{aligned}
 (\pa_x+\lambda_s\pa_t)p_s
  &=\frac{A_s}{x}(p_{-s}-p_s)+G_s,\\
 G_s&=(\pa_t A_s)\frac{w_{-s}-w_s}{x}
       -(\pa_t\lambda_s)p_s+(\pa_t B_s)w_s+B_s p_s .
\end{aligned}
\end{equation}
Every term in $G_s$ now tends uniformly to zero at fixed $M$.
In particular, the potentially singular factor in the first
term is bounded by the estimate for $b/x$ from \eqref{eq:gap}.

\sub{Comparison along sound rays}
The positivity of $A_s$ gives a maximum principle for the two
transport equations. Replace $p_s$ and $G_s$ in the first line
of \eqref{eq:diff} by $z_s$ and $g_s$, respectively. Every
solution of the resulting system satisfies
\[
 \max_s\|z_s\|_{C(\mathcal T_X)}
 \le \max_s\|z_s(\cdot,0)\|_\infty
      +\int_0^X \max_s\sup_t |g_s(t,x)|\,\dd x .
\]
At radius $x$ the supremum is over $t_1+kx\le t\le t_2-kx$.
It suffices that $z_s$ be continuous up to the axis and
differentiable along characteristics for $x>0$, with $g_s$
continuous for $x>0$ and the displayed integral finite.

To avoid the singular coefficient at the axis, start at
$x=\epsilon>0$. Form a strict upper barrier by adding to
$\max_s\sup_t|z_s(t,\epsilon)|$ the integral of
$\max_s\sup_t |g_s|$ from $\epsilon$ to $x$ and the term
$\tau(1+x)$ with $\tau>0$. At a first contact with $\pm z_s$,
the signed coupling term is nonpositive because the barrier
bounds both components in absolute value. Along the sound ray,
the left derivative of the difference between $\pm z_s$ and
the barrier must be nonnegative. The equation bounds this
derivative above by $-\tau$, a contradiction. The argument also
applies on the sloping edges because $|\lambda_s|<k$. Let
$\tau\downarrow0$ and then $\epsilon\downarrow0$, using
continuity at fixed $j$.

Applying the bound to $p_s$ and the corresponding one-sided
comparisons to $w_s$ with source $B_s w_s$, we obtain
\[
 \|p_s\|_\infty\le\|F_D'\|_\infty+X_*o_M(1),\qquad
 \min F_D-C\delta_D\le w_s\le\max F_D+C\delta_D .
\]
Together with \eqref{eq:errors} and $F_D\to F$ in $C^1$, these
estimates strictly improve the bounds on the amplitudes, their
time derivatives and the geometry for large $j$.

Fix such a $j$. Let $X_0$ be the supremum of the values of
$X$ for which $\mathcal T_X$ lies in the fluid and the assumed
bounds hold throughout $\mathcal T_X$. For $x<X_0$ the
amplitude bounds give $n/n_*\ge c_*>0$.
The radar map already exists on the whole triangle, even across
a possible vacuum interface. By continuity of the physical
density, the closed triangle $\mathcal T_{X_0}$ therefore lies
in the fluid. Since $k>1$, both null segments joining each
point of $\mathcal T_{X_0}$ to the axis lie in the same triangle.
By compactness these segments remain in the regular fluid for
nearby pairs of clock readings. The interior regularity of the
radar map now extends the improved bounds to $X_0$ by continuity.
If $X_0<X_*$, the strict inequalities would allow a larger
cutoff. Hence $X_0=X_*$.

\subsection{Cartesian convergence through the axis}\label{sec:convergence}

Subtract \eqref{eq:flat} from \eqref{eq:amplitudes}. The source
for $w_s-W_s$ in the comparison estimate is
\[
 (s-\lambda_s)\pa_t W_s
       +(A_s-1)(W_{-s}-W_s)/x+B_s w_s .
\]
Since the $C^1$ functions $W_s$ agree on the axis, their
difference is $O(x)$, and the source tends uniformly to zero.
The data on the axis converge, so $w_s\to W_s$ uniformly on
the full triangle.

A direct comparison of time derivatives would require $F''$,
which need not exist. Approximate $F$ in $C^1([t_1,t_2])$ by
smooth functions $F^\epsilon$ with corresponding averages
$W_s^\epsilon$. For fixed $\epsilon$,
$P_s^\epsilon=\pa_t W_s^\epsilon$ has bounded derivatives and
$P_+^\epsilon-P_-^\epsilon=O_\epsilon(x)$. By \eqref{eq:diff}
the source for $p_s-P_s^\epsilon$ is
\[
 G_s+(s-\lambda_s)\pa_t P_s^\epsilon
        +(A_s-1)(P_{-s}^\epsilon-P_s^\epsilon)/x .
\]
For fixed $\epsilon$ the source tends uniformly to zero.
The comparison estimate therefore gives
\[
 \limsup_{j\to\infty}\|p_s-\pa_t W_s^\epsilon\|_\infty
                         \le \|F'-(F^\epsilon)'\|_\infty .
\]
The averaging formula gives
$\|P_s^\epsilon-\pa_t W_s\|_\infty\le\|(F^\epsilon)'-F'\|_\infty$.
Letting $\epsilon\downarrow0$ in these bounds proves
$p_s\to\pa_t W_s$ uniformly as $j\to\infty$.

For the radial derivatives, subtract the flat version of
\eqref{eq:gap} from the curved one. The damping coefficient for
$b-(W_+-W_-)$ is still $(A_++A_-)/x$. The change in this
coefficient contributes $(2-A_+-A_-)(W_+-W_-)/x=o(1)$ to
the source. All other terms tend uniformly to zero by the
convergence already proved. The integrating factor estimate
therefore gives
\[
 \sup_{x>0}\frac{|b-(W_+-W_-)|}{x}\longrightarrow0 .
\]
Substitution in \eqref{eq:amplitudes} yields
$\pa_x w_s\to\pa_x W_s$ uniformly, including at the axis by
continuity.

\sub{Angular components at the center}
By \eqref{eq:acoustic}, the normalized density and rapidity
converge in $C^1$ on a diameter to $W_+W_-$ and
$\tfrac12\log(W_+/W_-)$, respectively. Since
$W_s=\sqrt Z\exp(s\beta_*)$ for this limiting rapidity
$\beta_*$, the limiting velocity is precisely the one in
\eqref{eq:fields}. The density and the time component of the
velocity are even. An error $d$ in the radial component
contributes $d\,\bx/x$ in Cartesian coordinates.
Differentiating the unit direction introduces a factor $1/x$.
Since $d$ is odd, $|d/x|\le\|\pa_x d\|_\infty$, which gives
$C^1$ convergence through the center.

Relative to the Euclidean metric, the radial and tangential
eigenvalues of the spatial metric are $e^{2L}$ and $(r/x)^2$,
respectively. For $Q=r/x-1$ we have
\[
 Q_x=(r_x-1-Q)/x,\quad Q_t=r_t/x,\quad
 Q_{xx}=(r_{xx}-2Q_x)/x,\quad Q_{tx}=(r_{tx}-Q_t)/x,\quad
 Q_{tt}=r_{tt}/x .
\]
By \eqref{eq:errors} and Section~\ref{sec:comparison},
$|\pa^i Q|+|\pa^i(e^{2L}-1)|\le C\delta_D x^{2-i}$ for
$i=0,1,2$. In Cartesian coordinates the spatial metric is
\[
 (g_D)_{ij}=(r/x)^2\delta_{ij}+
        \big[e^{2L}-(r/x)^2\big]\frac{x_i x_j}{x^2}.
\]
Each derivative of the projector introduces at most one
factor $1/x$. Since its coefficient vanishes quadratically,
the bounds hold through two derivatives. They extend to the
axis by continuity since the Cartesian radar map is $C^3$.
This proves \eqref{eq:metricrate} in the radar chart.

\sub{Exhaustion of the cone and sharpness of the estimate}
Form a sequence of closed regions $K_m$ in Cartesian coordinates
by rotating full triangles $\mathcal T_{X_*}$ about the axis.
Choose $k\downarrow1$, $t_1\to-\infty$ and
$t_2\uparrow1$ so that $0\in\operatorname{int}K_1$ and
$K_m\Subset\operatorname{int}K_{m+1}$. The regions $K_m$ are
convex and exhaust $\OO$.
For each fixed $m$ we have proved that the radar map sends
$K_{m+2}$ into the fluid for all sufficiently large $j$.
Choosing $m=m(j)\to\infty$ sufficiently slowly therefore ensures
that the radar map takes a neighborhood of $K_{m+1}$ into the fluid.

To obtain the smooth embeddings required by
Definition~\ref{def:profile}, we approximate the $C^3$ radar map
on a neighborhood of $K_m$. We smooth $\Psi_D$ in finitely many
coordinate patches using cutoffs equal to one on smaller
patches covering $K_m$. Each step preserves smoothness wherever
it has already been achieved. In a target chart about the image
of the origin, a local affine correction with a cutoff restores
the value and differential at the origin. For each fixed $j$,
composition with the $C^3$ inverse of $\Psi_D$ is continuous
in $C^3$ on these compact sets. We need no uniform bound on
this inverse.
Choose the smooth approximation $F_j$ with image in the larger
radar chart so that $S_j=\Psi_D^{-1}\circ F_j$ satisfies
\[
 S_j(0)=0,\qquad \dd S_j(0)=I,\qquad
 \|S_j-\mathrm{id}\|_{C^3(K_m)}\le\delta_D/j .
\]
The derivative bound and convexity of $K_m$ give injectivity
for large $j$. Taking the approximation error to be less than
half the distance from $K_{m-1}$ to $\partial K_m$ also gives
$K_{m-1}\subset S_j(\operatorname{int}K_m)$. Indeed, for
$q\in K_{m-1}$ the map $z\mapsto q+z-S_j(z)$ is a contraction
of $K_m$ into its interior. Thus we may take
$\OO_j=\operatorname{int}K_m$, with
$X_j(\sigma)=S_j^{-1}(\sigma,0)\to(\sigma,0)$ in $C^1$ on
compact subintervals of $[0,1)$. Section~\ref{sec:wave}
gives the required boundary distance and density divergence.
Since $S_j\to\mathrm{id}$ in $C^3$ on compact subsets of $\OO$,
the chain rule preserves $C^1$ convergence of the fluid fields.
For the metric, apply the radar estimate on a slightly larger
compact set and use
\[
 S_j^*g_D-\mink=S_j^*(g_D-\mink)+(S_j^*\mink-\mink).
\]
In $C^2(K)$, the first term is $O_K(\delta_D)$ and the second is
$O_K(\delta_D/j)$ by the choice of $S_j$.

To prove sharpness, evaluate the Einstein tensor at the base
event in any sequence of normalized charts in which the metric
converges to $\mink$ in $C^2$. The normalization gives
$\G[g_j]_{tt}(0)=8\pi\delta_D$. Near the Minkowski metric, the
Einstein tensor depends smoothly on the metric and its first two
derivatives.
Hence $\delta_D\le C\|g_j-\mink\|_{C^2(K)}$ on
every compact neighborhood of the origin. This completes the proof of
Theorem~\ref{thm:axis}.\hfill$\square$

\subsection{Reconstruction at classical regularity}\label{sec:low}

\begin{proposition}[Regularity needed for reconstruction]\label{prop:low}
Theorem~\ref{thm:axis} remains valid for a $C^2$ metric and
$C^1$ fluid fields in regular interior charts, with the same
hypotheses on the geometry and equation of state as in
Section~\ref{sec:cold}.
Under the second geometric hypothesis in Section~\ref{sec:cold},
it suffices to assume that the signed radial maps in the fluid
are $C^2$ and have the parity described in
Section~\ref{sec:radar}.
\end{proposition}
\begin{proof}
\textit{Regularity at a fixed scale.}
Work first on a closed radar triangle in the regular fluid
or on a radial truncation of this triangle. For each point,
the two null segments and the segment at fixed $t$ joining it
to the axis lie in the same region. The following regularity
argument uses neither a bound on compression nor an asymptotic
hypothesis on the sound speed.

The signed radar map is $C^2$. To prove the same regularity
in Cartesian coordinates, put $\nu_i=x_i/x$ for $x>0$.
For the odd radial coordinate and the even time coordinate
we have
\[
 \pa_j(\xi\nu_i)=(\xi/x)\delta_{ij}+(\xi_x-\xi/x)\nu_i\nu_j,
 \qquad
 \pa_{ij}z=(z_x/x)(\delta_{ij}-\nu_i\nu_j)+z_{xx}\nu_i\nu_j .
\]
Writing $b(t)=\xi_x(t,0)$, we have $\xi=bx+o(x^2)$,
$\xi_x=b+o(x)$ and $\xi_{xx}=o(1)$ locally uniformly in $t$.
Hence $\xi_x-\xi/x=o(x)$ and its radial derivative is $o(1)$.
The spatial Hessian of $\xi\nu_i$ tends to zero, while that
of $z$ tends to $z_{xx}(t,0)\delta_{ij}$. For the mixed derivatives
we use $\xi_t/x,\xi_{tx}\to b'(t)$ and $z_{tx}(t,0)=0$.
For the second time derivatives we use $\xi_{tt}(t,0)=0$ directly, since
$b$ need only be $C^1$. This proves $\Psi_D\in C^2$, with
invertible differential by Section~\ref{sec:radar}.

\textit{Recovering the second derivatives of the metric.}
At this stage $r$ is $C^2$ on a signed diameter, but the
pullback gives only $L\in C^1$. Work first away from the axis.
Approximate $\Psi_D$ in $C^2$ on a coordinate neighborhood by
smooth local diffeomorphisms. The pulled-back metrics converge
in $C^1$, so the connections converge uniformly and the Ricci
tensors converge in the sense of distributions by the coordinate
formula
$\pa\Gamma+\Gamma\Gamma$ with the usual contractions.
By covariance these tensors also converge locally uniformly
to the pullback of the original continuous Ricci tensor.
Alternatively, smoothing $L$ in $C^1$ and $r$ in $C^2$
in the warped product gives the same distributional limit.
Only the additive term $-2L_{uv}$ in the mixed Ricci component
requires a distributional interpretation.

In particular, the angular and pure null equations already
give classical formulas for $r_{uv}$, $r_{uu}$ and $r_{vv}$.
Using only those formulas, we can differentiate the $C^1$ mass
$m=r[1-e^{-2L}(r_x^2-r_t^2)]/2$. This gives the formula for
$m_x$ in Section~\ref{sec:bootstrap} before we have established
the existence of any second derivative of $L$. The mass vanishes
at the axis. Since the orbit components of the stress tensor and
the positive quotient $r/x=\int_0^1 r_x(t,zx)\,\dd z$ are $C^1$,
the integral in Section~\ref{sec:comparison} gives a $C^1$
extension of $m/r^3$ to the axis with value
$4\pi\tilde\rho(t,0)/3$.

Consequently $L_{uv}=H$ in the sense of distributions, where
$H=e^{2L}[m/(2r^3)-\pi(\tilde\rho+\tilde p)]$ is $C^1$ up to
the axis. The continuous function
\[
 L_u(u,v)-\int_u^v H(u,z)\,\dd z
\]
has zero distributional derivative with respect to $v$ in the
interior. Testing on rectangles shows that it is constant along
each vertical segment for almost every $u$, hence for every
$u$ by continuity. Its trace on the diagonal is zero. The same
argument in $u$ gives
$L_v(u,v)=-\int_u^v H(z,v)\,\dd z$. Thus both null integral
identities hold pointwise. Differentiation gives $L\in C^2$
up to the axis, with an even $C^2$ extension since
$L_x(t,0)=L_{tx}(t,0)=0$.

Since $m/r^2=r(m/r^3)$, the equations for the second
derivatives of $r$ now have $C^1$ right-hand sides. Hence $r$
is $C^3$ up to the axis from one side. Both $r$ and $r_{xx}$
vanish on the axis, as do their tangential derivatives up to
the available order. The odd extension of $r$ is therefore
$C^3$, so $r/x$ is even and $C^2$.

Set $P=e^{2L}-(r/x)^2$. At $x=0$ we have $P=P_x=0$.
Multiplication by $\nu_i\nu_j$ turns the quadratic Taylor term
of $P$ into a multiple of $x_i x_j$. The spatial remainder and
its first two derivatives are $o(x^2)$, $o(x)$ and $o(1)$,
respectively. For time derivatives use $P_t=o(x)$, $P_{tx}=o(1)$ and
$P_{tt}=o(1)$ directly, without differentiating the Taylor
coefficient. The Cartesian metric is therefore $C^2$.
For $\Psi=\Psi_D$ the transformation law for the connection
\[
 \pa_{ab}\Psi^\mu
 =\Gamma^c_{ab}(g_D)\pa_c\Psi^\mu
 -\Gamma^\mu_{\nu\lambda}(g)(\Psi)
                 \pa_a\Psi^\nu\pa_b\Psi^\lambda
\]
has a $C^1$ right-hand side. Thus the radar chart is $C^3$ at
each fixed scale, as required for the smoothing argument.

\textit{Differentiation along sound rays.}
It remains to justify \eqref{eq:diff}. Let $H_s$ denote the
right-hand side of the transport equation in \eqref{eq:amplitudes}.
For $x\ge\epsilon>0$ write $t=t(x,\tau)$ for a characteristic
with initial time $t(\epsilon,\tau)=\tau$. Its variation
$J_\tau=\pa_\tau t$ satisfies $J_\tau'=(\pa_t\lambda_s)J_\tau$,
$J_\tau(\epsilon)=1$, where the prime denotes differentiation
with respect to $x$. Thus $J_\tau>0$. On an interior ray segment,
both $\lambda_s$ and $H_s$ are $C^1$. Integrating the equation
for $w_s$ and then differentiating the integral with respect
to $\tau$ gives
\[
 J_\tau(x)p_s(t(x,\tau),x)
 =p_s(\tau,\epsilon)
  +\int_\epsilon^x J_\tau(z)\,\pa_t H_s(t(z,\tau),z)\,\dd z .
\]
The right-hand side is differentiable along the ray. Dividing
by $J_\tau$ and differentiating with respect to $x$ at fixed
$\tau$ gives \eqref{eq:diff}. This justifies the directional
derivative in the comparison argument without assuming the
existence of either partial derivative of $p_s$. The integral
identity extends to the edges by continuity. We begin the
comparison at $x=\epsilon>0$ and let $\epsilon\downarrow0$ at
fixed scale. Equation~\eqref{eq:gap} uses only first derivatives.
Thus the uniform estimates and the convergence argument apply
at the stated regularity.
\end{proof}

\subsection{A sharp metric bound from a Dini condition}\label{sec:dini}

Einstein's equations involve the values of the fluid fields,
whereas the preceding proof of metric convergence also used
their derivatives. How much control of the central history
does the metric itself require? Let
$\mathcal N(y)=\log n_c(T-D_0e^{-y})$, so $a=\mathcal N'$.
We first bound curvature using only the oscillation of
$\mathcal N$. We then give a sufficient condition for controlling
the radar metric and its first two derivatives.

\begin{theorem}[Sharp metric estimate from central oscillation]\label{thm:dini}
Assume the local hypotheses of Theorem~\ref{thm:axis} or
Proposition~\ref{prop:low}, a finite central enthalpy integral
and $h\gtrsim\sqrt\rho$ at high density. Suppose there is a
constant $C$ such that for all sufficiently large $y,z$ with
$|z-y|\le1$,
\begin{equation}\label{eq:oscill}
                         |\mathcal N(y)-\mathcal N(z)|\le C .
\end{equation}
Then $\delta_D=D^2\rho_c(T-D)\to0$. Along every sequence
$D\downarrow0$ with $n_*=n_c(T-D)\to\infty$, the radar map
eventually sends each $K\Subset\OO$ into the fluid, and
\begin{equation}\label{eq:sharpcurv}
 \|g_D-\mink\|_{C^1(K)}+\sup_K|\Rm[g_D]|_{\rm rad}\le C_K\delta_D ,
\end{equation}
where $|\cdot|_{\rm rad}$ is the Euclidean component norm in
an orthonormal frame with time axis $e^{-L}\pa_t$.
Conversely, a bound $|\Rm[g_D]|_{\rm rad}\le C\delta_D$ on
a fixed neighborhood of the origin for \emph{all} sufficiently small
$D$ implies \eqref{eq:oscill}.

Suppose in addition that $\mathcal N$ admits a nondecreasing
Dini modulus $\omega$ on the same range of $y,z$, so that
\begin{equation}\label{eq:dini}
 |\mathcal N(y)-\mathcal N(z)|\le\omega(|y-z|),\qquad
 \int_0^1\omega(r)\,\frac{\dd r}{r}<\infty .
\end{equation}
Then along every sequence as above with $n_*\to\infty$ we have
$\|g_D-\mink\|_{C^2(K)}\le C_K\delta_D$.
If $\rho_c\to\infty$, each bound holds under its respective
hypotheses for all sufficiently small $D$. The order $\delta_D$ is sharp in
\eqref{eq:sharpcurv} and in the $C^2$ estimate on compact
neighborhoods of the origin.
\end{theorem}

\begin{proof}
By $\dd\log h=c^2\dd\log n$ and \eqref{eq:oscill}, values of
$Dh_c$ within one unit of logarithmic time have uniformly bounded
ratios. Since $\dd s=D\,\dd y$, the finite enthalpy integral
makes $Dh_c$ integrable in $y$. Thus $Dh_c\to0$ as in
Lemma~\ref{lem:clock}, whence $\delta_D\to0$.

\textit{Bounds from the density alone.}
Fix a triangle as in Section~\ref{sec:bootstrap} and a sequence
with $n_*\to\infty$. The time shift $-\log(1-t)$ is bounded on
$[t_1,t_2]$. Applying \eqref{eq:oscill} on successive intervals
of length at most one and using $\dd\zeta=c\,\dd\log n$, we
obtain upper and strictly positive lower bounds for $F_D$.
Use a slightly larger range for $w_s$ and impose the same
geometric bounds as before. We omit the bound on $\pa_t w_s$
since \eqref{eq:errors} uses no derivatives of the amplitudes.
Comparison gives
$\min F_D-C\delta_D\le w_s\le\max F_D+C\delta_D$ and allows
us to continue the estimates to the full triangle in the fluid.
The Cartesian argument gives the $C^1$ estimate. The orbit,
mixed and angular curvatures are $O(\delta_D)$ by the bounds
on $e^{-2L}L_{uv}$, $\nabla_o^2r/r$ and $2m/r^3$,
respectively. At the base point the Einstein equation gives
$|\Rm[g_D]|_{\rm rad}\ge c_*\delta_D$ for some $c_*>0$.

Conversely, at the center the curvature bound and Einstein's
equation give $\rho_c(T-D+Dt)\le C\rho_c(T-D)$ for small
$|t|$. For the reverse comparison, use the base scale $D(1-t)$
and the time shift $-t/(1-t)$, which is still small on a slightly
shorter interval. Since $\dd\log\rho/\dd\log n\ge1$, these two
comparisons bound $|\mathcal N(y+\ell)-\mathcal N(y)|$ for all
sufficiently small $|\ell|$ and all sufficiently large $y$. Subdivision gives
\eqref{eq:oscill}.

\textit{A weighted derivative.}
The curvature bound leaves $L_{uu}$ and $L_{vv}$ uncontrolled.
To estimate them in the radar chart, we integrate derivatives
of $L_{uv}$ along null rays. This requires a bound on the
integral of a derivative of the stress tensor along each ray.
The integral can remain bounded even when the derivative becomes
large near the axis.

After discarding finitely many terms of the sequence, we obtain
a common Dini modulus for the functions $F_D$ on $[t_1,t_2]$.
Indeed, set $B=\max(1,(1-t_2)^{-1})$ and take $H\ge\sup_D\|F_D\|_\infty$
on the remaining tail. For $r\le1/B$ a modulus is $H\omega(Br)$,
by $\dd\zeta=c\,\dd\log n$ and the Lipschitz bound $B$ for
$-\log(1-t)$. Extend this modulus for $r>1/B$ by the constant
$\max(2H,H\omega(1))$. If the resulting function is $\omega_1$,
then $\omega_0(r)=\int_1^2\omega_1(ur)\,\dd u$ dominates it,
is continuous and still satisfies the Dini condition.
Put
\[
 \Lambda(x)=\sqrt x+\omega_0(2kx),\qquad
 I=\int_0^{X_*}\Lambda(z)\,\frac{\dd z}{z}<\infty .
\]
Starting at the axis, increase $X$ as long as the time
derivatives of both amplitudes on $\mathcal T_X$ satisfy
\[
                  x |p_s|<M\Lambda(x)\qquad (x>0),
                  \qquad p_s=\pa_t w_s .
\]
The $\sqrt x$ term ensures $x|p_s|/\Lambda(x)\to0$ at the axis
for each fixed scale. In what follows, constants without a
subscript $M$ are independent of this derivative bound.

For any $(t,x)$ in the triangle, the smaller triangle
$|t'-t|\le k(x-z)$, $0\le z\le x$, lies inside it. Compare
$w_s$ there with the constant $F_D(t)$. The central data differ
by at most $\omega_0(kx)$ and $B_sw_s=O(\delta_D z)$ at radius
$z$. Hence
\[
 |w_s(t,x)-F_D(t)|\le\omega_0(kx)+C\delta_D x^2\le C\Lambda(x).
\]
In particular $|w_+-w_-|+|v_f|\le C\Lambda(x)$, and
\eqref{eq:amplitudes} gives $|\pa w_s|\le C_M\Lambda(x)/x$.

\textit{Metric derivatives.}
The first derivatives of the stress tensor, of $m/r^3$ and
of $L_{uv}$ are bounded by $C_M\delta_D\Lambda(x)/x$. In the mass integral,
$\Lambda(zx)\le\Lambda(x)$ and the weight $z^2$ absorbs the
factor $1/z$ in the stress derivative at $zx$. The other
factors satisfy \eqref{eq:errors}. Along a null ray parametrized
by radar distance $z$, the varying null coordinate has derivative
$2$ or $-2$. Thus, when we differentiate the two null integrals of
Section~\ref{sec:comparison}, the integral terms are bounded by
$2C_M\delta_D\int_0^x\Lambda(z)\,\dd z/z$ and the moving endpoints
contribute $O(\delta_D)$. This gives
\[
                    |\pa^2 L|\le C_M\delta_D(1+I).
\]
Since the derivatives of $k_s$ and $\lambda_s$ with respect
to the amplitudes tend to zero and
$k_s-1=s v_f(c-1)/(c+s v_f)$, we have
\begin{align*}
 |A_s-1|&\le o(1)\Lambda(x),&
 |\pa_t A_s|+|\pa_t\lambda_s|&\le o_M(1)\Lambda(x)/x,\\
 |\pa_t B_s|&\le C_M\delta_D,&
 |G_s|&\le o_M(1)\Lambda(x)^2/x^2 .
\end{align*}
The coefficient $-2c/(v_f+s c)$ in $B_s$ requires care.
Its time derivative is only $O_M(\Lambda(x)/x)$, but it
multiplies $r_t/r=O(\delta_D x)$. Also,
$\pa_t(r_t/r)=O(\delta_D)$ by \eqref{eq:errors}. We control
the remaining terms using $L_x=O(\delta_D x)$ and the bound
on $\pa^2L$. The estimate for $G_s$ also uses $\Lambda(x)^2\ge x$.
Here $o_M(1)$ is uniform up to the cutoff for fixed $M$ and $I$.

\textit{Integrating the derivative of the opposite amplitude.}
Differentiating the factor $x$ in $xp_s$ cancels the leading
term in $p_s$. With $D_s=\pa_x+\lambda_s\pa_t$,
\eqref{eq:diff} becomes
\[
 D_s(xp_s)=p_{-s}+(A_s-1)(p_{-s}-p_s)+xG_s .
\]
Integrating the last two terms in absolute value along an
$s$-characteristic from the axis to radius $x$ gives a bound
of $o_M(1)I\Lambda(x)$ since
$\int_0^x\Lambda^2(z)\,\dd z/z\le I\Lambda(x)$.
Applying the assumed derivative bound directly to $p_{-s}$
would leave a factor $M$. We avoid this factor by using the
separation of the two sound slopes. Rewriting \eqref{eq:amplitudes}
in terms of derivatives along the $s$-characteristic gives
\[
 (\lambda_s-\lambda_{-s})p_{-s}
 =D_s w_{-s}+\frac{k_{-s}}{k_s}D_s w_s
       -B_{-s}w_{-s}-\frac{k_{-s}}{k_s}B_s w_s .
\]
Since $\lambda_s-\lambda_{-s}=2s c(1-v_f^2)/(c^2-v_f^2)\to2s$,
the coefficients
\[
 d_1=(\lambda_s-\lambda_{-s})^{-1},\qquad d_2=d_1 k_{-s}/k_s
\]
are bounded, and their derivatives along the ray are
$o_M(1)\Lambda(z)/z$ by \eqref{eq:acoustic}. Along a ray
starting at $(\tau,0)$ put $h_1=w_{-s}-F_D(\tau)$ and
$h_2=w_s-F_D(\tau)$. Both are $O(\Lambda(z))$ by the estimate
on the smaller triangle and the bound $|t(z)-\tau|\le kz$.
Integration by parts along this ray gives
\[
 \int_0^x p_{-s}\,\dd z
 =\sum_{i=1}^2\left([d_i h_i]_0^x-\int_0^x d_i' h_i\,\dd z\right)
   -\int_0^x(d_1B_{-s}w_{-s}+d_2B_s w_s)\,\dd z .
\]
The lower boundary terms vanish. The upper boundary terms
are bounded by $C\Lambda(x)$ with $C$ independent of $M$.
The integrals involving $d_i'$ are $o_M(1)I\Lambda(x)$, and
the remaining integral is $O(\delta_D x^2)$. Even under the
regularity assumptions of Proposition~\ref{prop:low}, we may
start each integral at a positive radius and then let that
radius tend to zero at fixed scale.

Integrating the equation for $xp_s$ from the axis, where
$xp_s=0$ at each fixed scale, now gives
$x|p_s|\le(C+o_M(1))\Lambda(x)$. Choose $M>2C+1$ and then take
$D$ sufficiently small along the sequence. Since
$x|p_s|/\Lambda(x)$ extends continuously by zero to the axis,
the strict improvement rules out a first radius at which the
ratio reaches $M$.

The estimate on $\pa^2 L$ and \eqref{eq:errors} now yield
the $C^2$ bound by the Cartesian argument of
Section~\ref{sec:convergence}. The lower bound at the base
point in that section also proves sharpness.
\end{proof}

The weight $x$ vanishes on the axis. The argument therefore
gives no uniform bound on $F_D'$ there, and the estimate alone
does not establish $C^1$ convergence of the fluid.

\section{Pressure focusing and the sharp density threshold}\label{sec:pressure}

What makes two neighboring fluid particles approach one another?
Pressure contributes to the Ricci curvature and so favors
contraction. The pressure gradient can push the particles
together or apart. At a spherical center the pressure force
vanishes, but its first spatial derivative determines the
contribution of the force to the relative acceleration.

For the central equation and Theorem~\ref{thm:inversion}, we
assume spherical symmetry in a neighborhood of the central
worldline. The center remains regular with positive density as
proper time $s$ approaches a finite value $T$ from below. The
metric and fluid fields are $C^2$ near each central event with
$s<T$. We use
\eqref{eq:EE}--\eqref{eq:thermo} with a barotropic law that is
smooth at positive density and satisfies $0\le p\le\rho$ and
$0<p'(\rho)\le1$. The comparison requires neither an inverse
for $\rho\mapsto w$ nor a high-density limit of $p/\rho$.

We compare densities on hypersurfaces orthogonal to the fluid
velocity. Locally these are the level sets of a clock $\eta$
satisfying $\dd\eta=-hV^\flat$. By spherical symmetry,
$hV^\flat$ descends to the two-dimensional orbit space.
Euler's equation implies that the contraction of $\dd(hV^\flat)$
with $V$ vanishes. In two dimensions this forces the two-form
itself to vanish. The potential extends across the regular center.
In this section $\pa_R$ denotes differentiation at fixed $\eta$
with respect to the areal radius $R$.

\subsection{The central Raychaudhuri equation}

Let $\theta=\dv_g V$ and $A=\nabla_V V$ denote the expansion and
acceleration of the fluid. With $D=T-s$ and $y=\log(D_0/D)$ as in
\eqref{eq:a}, define the dimensionless measures of pressure
focusing and gravitational focusing by
\[
 \Pi(y)=-\tfrac13D^2(\dv_g A)_c,\qquad
 \Q(y)=\tfrac13D^2\Ric(V,V)_c
      =\tfrac{4\pi}3 D^2(\rho_c+3p_c)\ge0 .
\]
Let $\Sigma$ be a level set of $\eta$. Euler's equation gives
$A=-\nabla_\Sigma\log h$. Differentiating $g(A,V)=0$ along $V$,
we obtain
\[
 \dv_g A=\dv_\Sigma A-g(\nabla_V A,V)
         =-\Delta_\Sigma\log h+g(A,A).
\]
At the center $A=0$. The intrinsic Hessian of $h$ on $\Sigma$
is isotropic there, and $R$ agrees with the proper radius to first
order. Thus $\Delta_\Sigma\log h=3h_{RR}/h$ at the center.
Writing $e$ for the outward radial unit vector tangent to
$\Sigma$, we obtain
\[
 \Pi=D^2\left(\frac{h_{RR}}h\right)_c,\qquad
 g(A,e)=-\left(\frac{h_{RR}}h\right)_c R+o(R)
 \quad(R\downarrow0).
\]
Thus, when $\Pi>0$, pressure accelerates nearby particles toward
the center.

Isotropy also forces the central shear and vorticity to vanish.
At the center, the Raychaudhuri equation~\cite{Ray}, including
the acceleration term~\cite[eq.~(18)]{KS}, reduces to
\[
 \dot\theta_c=-\theta_c^2/3-\Ric(V,V)_c+(\dv_g A)_c .
\]
Dots denote derivatives with respect to central proper time.
Since $\dd s/\dd y=D$ and $a=-D\theta_c$, differentiating with
respect to $y$ gives
\begin{equation}\label{eq:raychaudhuri}
 a'=-a+\tfrac13 a^2+3\Pi+3\Q .
\end{equation}
The term $-a$ arises because the remaining proper time $D$
decreases. Even if the physical contraction rate $-\theta_c$
increases, $a$ can decrease.

For the next two propositions and Theorem~\ref{thm:select}, we
retain the $C^2$ regularity near the center and impose the local
hypotheses of Theorem~\ref{thm:axis} or Proposition~\ref{prop:low}.
We also assume $\int^T h_c\,\dd s<\infty$ and
$h\gtrsim\sqrt\rho$ at high density. Integrating
\eqref{eq:raychaudhuri} over an interval of logarithmic time
isolates the contribution of the pressure gradient to the change in $a$.
We can thus estimate the accumulated pressure focusing even
when $\Pi$ oscillates rapidly.

\begin{proposition}[Regularity of accumulated focusing]\label{prop:primitive}
Fix an initial logarithmic time $y_0$ and a nonzero real-valued
function $\chi\in C^1_c(0,1)$. Set
\[
 \mathcal P(y)=\int_{y_0}^y\Pi(z)\,\dd z,\qquad
 P_\chi(y)=\int_0^1\chi(z)^2\Pi(y+z)\,\dd z .
\]
The following equivalences hold on $[Y,\infty)$ for all sufficiently large $Y$.
\begin{enumerate}
\item $\inf_y P_\chi(y)>-\infty$ if and only if
$\sup_y\int_y^{y+1}a(z)^2\,\dd z<\infty$.
\item $\inf_{y,\,0\le l\le1}[\mathcal P(y+l)-\mathcal P(y)]>-\infty$
if and only if $a$ is bounded.
\item $\mathcal P$ is uniformly continuous if and only if $a$
is bounded and uniformly continuous.
\end{enumerate}
If $n_c\to\infty$, each of the three conditions on pressure
focusing implies the sharp metric estimate \eqref{eq:metricrate}.
We impose no bound on $\mathcal P$ itself.
\end{proposition}
\begin{proof}
For (i), multiply \eqref{eq:raychaudhuri} by $\varphi^2$, where
$\varphi$ is a translate of $\chi$, and integrate by parts to obtain
\[
 \int\varphi^2(a^2/3+3\Q)
 =\int(\varphi^2-2\varphi\varphi')a-3\int\varphi^2\Pi .
\]
Young's inequality bounds the first term on the right by
$\tfrac16\int\varphi^2a^2+C_\chi$, uniformly in the translation.
Fix an interval of positive length on which $|\chi|$ is bounded
away from zero.
Since $\Q\ge0$, a lower bound on $P_\chi$ controls the integral
of $a^2$ on every sufficiently late translate of this interval.
A fixed number of these translates suffices to cover any sufficiently
late unit interval.

Conversely, a uniform local $L^2$ bound on $a=\dd\log n_c/\dd y$
gives \eqref{eq:dini} with $\omega(r)=C\sqrt r$ by Cauchy--Schwarz.
The first part of Theorem~\ref{thm:dini} gives $D^2\rho_c\to0$,
even if $n_c$ does not tend to infinity. Thus $\Q\to0$, and the
identity above gives a uniform lower bound on $P_\chi$.

For (ii), suppose $\mathcal P(y+l)-\mathcal P(y)\ge-C$ for
all sufficiently large $y$ and $0\le l\le1$. Let $\varphi$ be
a translate of a fixed smooth unimodal cutoff, supported in
$[y-2,y+2]$, with $0\le\varphi\le1$ and $\varphi=1$ on
$[y-1,y+1]$. Each nonempty superlevel set of
$\varphi^2$ at a positive level is an interval. We can partition
it into at most four intervals of length at most one, so the
integral of $\Pi$ over the superlevel set is at least $-4C$.
Integration over the levels gives $\int\varphi^2\Pi\ge-4C$.
The preceding quadratic estimate then gives a uniform bound on
$\int_{y-1}^{y+1}a^2$. In each half of this interval choose a
point at which $|a|$ is bounded independently of $y$. Since
$a^2/3-a\ge-3/4$, integrating \eqref{eq:raychaudhuri} gives
\[
 a(z+l)-a(z)\ge-3l/4-3C \qquad(0\le l\le1).
\]
Applying this inequality between the chosen point in $[y-1,y]$
and $y$ gives a lower bound on $a(y)$. Applying it between $y$
and the chosen point in $[y,y+1]$ gives an upper bound.
Conversely, if $a$ is bounded, then $\Q\to0$ by
Lemma~\ref{lem:clock}. Integrating
\eqref{eq:raychaudhuri} then bounds the increments of $\mathcal P$
over intervals of length at most one.

For (iii), suppose $\mathcal P$ is uniformly continuous.
Subdividing each interval of length at most one into a fixed
number of short intervals then gives a uniform bound on the
increments of $\mathcal P$.
Thus $a$ is bounded by (ii). Whenever $a$ is bounded, $\Q\to0$
and \eqref{eq:raychaudhuri} implies that $a-3\mathcal P$ is
Lipschitz. Hence $a$ is uniformly continuous if and only if
$\mathcal P$ is. All three conditions imply the local $L^2$ bound
in (i).
When $n_c\to\infty$, Theorem~\ref{thm:dini} therefore gives the
metric estimate.
\end{proof}

A lower bound on the average of $\Pi$ over intervals of a
single fixed length also yields the uniform local $L^2$ estimate.
For example, assume $\int_y^{y+1}\Pi\ge-C$ for all sufficiently large $y$.
We average the central equation and apply Jensen's inequality
to obtain
\[
 b(y)=\int_y^{y+1}a(z)\,\dd z,\qquad b'\ge-b+b^2/3-3C .
\]
For sufficiently negative $b$ the derivative is positive. For
sufficiently large positive $b$ the inequality $b'\ge b^2/6$
would force blowup at finite $y$. Thus $b$ is bounded. We integrate
$b'(z)=-b(z)+\int_z^{z+1}(a^2/3+3\Pi+3\Q)$ over $z\in[y,y+2]$.
Since $\Q\ge0$ and the average of $\Pi$ is bounded below, the
double integral of $a^2$ is uniformly bounded above. Reversing
the order of integration shows that $a^2$ has weight one on
$[y+1,y+2]$.

\subsection{A pressure condition for sustained compression}

A singular profile also requires a definite net increase in
particle density over every sufficiently long interval of
logarithmic time. The following sufficient condition accounts
for both inward and outward pressure forces.
\begin{proposition}[Positive lower mean]\label{prop:mean}
Suppose $\mathcal P$ is uniformly continuous on some half-line $[Y,\infty)$
and that there are constants $p_0>0$ and $C<\infty$ such that
\begin{equation}\label{eq:pos}
 \mathcal P(y+l)-\mathcal P(y)\ \ge\ p_0 l-C
       \qquad (y\text{ sufficiently large},\ l\ge0).
\end{equation}
Then the central density tends to infinity and the central
worldline has the strong profile property.
\end{proposition}
\begin{proof}
By Proposition~\ref{prop:primitive}, $a$ is bounded and
uniformly continuous. We integrate \eqref{eq:raychaudhuri} and
drop the nonnegative contributions of $a^2$ and $\Q$ to obtain
\[
 \log\frac{n_c(T-De^{-l})}{n_c(T-D)}
       =\int_y^{y+l}a(z)\,\dd z\ \ge\ 3p_0l-3C-2\|a\|_\infty .
\]
Letting $l\to\infty$ at fixed $y$ proves $n_c\to\infty$. Choosing
a single sufficiently large $l$ gives a uniform positive lower
bound on the gain for every sufficiently late starting time.
Lemma~\ref{lem:clock} gives $D^2\rho_c\to0$, so all three conditions in
Theorem~\ref{thm:axis}(b) hold.
\end{proof}
For example, it suffices to have $0<p_0\le\Pi\le C$ at all
sufficiently late times. A strict density minimum alone gives no
such quantitative bound, since $h_{RR}$ can vanish even at a
strict minimum.

\subsection{Selection of a unique profile by pressure}

Changing the scale translates the compression history in $y$.
If every sequence of scales yields the same radar profile,
the limiting compression must therefore be constant. The pressure
term $\Pi$ can still oscillate. Its integrals over intervals of
length at most one give a criterion for uniqueness.

\begin{theorem}[Selection by pressure]\label{thm:select}
The central density tends to infinity and the central worldline
has the strong profile property with a unique normalized radar
limit if and only if there exists $p_*>0$ such that
\begin{equation}\label{eq:pick}
 \sup_{0\le l\le1}|\mathcal P(y+l)-\mathcal P(y)-p_*l|\longrightarrow0.
\end{equation}
In this case $0<p_*\le2/9$ and $a\to\alpha\in(0,1]$, where
\[
 \alpha=\tfrac32(1-\sqrt{1-4p_*}),\qquad Z(t,0)=(1-t)^{-2\alpha}.
\]
\end{theorem}
\begin{proof}
Suppose \eqref{eq:pick} holds, as it does if $\Pi\to p_*$.
The estimate on short increments, together with continuity on
compact intervals, gives uniform continuity of $\mathcal P$.
Summing over successive unit intervals and the remaining
fraction of a unit interval gives \eqref{eq:pos} with $p_0=p_*/2$.
Propositions~\ref{prop:primitive} and~\ref{prop:mean} imply that
$a$ is bounded and the central worldline has the strong profile
property.

To remove the fluctuations in $\Pi$ from the equation, set
\[
 \overline{\mathcal P}(y)=\int_0^1\mathcal P(y+t)\,\dd t-p_*/2,
 \qquad \widetilde a=a+3(\overline{\mathcal P}-\mathcal P).
\]
By \eqref{eq:pick}, $\widetilde a-a\to0$ and
$\overline{\mathcal P}'=\mathcal P(y+1)-\mathcal P(y)\to p_*$.
Substituting into \eqref{eq:raychaudhuri} and using $\Q\to0$ gives
\[
 \widetilde a'=-\widetilde a+\widetilde a^2/3+3p_*+o(1).
\]
If the lower and upper limits of $\widetilde a$ differed, we
could choose a level strictly between them at which the limiting
quadratic is nonzero. Then $\widetilde a$ could cross this level
in only one direction at late times, a contradiction. The limit
must be a zero of the quadratic, since otherwise the derivative
would stay bounded away from zero with a fixed sign. Write
$\alpha$ for the common limit of $\widetilde a$ and $a$.

The uniform gain in particle density gives $\alpha>0$. Since
$(\log(Dh_c))'\to\alpha-1$ and $Dh_c\to0$ by the proof of
Lemma~\ref{lem:clock}, we have $\alpha\le1$. Thus $\alpha$ is
the smaller root and $p_*=\alpha/3-\alpha^2/9\le2/9$. Integrating
$a$ over a fixed interval gives
\[
 \frac{n_c(T-bD)}{n_c(T-D)}\longrightarrow b^{-\alpha}\qquad(b>0).
\]
The ratio limit still allows a slowly varying factor. For example,
if $n_c=e^y/y^2$ for large $y$, then $a=1-2/y$ and the ratio
limit holds with $\alpha=1$. For the cold law the enthalpy
integral in this example is finite since $Dh_c=O(y^{-2})$.

Returning to the general case, we have shown that $a\to\alpha$.
Every translation limit of $a$ is therefore the constant function
$\alpha$, so Theorem~\ref{thm:axis} gives a unique radar profile.

Conversely, the central density trace of a radar profile
determines the corresponding $f\in\HH$ in \eqref{eq:orbit} by
\[
 f(l)=\frac{\dd}{\dd l}\log\sqrt{Z(1-e^{-l},0)},\qquad l\in\RR .
\]
A translation by $l$ corresponds to a dilation about the cone tip.
Indeed, writing $\phi_f$ for the potential in \eqref{eq:wave}
with trace $F_f$ and putting $b=e^{-l}$, we have
\[
 \phi_{f(\cdot+l)}(t,\bx)=
 \frac{\phi_f(1-b+bt,b\bx)-\phi_f(1-b,0)}{b F_f(1-b)}.
\]
Thus a periodic $f$ gives discrete scaling symmetry. If the
radar limit is unique, the translation-invariant set $\HH$ is a
singleton, so its sole member is constant. Compactness then gives
$a\to\alpha$, with $0<\alpha\le1$ by the gain and enthalpy
estimates above. Integrating \eqref{eq:raychaudhuri} over
intervals of length at most one yields the uniform convergence
in \eqref{eq:pick} with $p_*=\alpha/3-\alpha^2/9>0$.
\end{proof}

\subsection{Comparison with homogeneous collapse}\label{sec:inversion}

We return to the local $C^2$ hypotheses at the start of this
section. Can the central fluid element collapse on a time scale
shorter than $\rho_c^{-1/2}$ without sustained inward pressure
focusing?

We say that a \emph{density inversion} occurs on a level set of
$\eta$ if the rest-frame energy density on some sphere exceeds
the density at the center on that same slice.
Kawakami et al.~\cite[Sec.~III.D]{KMNT} proposed that a
sufficiently large gradient or contrast in the asymptotic
Hubble-normalized density, measured in a separable volume gauge,
would suffice for a naked singularity to form. Here we compare
rest-frame densities on slices orthogonal to the flow to determine
how fast the center can contract.

Consider a spatially flat, homogeneous and
isotropic contracting solution with the same equation of state.
The Friedmann and continuity equations give
$\dot\rho=\sqrt{24\pi\rho}\,(\rho+p)$.
At density $\rho$, the proper time left until collapse is
therefore
\[
 H_p(\rho)=\frac{1}{\sqrt{24\pi}}
          \int_\rho^\infty\frac{\dd z}{(z+p(z))\sqrt z}.
\]
Since $0\le p(z)\le z$, this time lies between
$1/\sqrt{24\pi\rho}$ and $1/\sqrt{6\pi\rho}$. We compare the
central fluid element of the star with the homogeneous fluid
at the same instantaneous density. Their contraction rates need
not agree.

\begin{theorem}[A sharp time comparison and density inversion]\label{thm:inversion}
Assume the local $C^2$ hypotheses at the start of
Section~\ref{sec:pressure} and $\limsup_{s\uparrow T}\rho_c(s)=\infty$.
Write $u_\pm=\max(\pm u,0)$. If, for some regular time $s_0<T$,
\begin{equation}\label{eq:budget}
 \int_{y_0}^\infty\Pi_+(y)\,\dd y
 =\int_{s_0}^T (T-s)
 \left(\frac{h_{RR}}{h}\right)_{\!c,+}\dd s<\infty ,
 \qquad y_0=\log\frac{D_0}{T-s_0},
\end{equation}
then $\rho_c(s)\to\infty$ and
\[
                  \liminf_{s\uparrow T}\frac{T-s}{H_p(\rho_c(s))}\ge1 .
\]
In particular, if $\kappa=\lim_{\rho\to\infty}p(\rho)/\rho$ exists, then
\begin{equation}\label{eq:sharpinv}
 \liminf_{s\uparrow T} D^2\rho_c(s)
 \ \ge\ \frac{1}{6\pi(1+\kappa)^2}.
\end{equation}
Even if $p(\rho)/\rho$ has no limit at high density, the lower
bound $1/(24\pi)$ holds. If either the time comparison or the
applicable density bound fails, the integral in \eqref{eq:budget}
diverges and the density has a strict local minimum at the center
on arbitrarily late slices orthogonal to the flow.
\end{theorem}

\begin{proof}
\textit{The size of a central fluid element.}
The cube root of the volume per particle, $\ell=n_c^{-1/3}$,
measures the size of an infinitesimal comoving ball. Since
$1/2\le\dd\log n/\dd\log\rho\le1$, the particle density increases
from zero to infinity as $\rho$ does. For each $z>0$ let $f(z)$
be the energy density at particle density $z^{-3}$ and set
$P(z)=p(f(z))$. Both functions decrease with $z$.
By \eqref{eq:thermo}, $zf'=-3(f+P)$, so
\[
 (z^2 f(z))'=-z(f(z)+3P(z)),\qquad
 3\le-\frac{zf'(z)}{f(z)}\le6 .
\]
In particular, $z^2 f(z)\to\infty$ as $z\downarrow0$.
Particle conservation gives $\dot\ell/\ell=\theta_c/3$. When we
differentiate this identity and substitute the Raychaudhuri
equation, the terms quadratic in $\theta_c$ cancel, leaving
\[
 \ddot\ell=-\left[\tfrac{4\pi}{3}(f(\ell)+3P(\ell))
                         +\Pi/D^2\right]\ell .
\]

\textit{Removing the inward pressure force.}
The coefficient $\Pi_+/D^2$ need not be integrable in proper
time. Its effect on the size of the ball involves two integrations,
which explains the weight $T-s$ in \eqref{eq:budget}. To use this
weight, we first solve the equation with only the inward pressure
term. Choose $Y$ large enough that $\int_Y^\infty\Pi_+\,\dd y<1/2$.
The solution of $u_{yy}+u_y+\Pi_+u=0$ with $u(Y)=1$, $u_y(Y)=0$
satisfies
\[
 u(y)=1-\int_Y^y(1-e^{z-y})\Pi_+(z)u(z)\,\dd z .
\]
As long as $u>0$, differentiation gives $u_y\le0$,
so $u\le1$. The integral formula then gives $u>1/2$, ruling out
a first zero. Thus $u_\infty=\lim_{y\to\infty}u(y)>0$. Set
$\mu=u/u_\infty$. Then $\mu$ decreases to one and satisfies
$\ddot\mu+\Pi_+\mu/D^2=0$.

To measure the size of the ball in units of $\mu$, set
$\ell=\mu X$. The change of time variable $\dd\tau=\mu^{-2}\dd s$
eliminates the first derivative of $X$, since
$\ddot\ell=\ddot\mu X+\mu^{-3}X_{\tau\tau}$.
The remaining time in this variable is
$\tau_T-\tau=\int_s^T\mu(s')^{-2}\dd s'\le D$.
For fixed $\epsilon>0$, restrict to a final interval on which
$1\le\mu\le1+\epsilon$. Set $B_\epsilon=(8\pi/3)(1+\epsilon)^4$.
By monotonicity of $f$ and $P$, we obtain
\[
 X_{\tau\tau}
 =\mu^4X\left[\frac{\Pi_-}{D^2}
       -\frac{4\pi}{3}\big(f(\mu X)+3P(\mu X)\big)\right]
 \ge-\frac{B_\epsilon}{2}X\big(f(X)+3P(X)\big).
\]

\textit{Allowing for repeated expansion and contraction.}
On each maximal interval where $X_\tau<0$, multiplication by
$2X_\tau$ reverses the last inequality. The identity for
$(z^2 f(z))'$ then gives
\[
 \frac{\dd}{\dd\tau}\big(X_\tau^2-B_\epsilon X^2 f(X)\big)\le0 .
\]
Each such interval starts with $X_\tau=0$ unless it begins at
the left endpoint of the chosen final interval. At a zero of
$X_\tau$ the expression in parentheses is nonpositive. Choosing
$C>0$ to bound this expression at the left endpoint gives
$(X_\tau)_-^2\le C+B_\epsilon X^2f(X)$ throughout, even if the
motion reverses infinitely often. At the maximum rate of
contraction allowed by this bound, the time needed for $X$
to decrease from $z$ to zero would be
\[
 J(z)=\int_0^z\frac{\dd r}{\sqrt{C+B_\epsilon r^2f(r)}} .
\]
During contraction $\dd J(X)/\dd\tau\ge-1$, and during expansion
the derivative is nonnegative. Since $\limsup\rho_c=\infty$,
there are $\tau_j\uparrow\tau_T$ with $X(\tau_j)\to0$. For each
fixed $\tau$ in the final interval, integration up to $\tau_j>\tau$
gives
\[
 J(X(\tau))\le J(X(\tau_j))+\tau_j-\tau .
\]
Letting $j\to\infty$ gives $J(X(\tau))\le\tau_T-\tau\le D$.
Since $J$ is strictly increasing and $J(0)=0$, we obtain $X\to0$
as $\tau\uparrow\tau_T$. Hence $\ell\to0$ and $\rho_c\to\infty$.

\textit{Comparison at the same density.}
We must now replace $X$ by the physical size $\ell$.
The logarithmic derivative bound on $f$ gives
$f(\mu r)\ge\mu^{-6}f(r)$ for $\mu\ge1$. In $J(\ell)=J(\mu X)$,
make the substitution $r=\mu z$, keeping $\mu$ fixed at its
current value. The squared denominator is then at least
$\mu^{-4}(C+B_\epsilon z^2 f(z))$, so
$J(\ell)\le\mu^3 J(X)\le\mu^3D$.

Since $r^2f(r)$ decreases with $r$ and tends to infinity at zero,
the relative contribution of $C$ tends uniformly to zero on
$(0,\ell]$ as $s\uparrow T$. Changing variables to $z=f(r)$ gives
\[
 J(\ell)\sim\frac{1}{\sqrt{B_\epsilon}}
     \int_0^\ell\frac{\dd r}{r\sqrt{f(r)}}
 =\frac{1}{3\sqrt{B_\epsilon}}
     \int_{\rho_c}^\infty\frac{\dd z}{(z+p(z))\sqrt z}
 =(1+\epsilon)^{-2} H_p(\rho_c).
\]
Combining this asymptotic formula with $J(\ell)\le\mu^3D$ and
$\mu\to1$ gives $\liminf D/H_p(\rho_c)\ge(1+\epsilon)^{-2}$.
Letting $\epsilon\downarrow0$ proves the time comparison.
This order of limits allows $C$ to depend on $\epsilon$.

If $p(z)/z\to\kappa$, then
$\sqrt{\rho}\,H_p(\rho)\to 2/[\sqrt{24\pi}(1+\kappa)]$,
which gives \eqref{eq:sharpinv}. The general bound follows from
$H_p(\rho)\ge1/\sqrt{24\pi\rho}$. If either comparison fails,
then $\int^\infty\Pi_+\,\dd y=\infty$. Thus $h_{RR}>0$ at the
center at arbitrarily late times. Since $h_R=0$ there by symmetry
and $h$ increases strictly with $\rho$, the density has a strict
local minimum at the center on each corresponding level of $\eta$.
\end{proof}

\sub{Sharpness}
Spatially flat, homogeneous and isotropic contraction gives $\Pi=0$ and
$D=H_p(\rho_c)$ for every admissible law. When $p/\rho\to\kappa$,
homogeneous contraction attains the bound in \eqref{eq:sharpinv}.
For $p=\kappa\rho$ this agrees with the Friedmann value
$4\pi\rho_c t^2=2/[3(1+\kappa)^2]$ in Harada and
Maeda~\cite[eqs.~(2.47) and (3.2)]{HM}, with $t=-D$.
This example establishes local sharpness. The comparison makes
no assertion about visibility.

For a given law the integral defining $H_p$ can improve the
universal asymptotic lower bound $1/(24\pi)$ on the rescaled
central density. For example, take $p(\rho)/\rho=
1/2+\sin(\log(1+\rho/\rho_0))/8$ with $\rho_0>0$. Then
$0<p'<1$ and the ratio oscillates but never exceeds $5/8$.
Consequently $\liminf D^2\rho_c\ge1/[6\pi(1+5/8)^2]$ under
\eqref{eq:budget} and the blowup hypothesis.

The universal constant is sharp even among laws for which
$p(\rho)/\rho$ has no limit. Let $p'$ alternate between $1/2$ and
$1$ on successive plateaus whose lengths in $\log(\rho/\rho_0)$
tend to infinity. Join the plateaus smoothly with $1/2\le p'\le1$
and set $p(0)=0$. Since $\dd(p/\rho)/\dd\log\rho=p'-p/\rho$,
the ratio $p/\rho$ approaches the corresponding value of $p'$
at the midpoint of each plateau in logarithmic density. At the
midpoints $\rho_j$ of the plateaus where $p'=1$, we have
$p(\rho_j u)/(\rho_j u)\to1$ for each fixed $u\ge1$.
Substituting $z=\rho_j u$ in $H_p$ and using $u^{-3/2}$ as a
dominating function gives $\sqrt{\rho_j}\,H_p(\rho_j)\to1/\sqrt{24\pi}$.
Homogeneous contraction thus attains the universal lower limit.

\begin{corollary}[Integrability of the square root of the central density]\label{cor:clockinv}
Assume the same local $C^2$ hypotheses. If
$\int^T\sqrt{\rho_c}\,\dd s<\infty$ and
$\limsup_{s\uparrow T}\rho_c(s)=\infty$, then
$\int^\infty\Pi_+\,\dd y=\infty$ and the density has a strict
local minimum at the center on arbitrarily late slices orthogonal
to the flow. For the cold law, one may replace the integrability
condition by $\int^T h_c\,\dd s<\infty$.
\end{corollary}
\begin{proof}
Integrability rules out $\sqrt{\rho_c}\gtrsim1/D$ throughout a
final interval, so $\liminf D^2\rho_c=0$. The conclusion follows
from Theorem~\ref{thm:inversion}. For the cold law we use
$h_c^2=1+4b_0\rho_c$.
\end{proof}

\section{Density inversion on the scale of collapse}\label{sec:example}

A strict local minimum at the center gives no lower bound on
the radial extent of the denser region. Does the density excess
persist at distances comparable to the remaining proper time
$D$? Under the local hypotheses of Section~\ref{sec:cold}, the
strong profile property at the center implies that the density
repeatedly exceeds its central value by a fixed fraction throughout
an annulus on this scale. Power laws illustrate how this happens.

\subsection{Power laws and the central velocity gradient}

A small relative error in a density law can have a large derivative.
An independent measure of compression comes from the rate
$VR=V^a\pa_a R$ at which a material sphere changes its areal
radius. Along a diameter, the signed radius is $C^2$ and odd,
so $VR$ is $C^1$ and odd. Write $B_c=\pa_R(VR)|_c$, holding
$\eta$ fixed as in Section~\ref{sec:pressure}. The construction
of $\eta$ requires only a $C^1$ fluid. An arc subtending a fixed
angle on a material sphere has length proportional to $R$, so
each tangential expansion rate is $VR/R$. Both rates tend to
$B_c$ at the center. By isotropy, the radial expansion rate at
the center is also $B_c$. Thus $\theta_c=3B_c$ and $a=-3DB_c$.

\begin{corollary}[Power-law profiles]\label{cor:powers}
For the law \eqref{eq:cold} with $b_0>0$, assume the local hypotheses
of Theorem~\ref{thm:axis} or Proposition~\ref{prop:low}. Suppose
\begin{equation}\label{eq:nrate}
             n_c(T-D)\sim A D^{-\alpha},\qquad A>0,\quad \alpha>0 .
\end{equation}
The central worldline has the strong profile property if and only if
\begin{equation}\label{eq:velocitypower}
          0<\alpha<1,\qquad D B_c\longrightarrow-\alpha/3 .
\end{equation}
For $0<\alpha<1$, if the fluid is also $C^2$ near each central
event as in Section~\ref{sec:pressure}, the velocity limit is
equivalent to uniform continuity of $\mathcal P$ on some
half-line $[Y,\infty)$.

Under \eqref{eq:nrate} and \eqref{eq:velocitypower}, the normalized
fluid in radar coordinates converges in $C^1$ on compact subsets of
the open past cone as $D\downarrow0$, without passing to a subsequence.
For $d=1-t>0$ and $x=|\bx|<d$, set
\begin{equation}\label{eq:powerpotential}
 \Phi_\alpha(t,x)=\frac{(d+x)^{2-\alpha}-(d-x)^{2-\alpha}}
                       {2x(1-\alpha)(2-\alpha)},\qquad
 \Phi_\alpha(t,0)=\frac{d^{1-\alpha}}{1-\alpha}.
\end{equation}
The limiting density and velocity are
\[
 Z=-\mink^{-1}(\dd\Phi_\alpha,\dd\Phi_\alpha),\qquad
 V_*^\flat=\dd\Phi_\alpha/\sqrt Z,\qquad Z(t,0)=d^{-2\alpha}.
\]
In radar coordinates the $C^2$ error in the metric is of order
$D^{2-2\alpha}$ on each compact neighborhood of the base point.
\end{corollary}

\begin{proof}
Since $\rho_c\sim b_0A^2 D^{-2\alpha}$ and $\kappa=1$,
Corollary~\ref{cor:power} gives $2\alpha<2$ and
$3DB_c=D\theta_c\to-\alpha$ whenever the strong profile property
holds. Conversely, if $0<\alpha<1$ and $a=-3DB_c\to\alpha$,
then $a$ is bounded and uniformly continuous at late times and
the uniform gain condition holds. Since
$\delta_D\sim b_0 A^2D^{2-2\alpha}\to0$, Theorem~\ref{thm:axis}
gives the profile and the sharp metric estimate.

To see how pressure controls the velocity, fix $L>0$.
By \eqref{eq:nrate},
\[
 L^{-1}\int_y^{y+L}a(z)\,\dd z
  =L^{-1}\log\frac{n_c(T-e^{-L}D)}{n_c(T-D)}
  \longrightarrow\alpha .
\]
For $0<\alpha<1$ the central enthalpy integral is finite. Under the
additional regularity assumption, Proposition~\ref{prop:primitive}
shows that uniform continuity of $\mathcal P$ implies uniform
continuity of $a$. The mean above differs from $a(y)$ by at most
the modulus of continuity of $a$ at $L$. Letting $y\to\infty$
and then $L\downarrow0$ gives $a\to\alpha$ without differentiating
\eqref{eq:nrate}. Conversely, convergence of $a$ implies
boundedness and uniform continuity, so the same proposition
gives uniform continuity of $\mathcal P$.

Once $a\to\alpha$, its only translation limit is the constant
$\alpha$. Thus $F(t)=d^{-\alpha}$ and
$G(t)=(1-d^{1-\alpha})/(1-\alpha)$. Averaging in \eqref{eq:wave}
gives $\phi=(1-\alpha)^{-1}-\Phi_\alpha$, which explains the
change of sign in the formula for $V_*^\flat$ relative to
\eqref{eq:fields}. Every sequence of scales has a subsequence
with this same limit, so the full family converges.
\end{proof}

\subsection{Recurrent density excess on spherical annuli}\label{sec:annular}

At the center, a slice of constant radar time is tangent to the
corresponding slice of constant fluid time. Their separation can
be quadratic in the radius, the lowest order at which a smooth
radial density can vary. To compare the density at the center
with that on a nearby sphere, we must therefore specify which
clock we hold fixed. From the central event at proper time $s=T-D$,
follow the level set of $\eta$ out to the sphere of areal radius
$R=\xi D$ and define the relative density excess by
\begin{equation}\label{eq:contrast}
 C(y,\xi)=\frac{\rho(\eta_c(s),\xi D)}{\rho_c(s)}-1,
 \qquad y=\log(D_0/D).
\end{equation}
A fixed $\xi$ specifies the radius in units of $D$. Different
particles may occupy the sphere at different times.

\begin{theorem}[Recurrent density inversion]\label{thm:annular}
Assume the local hypotheses of Theorem~\ref{thm:axis} or
Proposition~\ref{prop:low}. Suppose that $\rho_c\to\infty$ and
the central worldline has the strong profile property. Then
there exist $0<\xi_1<\xi_2$ and $c_*>0$ such that
\eqref{eq:contrast} is defined for all sufficiently large $y$
and all $0\le\xi\le\xi_2$, and the set
\[
 \mathcal B=\{y\ge Y_0:\ C(y,\xi)\ge c_*
                   \text{ for all }\xi\in[\xi_1,\xi_2]\}
 \quad\text{satisfies}\quad
 \liminf_{Y\to\infty}\frac{|\mathcal B\cap[Y_0,Y]|}{Y-Y_0}>0 .
\]
Here $Y_0$ is any sufficiently late starting time and $|\cdot|$
denotes Lebesgue measure in logarithmic time.
If the radar limit is unique and has trace $F(t)=(1-t)^{-\alpha}$,
$0<\alpha\le1$, then $C_\infty(\xi)=\lim_{y\to\infty}C(y,\xi)$
exists for all sufficiently small $\xi\ge0$ and
\begin{equation}\label{eq:contrastpower}
 C_\infty(\xi)=\frac{\alpha(3-\alpha)}9\,\xi^2+O(\xi^4)
 \qquad(\xi\downarrow0).
\end{equation}
In that case the density excess is bounded below by a positive
constant throughout a fixed annulus in $\xi$ at all sufficiently
late times.
\end{theorem}

\begin{proof}
\textit{Locating the comparison sphere.}
Take any sequence of central times $s=T-D\uparrow T$ and pass
to a subsequence as in Section~\ref{sec:convergence}. Choose a
fixed closed triangle as in Section~\ref{sec:bootstrap} with
zero in the interior of its axial interval, and use its signed
radial extension. For small $D$ the entire triangle lies in the
fluid. Since the triangle is simply connected, the closed form
$-hV^\flat$ has a potential there. In the exact radar charts
$\Psi_D$ of Section~\ref{sec:radar}, define
\[
 \phi_D=\frac{\eta\circ\Psi_D-\eta_c(s)}{D h_c(s)},\qquad
 r_D=(R\circ\Psi_D)/D\quad(x\ge0).
\]
We have $r_D\to x$ in $C^1$ and
\[
 \dd\phi_D=-\frac{h\circ\Psi_D}{h_c(s)}\,g_D(V_D,\cdot)
       \longrightarrow-\sqrt Z\,V_*^\flat=\dd\phi .
\]
Indeed, on the triangle $\rho/\rho_c(s)\to Z$ uniformly, with
$Z$ bounded above and bounded away from zero. Hence
$\log(n/n_c(s))$ is uniformly bounded by \eqref{eq:thermo}.
Integrating $\dd\log\rho=(1+p/\rho)\,\dd\log n$ from $n_c(s)$
to $n$ and using $p/\rho\to1$ uniformly over this range gives
$n/n_c(s)\to\sqrt Z$. Since
$(\rho+p)/(\rho_c+p_c)\to Z$, the enthalpy ratio tends to
$\sqrt Z$ as well. Both normalized potentials vanish at the
origin, so $\phi_D\to\phi$ in $C^1$.

Extend $r_D$ by odd reflection. Every subsequential limit of
$(\phi_D,r_D)$ has derivative equal to the identity at the origin.
By $C^1$ compactness, there is a rectangle about the origin on
which the derivatives of these maps differ from the identity by
less than $1/2$ in operator norm for all sufficiently small $D$.
The maps are injective there, and the contraction mapping theorem shows
that their images contain a common ball about zero. The null
labels and the local inverse depend continuously on the base time,
so $C$ is continuous in $(y,\xi)$. Write the limiting clock slice
as $\phi(t(x),x)=0$. Convergence of the inverses gives
\begin{equation}\label{eq:contrastlimit}
 C(y,\xi)\longrightarrow Z(t(\xi),\xi)-1
\end{equation}
uniformly for small $\xi\ge0$ along the chosen subsequence.

\textit{The power-law case.}
For $F(t)=(1-t)^{-\alpha}$, \eqref{eq:wave} gives
$\phi(t,x)=G(t)+F'(t)x^2/6+O(x^4)$. The equation $\phi(t(x),x)=0$
then yields $t(x)=-\alpha x^2/6+O(x^4)$. Thus the comparison
sphere lies at a slightly earlier radar time than the central
event. At fixed $t$ we have
\[
 \phi_t=F+F''x^2/6+O(x^4),\qquad \phi_x=F'x/3+O(x^3).
\]
The time shift contributes $-F'(0)^2x^2/3$ to the quadratic
term in $\phi_t^2$. Including this contribution gives
\[
 Z(t(x),x)=1+\left(\frac{F''(0)}3-\frac{4F'(0)^2}{9}\right)x^2
               +O(x^4).
\]
Substituting $F'(0)=\alpha$ and $F''(0)=\alpha(1+\alpha)$ gives
\eqref{eq:contrastpower}, with coefficient $14/81$ at $\alpha=2/3$.
By uniqueness, \eqref{eq:contrastlimit} holds uniformly for
small $\xi$ along the full family of scales. We have expanded
only the limiting fields, so $C^1$ regularity of the physical
fluid suffices.

\textit{A density excess for general profiles.}
For the power-law profile, the quadratic coefficient above is
$-H''(0)$, where $H=F^{-1/3}$ is the limiting analogue of the
size $\ell=n_c^{-1/3}$ of a central fluid element. For a general
profile, $H$ need only be $C^1$. We find a strictly concave
parabola that touches $H$ from above and use its second
derivative to estimate the density excess at the time of contact.

We first show that the set of times at which the compression rate
is at most two has positive lower density in logarithmic time. Let $M$
bound $|a|$ for $y\ge Y_0$, and put
$\mathcal A=\{y\ge Y_0:a(y)\le2\}$. In fixed units,
$\log\rho_c/\log n_c\to2$ by \eqref{eq:thermo} and \eqref{eq:stiff}.
Since $D^2\rho_c\to0$, we have
$\limsup_{y\to\infty}(\log n_c)/y\le1$. Integrating $a$ gives
\[
 2(Y-Y_0)-(M+2)|\mathcal A\cap[Y_0,Y]|
 \le\int_{Y_0}^Y a(z)\,\dd z\le Y+o(Y).
\]
Thus $\mathcal A$ has lower density at least $1/(M+2)$.
Every translation limit obtained along a sequence in
$\mathcal A$ belongs to the compact set $\{f\in\HH:f(0)\le2\}$.
For each $f$ in this set, put $H=F_f^{-1/3}$ on $[0,1)$
and $H(1)=0$.
The gain estimate following Proposition~\ref{prop:tests} gives
$H(t)\le C_0(1-t)^\nu$ with $C_0$ and $\nu>0$ independent of $f$.
Thus these functions form a compact family in $C[0,1]$ and in
$C^1$ on each compact subinterval of $[0,1)$.

The parabola $q(t)=1-t+t(1-t)/6$ joins $(0,1)$ to $(1,0)$.
Since $H'(0)=-f(0)/3\ge-2/3>q'(0)$, the maximum of $H-q$ is
positive and is attained in the interior. The map
$H\mapsto\max(H-q)$ is continuous in the uniform norm, so its
minimum over this compact family is positive. Since $H-q$
vanishes at both ends, equicontinuity confines all maximizers
$t_0$ to a common compact subinterval of $(0,1)$. Translate the
parabola upward to $\psi=q+\max(H-q)$. Since $z\mapsto z^{-3}$
is decreasing for $z>0$, $J=\psi^{-3}$ touches $F=F_f$ from
below at $t_0$, with $J'=F'$ there.

Now consider the clock slice $\phi(t(x),x)=\phi(t_0,0)$.
Expanding $G$ to second order and $F$ to first order in
\eqref{eq:wave} gives, with coefficients evaluated at $t_0$,
\[
 t(x)=t_0-\frac{F'}{6F}x^2+o(x^2),\qquad
 \phi_x(t(x),x)=F'x/3+o(x).
\]
The lower bound
$\phi_t(t(x),x)\ge\frac12\int_{-1}^1 J(t(x)+\mu x)\,\dd\mu$
lets us expand the smooth function $J$ in place of $F$.
The bound is positive, so we can square it and subtract $\phi_x^2$
to obtain
\[
 Z(t(x),x)\ge F^2+
 \left(\frac{FJ''}{3}-\frac{4(F')^2}{9}\right)x^2+o(x^2)
 =F^2-\psi^{-7}\psi''x^2+o(x^2).
\]
After division by $F^2$, the quadratic coefficient is $1/(3\psi)$
because $\psi''=-1/3$. This coefficient is bounded away from zero
since $\psi$ is uniformly bounded above. The remainders are
uniform by $C^1$ compactness of the family of functions $F$ and
uniform bounds on the derivatives of $J$ near the contact times.

\textit{Frequency of the excess.}
We must now measure the density excess relative to the density
at the new central time. At $(\sigma,0)$ the remaining proper
time in rescaled units is $1-\sigma$. Thus the limiting sphere
has radius $x=(1-\sigma)\xi$, and its relative density excess is
\[
 \frac{Z(t,x)}{F(\sigma)^2}-1,
 \qquad \phi(t,x)=\phi(\sigma,0),\qquad x=(1-\sigma)\xi .
\]
At $\sigma=t_0$ the preceding estimate bounds the excess from
below by $c_1\xi^2$ for a common $c_1>0$ and all sufficiently small
$\xi$, since $1-t_0$ is bounded away from zero. On any fixed
interval $[\xi_1,\xi_2]$ in this range with $0<\xi_1<\xi_2$, the
excess is therefore at least $c_1\xi_1^2$. The corresponding graphs lie
in a fixed compact subset of the cone, where $\phi_t$ is bounded
away from zero uniformly over the family. By continuous dependence
on $(F,\sigma,\xi)$ and compactness, a smaller positive lower
bound holds on an interval of uniform length around each $t_0$.
We can choose all these intervals to lie in a common compact
subset of $(0,1)$.

Choose the triangle so that the interior of its axial interval
contains both this compact set and zero. The subsequential
convergence holds on the entire triangle because it is compactly
contained in the open cone.
At $(\sigma,0)$ the derivative of the limiting map
$(t,x)\mapsto(\phi(t,x),x)$ is $\operatorname{diag}(F(\sigma),1)$,
with $F(\sigma)$ uniformly bounded away from zero.
The uniform $C^1$ bounds and the common modulus of continuity
of the limiting derivatives give neighborhoods of uniform size
on which the maps are invertible. Indeed, we can apply the same
contraction argument after composing with the inverse linear map.
Along the chosen subsequence, $C^1$ convergence gives the same
conclusion for $(\phi_D,r_D)$. We can therefore choose the common
annulus above within these neighborhoods. The physical comparison
sphere is determined by
\[
 \phi_D(t,x)=\phi_D(\sigma,0),\qquad r_D(t,x)=(1-\sigma)\xi .
\]
Changing the base time to $s+D\sigma$ changes the radar
coordinates to $((t-\sigma)/(1-\sigma),x/(1-\sigma))$.
The physical clock slice through the event at $s+D\sigma$ is
independent of this change of coordinates, and the branch from
the axis is unique. The physical excess is consequently
$C(y-\log(1-\sigma),\xi)$. In units of $\rho_c(s)$, the density
on the sphere tends uniformly to $Z(t,x)$ on the limiting graph,
and the density at the new central time tends uniformly to
$F(\sigma)^2$. Since the latter is bounded away from zero, the
relative excess also converges uniformly.

Under the map $\sigma\mapsto-\log(1-\sigma)$, the intervals
chosen around the contact times become intervals of shifts in
logarithmic time. There are constants $l,L>0$ such that each
image lies in $[0,L]$ and has length at least $l$.
Choose $c_*>0$ strictly below the uniform
lower bound on the limiting excess. We claim that
$|\mathcal B\cap[y,y+L]|\ge l$ for every sufficiently large
$y\in\mathcal A$. Otherwise, we could choose a sequence of exceptional times
tending to infinity and pass to a subsequence along which the
rescaled fields converge to a radar profile.
Uniform convergence of the relative excess and the strict lower
bound for that profile would contradict the choice of the
sequence. Continuity of $C$ makes $\mathcal B$ measurable.
Increasing $Y_0$ if necessary, we integrate over
$\mathcal A\cap[Y_0,Y]$ and reverse the order of integration
to obtain
\[
 l|\mathcal A\cap[Y_0,Y]|\le L|\mathcal B\cap[Y_0,Y+L]|.
\]
Dividing by $L(Y+L-Y_0)$ and letting $Y\to\infty$, we find
that the lower density of $\mathcal B$ is at least $l/[L(M+2)]$.
\end{proof}

When $0<a<3$, the term $-a+a^2/3$ in \eqref{eq:raychaudhuri}
contributes negatively to $a'$. As $\Q\to0$, how much inward
pressure focusing is needed to sustain the gain in density?

\begin{corollary}[Mean inward pressure focusing]\label{cor:pressuremean}
Assume the hypotheses of Theorem~\ref{thm:annular} and the central
$C^2$ regularity of Section~\ref{sec:pressure}. Then
\[
 \liminf_{Y\to\infty}\frac{1}{Y-Y_0}\int_{Y_0}^Y\Pi_+(y)\,\dd y>0 .
\]
\end{corollary}
\begin{proof}
Recall that $\mathcal A$ has positive lower density and $a\le2$
on $\mathcal A$. By iterating \eqref{eq:gain}, we can choose
$L>0$ so that $\int_y^{y+L}a(z)\,\dd z>15$ for every sufficiently
large $y$. Suppose that for some such $y\in\mathcal A$ we have
$\int_y^{y+L}(\Pi_++\Q)\,\dd z\le1/6$. Set $u=a_+$. As long as
$a\le5/2$, equation~\eqref{eq:raychaudhuri} gives
\[
 u'+u/6\le3(\Pi_++\Q)\qquad\text{almost everywhere}.
\]
If $a$ first reached $5/2$ at $z\in[y,y+L]$, integration would
give $5/2+\tfrac16\int_y^z u\le2+1/2$, which is impossible
because the integral is strictly positive. Thus the differential
inequality holds throughout $[y,y+L]$, forcing
$\int_y^{y+L}u\le15$, a contradiction.

Since $\Q\to0$, increasing $Y_0$ gives
$\int_y^{y+L}\Pi_+\,\dd z>1/12$ for every $y\in\mathcal A$.
Integrating in $y$ and reversing the order of integration yields
\[
 \tfrac1{12}|\mathcal A\cap[Y_0,Y]|
 \le L\int_{Y_0}^{Y+L}\Pi_+(z)\,\dd z .
\]
The claim follows on dividing by $Y+L-Y_0$ and taking the
lower limit as $Y\to\infty$.
\end{proof}
This necessary condition counts only inward pressure focusing.
The sufficient condition in Proposition~\ref{prop:mean} requires
both a positive lower bound on the signed average over every
sufficiently long interval at late times and uniform continuity
of $\mathcal P$.

\subsection{Balancing curvature and sound-speed corrections}\label{sec:balance}

For the cold law, raising the central density at fixed $D$
increases the gravitational source $\delta_D$ and narrows the gap
$1-c_c^2$ between the squared speeds of light and sound.
Under \eqref{eq:nrate} with $0<\alpha<1$, both quantities vanish
as $D\to0$. Their ratio is
\begin{equation}\label{eq:balance}
 \frac{\delta_D}{1-c_c^2}
 =D^2(n_c+b_0n_c^2)(1+2b_0n_c)
 \sim 2b_0^2 A^3 D^{2-3\alpha}.
\end{equation}
Thus for sufficiently small $D$, the larger term is $1-c_c^2$
if $\alpha<2/3$ and $\delta_D$ if $\alpha>2/3$.
Even without \eqref{eq:nrate}, a finite positive limit $L_0$
of this ratio forces $n_c\to\infty$ and then
$n_c\sim(L_0/(2b_0^2))^{1/3}D^{-2/3}$. To compare the resulting
corrections to the fluid fields, we also need the convergence
hypotheses of Theorem~\ref{thm:response}. If every limiting
trace is nonconstant on the axial interval of a radar
triangle, that theorem shows that the two corrections cannot
cancel throughout the triangle in both normalized null
components of the enthalpy current.
If the axial interval also contains zero, Corollary~\ref{cor:optimal}
gives the optimal approximation rate in the uniform norm on this
pair.

The two terms balance at $\alpha=2/3$, corresponding to an
energy density exponent of $4/3$. Whether stellar evolution
selects this exponent remains open. The local solutions of
Theorem~\ref{thm:tube} realize all exponents in $(0,2)$.

Now impose the hypotheses of Corollary~\ref{cor:powers} with
$\alpha=2/3$ and $DB_c\to-2/9$. The metric error is then of
order $D^{2/3}$ near the base point. In this case
$\Phi=\Phi_{2/3}$ in \eqref{eq:powerpotential} takes the form
\begin{equation}\label{eq:Phi}
 \Phi(t,x)=\frac9{8x}\big[(d+x)^{4/3}-(d-x)^{4/3}\big],
 \qquad \Phi(t,0)=3d^{1/3},\qquad Z(t,0)=d^{-4/3}.
\end{equation}
The pressure coefficient has a direct interpretation in this
solution. Write $\Phi=3\aav{(d+\omega\cdot\bx)^{1/3}}$ and
$W=(d+\omega\cdot\bx)^{-2/3}$. The strict inequality
$|\nabla_{\bx}\Phi|=|\aav{\omega W}|<\aav W=-\pa_t\Phi$
shows that the gradient is future-directed and timelike throughout
the cone. At fixed $t$,
\[
 \Phi=3d^{1/3}-x^2d^{-5/3}/9+O(x^4),\qquad
 V_*^i=-\frac{2x^i}{9d}+O(x^3).
\]
The time derivative contributes $-2x^i/(9d^2)$ to the linear
term in the acceleration, and spatial transport contributes
$4x^i/(81d^2)$. Thus
\[
 V_*^a\pa_a V_*^i=-\frac{14x^i}{81d^2}+O(x^3).
\]
The coefficient $14/81$ in the density contrast reappears
in the inward acceleration. Under the regularity assumptions of
Section~\ref{sec:pressure}, Theorem~\ref{thm:select} gives
$p_*=\alpha/3-\alpha^2/9=14/81$ in \eqref{eq:pick}.
Pointwise convergence $\Pi\to14/81$ would suffice for this
conclusion, but $C^1$ convergence of the fluid alone does not
control the second derivatives that enter $\Pi$.

\subsection{Incoming data at the boundary of the past cone}\label{sec:autonomy}

An incoming light ray on the boundary $t+x=1$ would reach the
center at the singular time. In \eqref{eq:Phi} the factor
$(d-x)^{4/3}$ already precludes a smooth extension. More generally,
every full radar profile obtained in Theorem~\ref{thm:axis}
satisfies $F(t)\to\infty$ as $t\uparrow1$.
Fix $t<1$ and let $x\uparrow1-t$. By \eqref{eq:wave},
\[
 \phi_t=\frac1{2x}\int_{t-x}^{t+x} F(z)\dd z,\qquad
 \pa_x\phi_t=\frac{F(t+x)+F(t-x)}{2x}-\frac{\phi_t}{x}.
\]
Since $F>0$, the integral in $\phi_t$ has a limit, possibly
infinite. Either $\phi_t$ tends to infinity, or it has a finite
limit and $\pa_x\phi_t$ tends to infinity. Restricting the
averages in Section~\ref{sec:wave} to $|\mu|\le1/2$ gives a
positive lower bound on both null derivatives $W_s$. Thus any
continuous extension of $Z=W_+W_-$ would be positive at the
boundary. A $C^1$ extension of both fluid fields on the fixed
time slice would make $\phi_t=-\sqrt Z\,(V_*^\flat)_t$ a $C^1$
function of $x$ there, a contradiction. In particular, at $t=0$
the limiting density and velocity admit no joint $C^1$ extension
across $|\bx|=1$. Thus smooth fluid data on a neighborhood of
the closed unit ball in Minkowski spacetime cannot generate the
full radar profile. The incoming waves can carry information
about the earlier gravitational evolution.

\section{Escaping null cones and the rescaled geometry}\label{sec:escape}

At the surface of a cold star, $h=1$, so the fluid time $\eta$
agrees, up to an additive constant, with the proper time of a
comoving observer on the surface. The Schwarzschild metric relates
this proper time to the arrival times of light signals at infinity.
We use this relation to bound the change in $\eta$ at the center.

In Sections~\ref{sec:escape}--\ref{sec:endpoint} we use the cold
law \eqref{eq:cold} with $b_0>0$. We work in physical units unless
we rescale explicitly. We impose the following hypothesis except
in purely local results.

\begin{hypothesis}
The spacetime is spherically symmetric, with a smooth isometric
action of the rotation group on $\M$. The central worldline
$\gamma_c$ is future-inextendible as a causal curve in $\M$ and
has finite proper lifetime $T$. For every sufficiently late central
proper time $s$, the outgoing null cone emitted at $s$ reaches
$\Iplus$ at Bondi time $q(s)$. As $s\uparrow T$, the arrival
time $q(s)$ increases to $q_*<\infty$. We normalize $q$ to agree
with Schwarzschild retarded time up to an additive constant.

For $q_0\le q<q_*$, these cones fill a regular region extending
through the same material ball and its Schwarzschild exterior
of mass $M_b>0$. Away from their vertices, the cones form a
foliation. Along each outgoing generator the derivative of the
areal radius $R$ with respect to a future-directed affine
parameter is strictly positive. Each cone meets every material
shell exactly once, in order, up to and including the timelike
$C^1$ material surface $R_b(q)>2M_b$. The physical vacuum
condition holds there, and the interior trace of $V$ is tangent
to the surface.

In regular charts throughout the interior, including the center,
the metric is at least $C^2$ and the fluid fields are at least $C^1$.
As in Section~\ref{sec:cold}, the density is continuous and the metric
is $C^1$ across the surface in regular charts. On compact intervals
of $q$, the fluid velocity and acceleration extend continuously
from the interior to the surface. The interior and exterior match
without a surface layer. In the coordinates introduced below,
$B=1$ and $m=M_b$ at the surface. In the fluid interior away from
the axis, the cone coordinates are at least $C^2$ and the corresponding
metric coefficients are at least $C^1$. The radial equations
extend continuously to the surface.
\end{hypothesis}
The escape condition in Definition~\ref{def:visible} requires
only a sequence of signals whose arrival times at infinity are
bounded above. A regular foliation by outgoing cones from the
center is an additional hypothesis, even when the geodesic
witnessing visibility and the central worldline have the same
chronological past.

\subsection{Mass, enthalpy and particle number on null cones}\label{sec:conefields}
Label each cone by its arrival time $q$ at infinity and each
sphere on the cone by its areal radius $R$. The metric on the
orbit space takes the form
\[
 g_o=-B^2F_g\,\dd q^2-2B\,\dd q\,\dd R,\qquad
 F_g=g_o^{-1}(\dd R,\dd R)=1-2m/R .
\]
Here $B=-g_o(\pa_q,\pa_R)>0$ and $m$ is the physical Misner--Sharp
mass~\cite{MS}. In the exterior $B=1$ and $m=M_b$. Subscripts $q$
and $R$ denote derivatives at fixed $R$ and fixed $q$, respectively.
In particular, $\pa_R$ here denotes differentiation along an
outgoing light ray. In Section~\ref{sec:pressure} we held the
fluid time $\eta$ fixed instead.

At the center we use one-sided coordinates on a diameter.
In local coordinates $(z,\xi)$ adapted to rotations as in
Section~\ref{sec:radar}, parametrize the outgoing null graphs
by central proper time $s$. At a fixed small $\xi>0$, the height
of the graph is a $C^2$ function of $s$ with positive derivative.
The curve of constant $\xi$ is timelike, so $q$ also has a positive
derivative along it. Thus $q(s)$ is locally $C^2$ with $q'(s)>0$.
Inverting the graph map gives the same regularity for $q$ up to
the axis from the side $\xi>0$. The radius $R$ is $\xi$ times the
square root of a positive transverse metric component. Hence
$(q,R)$ is a regular one-sided chart, and $B$ is jointly
continuous up to the axis. There $VR=0$ and $F_g=1$
by regularity, so $B(q(s),0)=1/q'(s)$. These statements are
local in $s$ and give no uniform bound as $s\uparrow T$.

In the fluid frame let $e$ be the outward radial unit vector.
Write $U=VR$ for the rate of change of a shell's areal radius
with respect to its proper time and $\Gamma=eR$ for the radial
derivative of $R$ on a fluid slice. In the outgoing null direction
$V+e$ we have $W=(V+e)R=\Gamma+U>0$. We use the null frame
\[
 L=\pa_R=(V+e)/W,\qquad
 \underline L=2B^{-1}\pa_q-F_g\pa_R=W(V-e).
\]
Thus $g(L,\underline L)=-2$, $\Gamma^2-U^2=F_g$ and $Vq=1/(BW)$.
The warped product identities of Section~\ref{sec:bootstrap} and
Einstein's equation give
\begin{equation}\label{eq:hess}
 \nabla_o^2R=\left[m/R^2+4\pi R(p-\rho)\right]g_o-4\pi R \Stress_o ,
\end{equation}
where $\Stress_o$ is the restriction of $\Stress$ to the orbit space.
In these coordinates $-\nabla_o^2R(L,L)=(\log B)_R$.
Substituting \eqref{eq:hess} into
$\dd F_g=2\nabla_o^2R(\nabla_o R,\cdot)$ gives
\[
 \dd m=4\pi R^2\big[(\rho-p)\,\dd R+\Stress_o(\nabla_o R,\cdot)\big].
\]
Since $\nabla_o R=-UV+\Gamma e$, we obtain
\begin{align}
 (\log B)_R&=4\pi R \Stress_{RR},\qquad \Stress_{RR}=nh/W^2,\qquad
 Vm=-4\pi R^2pU,\qquad em=4\pi R^2\rho\Gamma,\label{eq:mass}\\
 m_R&=2\pi R^2[\rho-p+F_g \Stress_{RR}],\qquad
 (Bm)_R=2\pi B R^2(\Stress_{RR}+\rho-p).\label{eq:masscone}
\end{align}
As $R\to0$ at a regular axis, $W\to1$. Thus $m_R=O(R^2)$,
and $m(q,0)=0$ gives $m=O(R^3)$ uniformly on compact intervals
of $q$. The sign of $m_R$ may depend on $F_g$, but $Bm$ increases
outward throughout the fluid. The surface values give
$0<B\le1$ and $0\le Bm\le M_b$. In fact $m\le M_b$ wherever
$R\ge2M_b$. Moving inward from the surface, we have $m_R\ge0$
as long as $F_g>0$. Hence $m\le M_b$ up to and including the
first zero of $F_g$, if one exists. This rules out a zero for
$R>2M_b$. Continuity gives the bound at $R=2M_b$.

At the surface $R>0$, so $R$ is $C^1$ in regular charts.
By \eqref{eq:hess} its Hessian on the orbit space has the same
limit from both sides, since $\Stress_o\to0$ from the interior.
The connection is continuous, so the ordinary second derivatives
also match and $R$ is $C^2$. As $F_g>0$ there, the normalizations
$LR=1$ and $g(L,\underline L)=-2$ give a $C^1$ radial null frame
across the surface. Follow the local flow of $L$ to a nearby
timelike curve of constant radius in the exterior. The flow is
$C^1$ and transverse to this curve. Label each orbit of $L$ by
the Schwarzschild retarded time $q$ at which it meets the curve.
Since $q$ has nonzero derivative along the curve and $LR=1$,
$(q,R)$ is a $C^1$ chart across the surface.

Off the axis, the incoming radial null vector normalized by
$\dd q=1$ minimizes $\dd R$ among future-directed causal vectors
with this normalization. Along every future-directed causal curve
we have
\[
 \dd q\ge0,\qquad \dd R\ge-BF_g\,\dd q/2\ge-\dd q/2
\]
almost everywhere. Indeed, off the axis, nonzero future-directed
causal vectors with $\dd q=0$ are outgoing radial null vectors,
and $BF_g\le1$ because $B\le1$ and $m\ge0$. At the
axis, $q$ and $R$ are locally Lipschitz in regular Cartesian
coordinates by the one-sided construction above. Along a causal
curve the derivative of $R$ vanishes almost everywhere on its
zero set, where $q$ increases with central proper time.

To follow the fluid from cone to cone, define $\eta$ and $N$ on
the simply connected fluid strip by
\begin{equation}\label{eq:clocklabel}
  \dd\eta=-h V^\flat,\qquad \dd N=4\pi R^2 n e^\flat,\qquad N(q,0)=0 .
\end{equation}
The first form is closed by Euler's equation, as in
Section~\ref{sec:pressure}. The second is closed by particle
conservation, since $R^2nV$ has zero divergence on the orbit
space. By \eqref{eq:clocklabel}, $\eta$ increases along
future-directed causal curves and $VN=0$.
The enclosed particle number $N$ labels material shells, as in
the hard-star problem~\cite[eq.~(3.10) and Remark~3.1]{FS}.
In regular orbit charts both forms extend continuously to the
surface. In a $C^1$ chart that flattens the surface, integration
in the transverse direction gives continuous traces of $\eta$
and $N$. Integration along parallel curves in the interior then
gives their tangential derivatives. Since $R^2n$ vanishes at
the center and at the surface, $N$ is constant on each. We use
the subscript $b$ for surface values, in particular $N_b$ for
the total particle number.

On each cone $N_R=4\pi R^2n/W>0$ in the fluid interior away from
the axis. On compact intervals of $q$, the inverse $R=R(q,N)$ is
jointly continuous in $q$ and $N$ up to both endpoints of the
range of $N$. Indeed, on the closed fluid region over each such
interval, $(q,R)\mapsto(q,N)$ is a continuous bijection from a
compact set to a Hausdorff space. In the interior away from the
center, $(\eta,N)$ are fluid coordinates. Since $Vq=1/(BW)$,
differentiation along a shell gives
$\pa_q|_N=BW V$ and $\pa_q R|_N=BWU$.

\subsection{The central clock and uniqueness of a material representative}
The causal diamond $J^+(p)\cap J^-(z)$ consists of the events
that can receive a signal from $p$ and send one to $z$.
We call such a diamond a \emph{late central diamond} if both
vertices lie sufficiently late on $\gamma_c$.

\begin{proposition}[Central enthalpy and the material trajectory]\label{prop:clock}
The strip hypothesis implies $\int^T h_c\,\dd s<\infty$.
If the strip also contains all sufficiently late central diamonds,
every fluid worldline $\gamma$ with $I^-(\gamma)=I^-(\gamma_c)$
eventually coincides with the center.
\end{proposition}
\begin{proof}
We use the bound on $R_b$ from Theorem~\ref{thm:shell}. The
proof of that theorem in Section~\ref{sec:shells} uses only the
strip hypothesis and the equations of Section~\ref{sec:conefields}.

The surface clock measures proper time, so
$\dd\eta_b/\dd q=(1-2M_b/R_b+2R_b')^{1/2}$, where
$R_b'=\dd R_b/\dd q$. The Cauchy--Schwarz inequality gives
\begin{align*}
 [\eta_b(q)-\eta_b(q_0)]^2
 &\le (q-q_0)\int_{q_0}^q(1-2M_b/R_b+2R_b')\,\dd q'\\
 &\le (q-q_0)\big[q-q_0+2(R_b(q)-R_b(q_0))\big].
\end{align*}
Both $q$ and $R_b$ stay bounded. Hence the increasing function
$\eta_b$ has a finite limit, even if the surface moves rapidly.
Along each outgoing ray $\eta_c(s)\le\eta_b(q(s))$. The identity
$\dd\eta_c=h_c\,\dd s$ gives the integral bound.

Now suppose the strip contains all sufficiently late central
diamonds and $I^-(\gamma)=I^-(\gamma_c)$ for a fluid worldline
$\gamma$. For every sufficiently late $s$ we can find $z\in\gamma$
with $\gamma_c(s)\ll z\ll\gamma_c(t)$ for some $s<t<T$.
Indeed, $\gamma_c(s)$ lies in the common past, so $\gamma$
meets the open set $I^+(\gamma_c(s))$. Choose $z$ in this
intersection so that $\gamma$ continues beyond $z$. Then $z$
itself lies in the common past. The same inequalities hold for
all later interior points of $\gamma$ if we allow $t$ to increase.
From any point of such a diamond, a signal can reach the
center by central proper time $t$. The bound on the inward
speed therefore gives $R\le(q_*-q(s))/2<2M_b$
throughout the diamond, so the entire diamond lies in the fluid.

For any future-directed causal vector $X$, $|g(e,X)|\le-g(V,X)$.
By \eqref{eq:clocklabel}, the shell label changes by at most
$4\pi R^2n/h$ per unit of fluid time. Integrating along a timelike
curve from $\gamma_c(s)$ to $z$ and using the radius bound,
$n/h\le1/(2b_0)$ and $\eta(z)\le\eta_c(t)$ gives
\[
 N(z)\le\frac{\pi}{2b_0}(q_*-q(s))^2[\eta_c(T^-)-\eta_c(s)]\to0 .
\]
For one fixed late $s$, a whole tail of $\gamma$ thus lies in
the fluid strip, where its label is constant. Applying the bound
to successively later points on this tail as $s\uparrow T$
forces that constant to be zero. Only the center has this label.
\end{proof}

Thus, if the strip contains all late central diamonds, every
material representative of $I^-(\gamma_c)$ eventually coincides
with $\gamma_c$. In a classical development from a Cauchy slice,
uniqueness of the integral curves of the $C^1$ velocity field
extends this agreement back to that slice. The existence of a
representative also requires $\rho_c\to\infty$. The next lemma
shows that under global hyperbolicity the strip contains all
late central diamonds.

\begin{lemma}[The future of the first vertex]\label{lem:diamonds}
Assume the strip hypothesis and global hyperbolicity. Write
$o_0=\gamma_c(s_0)$ for the vertex of the first cone, with
$q(s_0)=q_0$. The open strip $q_0<q<q_*$ is $I^+(o_0)$. Including
the first cone gives $J^+(o_0)$. In particular, the causal diamond
between any two central events in the strip lies in the union of
the cones emitted between those events, including the two bounding
cones.
\end{lemma}
\begin{proof}
The cone charts show that the union of the cones with
$q_0<q<q_*$ is open. At the axis we use the one-sided charts
with all angular directions restored. We first show that a
future-directed causal curve cannot leave this union. Consider
a segment from a point $x$ in the open strip to $y\in\M$.
Before a first exit, $q$ is nondecreasing. If $s_x$ is the
emission time of the cone through $x$, the vertices of all
cones met before the exit lie in the compact set
\[
              J^+(\gamma_c(s_x))\cap J^-(y).
\]
Indeed, each vertex can send a light signal to the segment.
The corresponding emission times stay bounded away from $T$.
Otherwise the central worldline would have an accumulation point
in this compact set as $s\uparrow T$. By strong causality, for
every neighborhood of that point there is a smaller one such
that any causal segment with both endpoints in the smaller one
stays in the larger one. Since the worldline visits the smaller
neighborhood at arbitrarily late times, it eventually stays in
the larger one. The accumulation point would therefore be a
future endpoint in $\M$, contrary to the strip hypothesis.

Thus $q(x)\le q\le q_2<q_*$ before the first exit. The radius
is bounded there as well. For the rotation generators $Z_i$ normalized
as rotations about the three coordinate axes of the unit sphere,
$\sum_{i=1}^3g(Z_i,Z_i)=2R^2$ in the strip. The sum is continuous
on the entire segment, including any putative exit point. For
each finite $R_{\max}$, the cone parametrization, including
angles and vertices, shows that the part of the strip with
$q(x)\le q\le q_2$ and $0\le R\le R_{\max}$ is compact. A first
exit point would therefore still lie in the open strip, which
is impossible.

Each event in the open strip lies in $J^+(\gamma_c(s))$ for
some $s>s_0$. Since $o_0\ll\gamma_c(s)$, the push-up property
places the event in $I^+(o_0)$. Conversely, if $o_0\ll y$, the
openness of $I^-(y)$ gives $\gamma_c(s)\ll y$ for some $s>s_0$.
The preceding argument shows that $y$ lies in the open strip.

Finally, for $z\in J^+(o_0)$ fix $y\in I^+(z)$ and take
$z_i\to z$ with $z\ll z_i\ll y$. All $z_i$ lie in the
open strip. The vertices of the corresponding cones lie in
$J^+(o_0)\cap J^-(y)$, so the same compactness argument bounds
the arrival times of these cones away from $q_*$. The radii of
the $z_i$ are bounded by continuity. Allowing $q=q_0$ in the compact parameter
set now shows that $z$ lies in the strip. The reverse inclusion
follows by tracing the outgoing generators back to their vertices.
Monotonicity of $q$ gives the assertion about diamonds.
\end{proof}

\subsection{Central curvature blowup and density inversion}

\begin{corollary}[Central curvature blowup]\label{cor:centralinv}
Assume the strip hypothesis and the $C^2$ regularity near the
center specified at the start of Section~\ref{sec:pressure}.
If the curvature is unbounded in a parallel frame along the
central geodesic as $s\uparrow T$, then
\[
 \int_{s_0}^T (T-s)\left(\frac{h_{RR}}{h}\right)_{\!c,+}\dd s=\infty .
\]
Here $s_0<T$ is any regular central time, and the derivatives in
$h_{RR}$ are taken at fixed $\eta$. On arbitrarily late levels of
$\eta$, the center is a strict local minimum of the density.
\end{corollary}
\begin{proof}
At the center, any rotation-invariant spatial vector vanishes, as
does any rotation-invariant symmetric trace-free spatial tensor
of rank two. Thus the central acceleration and the electric and
magnetic parts of the Weyl tensor all vanish. The central
worldline is geodesic, and Einstein's equation bounds the
curvature components in a parallel orthonormal frame with time
axis $V$ by $C(\rho_c+p_c)$. Conversely, the identity
$\Ric(V,V)_c=4\pi(\rho_c+3p_c)$ bounds $\rho_c$ by a constant
times the curvature norm in the same frame. Thus unbounded
curvature in a parallel frame along the center is equivalent
to $\limsup_{s\uparrow T}\rho_c=\infty$.
Since $h_c=\sqrt{1+4b_0\rho_c}$, Proposition~\ref{prop:clock}
gives $\int^T\sqrt{\rho_c}\,\dd s<\infty$. The result follows
from Corollary~\ref{cor:clockinv} and the identity
$\Pi_+\,\dd y=D(h_{RR}/h)_{c,+}\,\dd s$.
\end{proof}
In the setting of Definition~\ref{def:visible}, suppose the
central worldline starts in the initial star. Under the strip
hypothesis, if the central density is unbounded, the central
geodesic itself witnesses visibility. Indeed, choose $s_j\uparrow T$
with $\rho_c(s_j)\to\infty$ and use the outgoing cones from
$\gamma_c(s_j)$. Divergence along this sequence suffices for
visibility. For the central worldline to be a material
representative, we need $\rho_c(s)\to\infty$ as $s\uparrow T$.
Section~\ref{sec:shared} treats geodesics off the axis with the
same chronological past as the center.

\subsection{Metric convergence and integral curvature decay}\label{sec:weakgeom}

A finite central enthalpy integral still allows high, narrow
peaks in the central density. How strongly can they focus a
light ray? We return to the radar coordinates of
Section~\ref{sec:radar}, assuming a $C^2$ metric and $C^1$ fluid
fields in regular interior charts as in Section~\ref{sec:low}.
In this subsection, unless we explicitly return to physical units,
we set $r=R/D$ and use $m$ for the physical mass divided by $D$.
The compactness $2m/r$ is invariant under
this rescaling. It extends continuously by zero to the regular
axis since $m=O(r^3)$ at each fixed scale. We write
$\tilde\rho=D^2\rho$, $\tilde p=D^2p$ and $\Omega=e^L$, where
$L$ is the radar conformal exponent. We denote the volume measure
of $g_D$ by $\dd\mu_D$.

We take Euclidean norms of the curvature components in orthonormal
frames with time axis $\Omega^{-1}\pa_t$ (radar frame) or $V_D$
(fluid frame). The relative boost can be large. We measure the
metric itself in Cartesian radar coordinates.

\par\penalty-200
\begin{theorem}[Geometric estimates from escape]\label{thm:weakgeom}
Assume the strip hypothesis for the cold law and the interior
regularity stated above. For each $K\Subset\{t+|\bx|<1\}$ the
central radar chart maps $K$ into the fluid for all sufficiently
small $D$. There exists $A_K>1$ such that, on setting
$I_{D,K}=\int_{T-A_K D}^T h_c\,\dd s$, we have
\begin{gather}
 \|g_D-\mink\|_{C^0(K)}
 +\|2m/r\|_{C^0(K)}
 +\sup_t\int_{K_t}|\Rm[g_D]|_{\rm rad}\,\dd{\rm vol}_{g_D|_t}
 \le C_K I_{D,K}^2,\label{eq:weakgeom}\\
 \big\||\Rm[g_D]|_{\rm fluid}\big\|_{L^q(K,\dd\mu_D)}
 \le C_{K,q}I_{D,K}^2,\qquad 1\le q<2 .\label{eq:fluidcurv}
\end{gather}
Here $K_t$ is the slice of $K$ at time $t$. In \eqref{eq:fluidcurv}
$q$ denotes a Lebesgue exponent, distinct from Bondi time.
Both right-hand sides tend to zero without any assumption on
the rate of central compression.
\end{theorem}

\begin{proof}
Trace an incoming radial light ray backward from the center,
where it arrives at a late proper time $s_+$. In physical units
it satisfies $\dd R/\dd q=-BF_g/2$. At a regular point of the
axis, the physical mass satisfies $m=O(R^3)$, so $F_g\to1$.
The continuous positive extension of $B$ in
Section~\ref{sec:conefields} gives a strictly negative limiting
slope at arrival. Since the same sign holds at every regular point
of the axis, $R$ cannot vanish earlier and then become positive.
The bound on the inward speed gives
\[
 R(q)\le [q(s_+)-q]/2\le(q_*-q)/2<2M_b
\]
on sufficiently late cones. Since $R_b>2M_b$, the ray stays in
the fluid. On each compact interval of late Bondi times, the
right-hand side of the null equation is bounded for $0\le R\le2M_b$.
Thus $R$ has a limit at any putative earlier endpoint in this
interval. The negative slope at the axis rules out a zero limit.
At positive radius the solution extends locally. The ray
therefore meets each sufficiently late outgoing cone $q(s_-)$,
$s_-<s_+$, transversely and exactly once. In regular signed
charts both families of rays have $C^2$ dependence on their
central times, as in Sections~\ref{sec:radar} and~\ref{sec:low}.
This gives the full radar triangle for each compact interval of
sufficiently late central times. We need no uniform bound on the
chart derivatives as $s_+\uparrow T$.

By compactness we can choose $k>1$ sufficiently close to one and
$1-A_K\le t_1<t_2<1$ so that $t_1+kx<t<t_2-kx$ throughout $K$,
where $x=|\bx|$. For small $D$ the full triangle of
Section~\ref{sec:bootstrap} then lies inside the star.
Proposition~\ref{prop:clock} gives $I_{D,K}\to0$.
The estimates follow from the local lemma below.
\end{proof}

\begin{lemma}[Local estimate from the fluid clock]\label{lem:localclock}
Consider a spherical solution of the cold Einstein--Euler system
with a regular center up to a finite proper time $T$, a $C^2$
metric and $C^1$ fluid fields. Assume $\int^T h_c\,\dd s<\infty$.
Fix $k>1$, $A_K>1$ and $1-A_K\le t_1<t_2<1$. Let $K$ be a compact
set strictly between the sloping sides of the triangle in
Section~\ref{sec:bootstrap}. Suppose that for every sufficiently
small $D$ the full radar triangle is embedded in a regular region
of positive density with the signed radial regularity of
Section~\ref{sec:low}. Then \eqref{eq:weakgeom} and
\eqref{eq:fluidcurv} hold on $K$, with constants that may depend
on the triangle. No exterior hypothesis is needed. Moreover, if
$s_D(z)=T-D+Dz$, then on the full triangle
\begin{equation}\label{eq:clockpoint}
 |g_D-\mink|(t,\bx)+2m/r
 \le C_k\left(\int_{s_D(t-kx)}^{s_D(t+kx)} h_c(s)\,\dd s\right)^2 .
\end{equation}
\end{lemma}

\begin{proof}
A small enclosed mass alone tells us little about the focusing
of light near the center. The mass equations
weight the null stresses by $r^2$, whereas the focusing equations
weight them by $r$. To recover the missing power of $r$, we use
the change in the central fluid clock over an interval slightly
longer than the round-trip travel time of a light ray.

On the embedded triangle in the fluid, we apply the regularity
argument of Proposition~\ref{prop:low} at each fixed scale.
The constants below may depend on the fixed cold law.
In null coordinates $u=t-x$, $v=t+x$, write
\[
 a_0=-r_u,\qquad b=r_v,\qquad F=4a_0 b/\Omega^2=1-2m/r .
\]
Let $X=\widetilde{\Stress}_{uu}$, $Y=\widetilde{\Stress}_{vv}$
and $Z=\widetilde{\Stress}_{uv}$ be the components of the rescaled
stress tensor of Section~\ref{sec:bootstrap}. By Euler's equation
and spherical symmetry, $-hV^\flat$ is closed and hence exact on
the simply connected radar triangle. Its potential $\eta$, still
in physical units, satisfies $\dd\eta=-Dh\,g_D(V_D,\cdot)$.
With $\chi=n/h\le1/(2b_0)$ we have
\[
 X=\chi\eta_u^2,\quad Y=\chi\eta_v^2,\quad
 Z=\Omega^2(\tilde\rho-\tilde p)/4,\quad
 \sqrt{XY}=\Omega^2(\tilde\rho+\tilde p)/4.
\]
Both clock derivatives are positive. Starting from the axis,
increase the radial cutoff of Section~\ref{sec:bootstrap} as long as
\[
 |a_0-1/2|+|b-1/2|+|\Omega-1|\le c_k .
\]
For $c_k\le1/8$ we have $r_x=a_0+b$, $r_t=b-a_0$,
$|r_x-1|,|r_t|\le c_k$, $r\asymp x$ and $F\asymp1$.
For any point $P=(t_*,x_*)$ in this region with $x_*>0$, set
\[
 \mathcal T_P=\{0\le x\le x_*,\ |t-t_*|\le k(x_*-x)\},
 \qquad \sigma=\operatorname{osc}_{\mathcal T_P}\eta .
\]
Since the sloping sides are timelike, every point of
$\mathcal T_P$ lies causally between its two vertices on the
axis. Thus $\sigma$ is the difference between the values of
$\eta$ at those vertices, and $2kDx_*\le\sigma\le I_{D,K}$
since $h\ge1$.

\textit{Integrated enthalpy density.}
Particle conservation in these coordinates reads
\[
 \pa_u\mathcal J^u+\pa_v\mathcal J^v=0,\qquad
 (\mathcal J^u,\mathcal J^v)=r^2\chi(\eta_v,\eta_u).
\]
For a nonnegative $C^1$ weight $W_0$ and a constant $\eta_0$, the
divergence of $(\eta-\eta_0)W_0\mathcal J$ in the $(u,v)$ plane is
\[
 2r^2\chi W_0\eta_u\eta_v
 +(\eta-\eta_0)r^2\chi\big((W_0)_u\eta_v+(W_0)_v\eta_u\big).
\]
The first term contains the product of the clock derivatives,
which is independent of the fluid velocity. Throughout the
argument we may excise $x<\varepsilon'$ and let
$\varepsilon'\downarrow0$ with $D$ and the regularization of
the weights fixed. The factor $r^2$ makes the axial flux vanish.

First take $W_0=(r+\varepsilon)^{-1}$ and
$\eta_0=\min_{\mathcal T_P}\eta$. On each sloping side, $u$
and $v$ vary in the same direction, so
$|\eta_v\,\dd v-\eta_u\,\dd u|\le|\dd\eta|$. The absolute flux
is at most $C x_*\sigma|\dd\eta|$, so its integral is bounded by
$C x_*\sigma^2$. The term from differentiating the weight
contributes at most
\[
 C\sigma\iint_{\mathcal T_P}(\eta_u+\eta_v)\,\dd t\,\dd x
 \le C x_*\sigma^2 ,
\]
by integration in $t$ at fixed $x$. Letting $\varepsilon\downarrow0$
in the positive term and using $\chi\eta_u\eta_v=\sqrt{XY}$
and $\dd u\,\dd v=2\,\dd t\,\dd x$ gives
\begin{equation}\label{eq:weightedclock}
 \iint_{\mathcal T_P}r\Omega^2(\tilde\rho+\tilde p)\dd t\,\dd x
 \le Cx_*\sigma^2 .
\end{equation}

The two radial light rays through $P$ cut out the smaller
triangle $\Delta=\{u_0\le u\le v\le v_1\}\subset\mathcal T_P$,
where $u_0=t_*-x_*$ and $v_1=t_*+x_*$. Write $d=v-u_0$ and
$\ell=v_1-u_0$. Near the emission point we need the stronger
estimate
\begin{equation}\label{eq:tipclock}
 \iint_\Delta \frac{r\Omega^2(\tilde\rho+\tilde p)}{d}\,\dd u\,\dd v
 \le C\sigma^2 .
\end{equation}
To prove it, take $\eta_0=\eta(v_1,v_1)$ and
$W_0=[(r+\varepsilon)(d+\varepsilon)]^{-1}$. The multiplier
is nonpositive, so the outward flux on $v=v_1$ is nonpositive.
On $u=u_0$ the outward flux is
$(\eta_0-\eta)W_0 r^2\chi\eta_v\,\dd v$, with integral at most
$C\sigma^2$ since $r\le Cd$ and $\int\eta_v\,\dd v\le\sigma$.
The derivatives of the weight are
\[
 (W_0)_u=\frac{a_0 W_0}{r+\varepsilon},\qquad
 (W_0)_v=-\left(\frac b{r+\varepsilon}
                   +\frac1{d+\varepsilon}\right)W_0 .
\]
The term involving $(W_0)_v$ in the divergence is nonnegative.
The integral of the term involving $(W_0)_u$ is bounded in
absolute value by $C\sigma\iint_\Delta\eta_v/d\,\dd u\,\dd v$.
To estimate the double integral, fix $u$ and change variables
from $v$ to $z=\eta(u,v)$.
Let $s_z$ be the radar time on the axis for which
$\eta(s_z,s_z)=z$. Monotonicity along both null directions gives
$\eta(u,u)\le z\le\eta(v,v)$ and hence $u\le s_z\le v$.
At fixed $z$ the denominator $d$ is at least $s_z-u_0$,
while the interval of admissible $u$ has length at most $s_z-u_0$.
Tonelli's theorem gives
\[
 \iint_\Delta\frac{\eta_v}{d}\,\dd u\,\dd v
 \le\int_{\eta(u_0,u_0)}^{\eta(v_1,v_1)}
       \left(\int_{u_0}^{s_z}\frac{\dd u}{s_z-u_0}\right)\dd z
 \le \sigma .
\]
The inner integral need only be evaluated for $z>\eta(u_0,u_0)$,
since the lower endpoint has measure zero.
Applying the monotone convergence theorem to the positive term
as $\varepsilon\downarrow0$ gives \eqref{eq:tipclock}.

\textit{Mass at the corner.}
An observer at rest in radar coordinates may measure a much higher
energy density than a comoving observer. Write $E,J,S$ for the
covariant time--time, time--radial and radial--radial components
of $\widetilde{\Stress}$ in the orthonormal radar frame.
The null and radar components are related by
\[
 \Omega^2(E,J,S)=(X+Y+2Z,\ Y-X,\ X+Y-2Z).
\]
Thus $0\le S\le E$, $|J|\le E$, and the difference
$E-S=\tilde\rho-\tilde p=D^2 n$ is independent of the boost.

The formula for $\dd m$ in Section~\ref{sec:conefields}, applied
in rescaled units, gives
\[
 m_x=4\pi r^2(E r_x-Jr_t),\qquad
 m_t=4\pi r^2(Jr_x-Sr_t).
\]
Since $r_x>|r_t|$ and $|J|\le E$, we have $m_x\ge0$,
so $m\ge0$ by regularity at the axis. To estimate the energy
crossing the sides of $\mathcal T_P$, use the current obtained
by contracting the stress tensor with $\dd r$. Stress conservation
and \eqref{eq:hess} in rescaled units give
\[
 \dv_{g_D}(\widetilde{\Stress}^{ab}\nabla_b r)
 =-(\tilde\rho-\tilde p)m/r^2-8\pi r\tilde\rho\tilde p
       +2F\tilde p/r\le 2\tilde p/r .
\]
Here the restriction of the stress tensor to the orbit space
has trace $\tilde p-\tilde\rho$ and self-contraction
$\tilde p^2+\tilde\rho^2$. The angular part of $\nabla^2r$ is
$F/r$ times the angular metric, which gives the last term.
The radius $r$ is not differentiable in Cartesian coordinates
at the axis, so we perform the calculation on $x>0$. For each
fixed $D$, the divergence multiplied by the volume density
is $O_D(x)$ near the axis and the inner boundary flux is
$O_D(x^2)$. We can thus let the excised radius tend to zero
before deriving estimates uniform in $D$.

Per unit solid angle, the current multiplied by the volume
density is $r^2(E r_t-Jr_x,Sr_x-Jr_t)$. With respect to
$\dd x$, the lower and upper sides have outward conormals
$(-1,k)$ and $(1,k)$, respectively. On either side the flux
density is bounded below by
\[
 r^2[(kS-E)r_x-(k+1)E|r_t|]\ge r^2(c_* E-C_kD^2)
\]
with $c_*>0$. Indeed, $kS-E=(k-1)E-kD^2 n$, and $E\ge D^2 b_0 n^2$
gives $D^2n\le\nu E+D^2/(4b_0\nu)$. Choose
$\nu=(k-1)/(2k)$ and $c_k\le(k-1)/[8(k+1)]$.
Then we can take $c_*=(k-1)/4$.
The bound $Dx_*\le\sigma$ absorbs the integrated error
$O_k(x_*^3D^2)$ into $O_k(x_*\sigma^2)$.
The volume integral of the divergence is bounded above by
$2\iint_{\mathcal T_P}r\Omega^2\tilde p\,\dd t\,\dd x$.
By \eqref{eq:weightedclock} the sum of the two side integrals
of $r^2 E\,\dd x$ is therefore at most $C_k x_*\sigma^2$.
Along the two sides the mass identities give
\[
 |m_x\pm k m_t|
 =4\pi r^2\big|(E\pm kJ)r_x-(J\pm kS)r_t\big|\le C_k r^2 E .
\]
Integrating from the axis to $P$ gives
\begin{equation}\label{eq:corner}
                    0\le 2m(P)/r(P)\le C_k\sigma^2 .
\end{equation}
For every $P'\in\mathcal T_P$ off the axis we have
$\mathcal T_{P'}\subset\mathcal T_P$, so the oscillation of
$\eta$ on $\mathcal T_{P'}$ is at most $\sigma$. Thus the same
bound holds throughout $\mathcal T_P$, including the axis by
continuity.

\textit{Focusing along the two light rays.}
We now know that $F$ is close to one. To control the individual
factors in $F=4a_0b/\Omega^2$, we use the equations of
Section~\ref{sec:bootstrap} in the form
\begin{align*}
 m_v&=2\pi F r^2(Y/b+Z/a_0),&
 -m_u&=2\pi F r^2(X/a_0+Z/b),\\
 \pa_v\log(2a_0/F)&=4\pi rY/b,&
 -\pa_u\log(2b/F)&=4\pi rX/a_0 .
\end{align*}
Away from the axis, the first line controls the right-hand sides
of the second. To recover a power of $r$ near the axis, we use
the $v$ component of stress conservation. Per unit solid angle
the volume density is $\Omega^2 r^2/2$. Multiplying the $u$ and
$v$ components of $\widetilde{\Stress}^{a}{}_{v}$ by this density
gives $-r^2Y$ and $-r^2Z$, respectively. Accounting for the
derivatives of $g_{uv}$ and the angular metric in the divergence
formula gives
\[
 \pa_u(r^2Y)+\pa_v(r^2Z)=2L_v r^2 Z-\Omega^2rb\tilde p .
\]
Divide this identity by $b$ and set $P_+=r^2Y/b$ and $Q_+=r^2Z/b$.
Substituting
$b_u=-\Omega^2m/(2r^2)+4\pi r Z$ and $b_v=2L_v b-4\pi rY$
cancels the $YZ$ terms and gives
\begin{equation}\label{eq:nullcurrent}
 \pa_u P_++\pa_v Q_+=-r\Omega^2\tilde p+
                    \frac{\Omega^2m}{2br^2}P_+ .
\end{equation}
Take $w_\varepsilon=(d+\varepsilon)^{-1}-(\ell+\varepsilon)^{-1}$.
This weight vanishes on $v=v_1$. The axial flux vanishes, and
the outward flux on $u=u_0$ enters with a minus sign. Integrating
the weighted divergence and moving the mass term to the left gives
\[
 \int_{u=u_0} w_\varepsilon P_+\,\dd v
 +\iint_\Delta w_\varepsilon\frac{\Omega^2 m}{2br^2}P_+\,\dd u\,\dd v
 =\iint_\Delta\left(w_\varepsilon r\Omega^2\tilde p+
                 \frac{Q_+}{(d+\varepsilon)^2}\right)\dd u\,\dd v .
\]
Both terms on the left are nonnegative. Since $r\le Cd$,
$Q_+/d^2\lesssim r\Omega^2(\tilde\rho+\tilde p)/d$.
Thus \eqref{eq:tipclock} bounds the right-hand side by $C\sigma^2$.
Letting $\varepsilon\downarrow0$ and applying monotone convergence
yields $\int_{u=u_0}wP_+\,\dd v\le C\sigma^2$ with $w=1/d-1/\ell$.
On the first half of the outgoing ray, $d\le\ell/2$, so
$w\ge1/(2d)$. Since $r\asymp d$, the estimate controls the
integral of $rY/b$ on this half of the ray. On the second
half, the inequalities $r\gtrsim x_*$ and $m_v\gtrsim P_+$ bound
the integral by $Cm(P)/x_*$. By \eqref{eq:corner}, this is at
most $C_k\sigma^2$.
The reflection $(u,v,\eta)\mapsto(-v,-u,-\eta)$ interchanges
$a_0$ with $b$ and $X$ with $Y$. The reflected clock still
increases in both null directions and has the same oscillation.
Applying the estimate to the reflected triangle therefore bounds
the integral of $rX/a_0$ on the incoming ray.

The logarithms $\log(2a_0/F)$ and $\log(2b/F)$ vanish on the axis.
To bound $a_0$ and $b$, we integrate the logarithmic derivatives
along the two rays to $P$ and use \eqref{eq:corner}. The identity
$\Omega^2=4a_0 b/F$ then bounds $\Omega$. Since the triangles
are nested, the same estimates hold along the radial segment
from the axis to $P$ at $t=t_*$. Integrating $r_x=a_0+b$
gives
\[
 |a_0-1/2|+|b-1/2|+|\Omega-1|+|r/x-1|
 \le C_k\sigma^2
\]
at $P$. Since $\sigma\le I_{D,K}\to0$, this improves the initial
bound $c_k$ for all sufficiently small $D$. By continuity the
estimate extends to the full triangle. In Cartesian coordinates
the spatial metric has radial eigenvalue $\Omega^2$ and tangential
eigenvalues $(r/x)^2$. This proves \eqref{eq:clockpoint}.

\textit{Curvature on a radar slice.}
The angular sectional curvature is $2m/r^3$, the mixed components
are given by $-\nabla_o^2r/r$, and the radial sectional curvature
is $4\Omega^{-2}L_{uv}=2m/r^3-4\pi(\tilde\rho+\tilde p)$.
By \eqref{eq:hess}, the curvature norms in the radar and fluid
frames are bounded by $C(E+m/r^3)$ and $C(\tilde\rho+m/r^3)$,
respectively.
On a full time slice $0\le x\le x_{\max}$ of the enclosing
triangle, $m_x\gtrsim r^2 E$ and \eqref{eq:corner} give
\[
 \int_0^{x_{\max}}\!\left(E+\frac{m}{r^3}\right)r^2\,\dd x
 \lesssim m(t,x_{\max})+\int_0^{x_{\max}}\frac{m}{r}\,\dd x
 \le C_K I_{D,K}^2 .
\]
Here $x_{\max}$ is uniformly bounded and $r\asymp x$. The spatial
volume element is $\Omega r^2\,\dd x\,\dd\omega$, where
$\dd\omega$ is the area element on the unit sphere. This proves
the last estimate in \eqref{eq:weakgeom}.

\textit{Curvature in the fluid frame.}
The determinant $XY-Z^2=\Omega^4\tilde\rho\tilde p/4$ of the
$(u,v)$ block of the stress tensor is independent of the boost.
It appears when we multiply the current in \eqref{eq:nullcurrent}
by $m$, since
\[
m_u P_++m_v Q_+=-\frac{8\pi r^4}{\Omega^2}(XY-Z^2)
 =-2\pi\Omega^2 r^4\tilde\rho\tilde p .
\]
Integrating the divergence of $(mP_+,mQ_+)$ gives the exact
balance
\[
\begin{aligned}
 &\iint_\Delta \Omega^2\big(2\pi r^4\tilde\rho\tilde p
                       +m r\tilde p\big)\,\dd u\,\dd v
       +\int_{v=v_1}m Q_+\,\dd u\\
 &\hspace{15mm}=\int_{u=u_0}mP_+\,\dd v+
   \iint_\Delta\frac{\Omega^2}{2b}(m/r)^2 P_+\,\dd u\,\dd v .
\end{aligned}
\]
All terms are nonnegative. By nesting and \eqref{eq:corner},
$m/r\lesssim_k\sigma^2$ on $\Delta$. Moreover, $m_v\gtrsim P_+$
and $m(u,u)=0$ give
$\int_u^{v_1} P_+(u,v)\,\dd v\lesssim m(u,v_1)
\lesssim_k\ell\sigma^2$ on every outgoing segment.
The two terms on the right are thus $O_k(\ell^2\sigma^4)$
and $O_k(\ell^2\sigma^6)$, respectively.

On $\Delta'=\Delta\cap\{x\ge\ell/6\}$ we have $r\asymp\ell$,
$m/r^3\lesssim_k\sigma^2/\ell^2$ and
$\dd\mu_D=\tfrac12\Omega^2r^2\,\dd u\,\dd v\,\dd\omega$.
The cold law gives $\rho\le2p$ for $b_0n\ge1$ and
$\rho\le2/b_0$ otherwise. Hence
$\tilde\rho^2\le2\tilde\rho\tilde p+4D^4/b_0^2$.
For sufficiently small $D$ we have
$D\ell\lesssim\sigma\le I_{D,K}\le1$, so
\[
 \int_{\Delta'\times S^2}|\Rm[g_D]|_{\rm fluid}^2\,\dd\mu_D
 \lesssim \ell^{-2}\iint_\Delta r^4\tilde\rho\tilde p\,\dd u\,\dd v
             +\ell^4D^4+\sigma^4
 \lesssim \sigma^4 .
\]
The spacetime volume of this region is $O(\ell^4)$. H\"older's
inequality therefore bounds the integral of the $q$-th power
of the curvature norm by $C\ell^{4-2q}\sigma^{2q}$.

For each sufficiently small dyadic band $d_0\le x\le2d_0$,
choose null triangles of width $\ell=6d_0$ with corners at
$x_*=3d_0$ spaced $d_0$ apart in time. For each point in the
band there is a corner with $|t-t_*|\le d_0/2$, while
$x_*-x\ge d_0$. Thus the regions $\Delta'$ cover the band.
Retain only the triangles for which $\Delta'$ meets $K$. Since
$K$ has positive distance from the sloping sides of the fixed
triangle, all retained corners lie inside it for sufficiently
small $d_0$. The intervals cut out by $\mathcal T_P$ on the
axis have length $6kd_0$ and overlap at most $\lceil6k\rceil+1$
times. Thus each increment of the central clock contributes
only a bounded number of times per band. Writing $\sigma_P$
for the oscillation of $\eta$ on $\mathcal T_P$, we obtain
$\sum_P\sigma_P\le C_k I_{D,K}$ by monotonicity of $\eta_c$,
and hence $\sum_P\sigma_P^{2q}\le(C_k I_{D,K})^{2q}$.
The sum of $d_0^{4-2q}$ over the bands converges for $q<2$.
Away from the axis, finitely many regions $\Delta'$ with corners
slightly farther out cover the compact remainder. This proves
\eqref{eq:fluidcurv}.
\end{proof}

At $q=2$ the factor $d_0^{4-2q}$ equals one, so summing over
the bands no longer yields an $L^2$ estimate across the axis.
For the metric and compactness, we can extend the estimates to
regions that approach the incoming null boundary as $D$ decreases.

\begin{corollary}[Approaching the incoming null boundary]\label{cor:thin}
Under the assumptions of Theorem~\ref{thm:weakgeom}, let
$0<\lambda_D<1/2$, $\lambda_D\to0$ and $D^4/\lambda_D\to0$.
Uniformly on $-1\le u\le v\le1-2\lambda_D$,
\[
 |g_D-\mink|+2m/r
 \le C\left[\left(\int_{T-4D}^T h_c\,\dd s\right)^2
                         + D^2/\sqrt{\lambda_D}\right]\to0 .
\]
We take the metric norm in Cartesian radar coordinates. We make
no claim at $v=1$.
\end{corollary}
\begin{proof}
We use the notation of the proof of Lemma~\ref{lem:localclock}.
As the sides of the triangle approach null rays, the coefficient
$k-1$ in the lower bound for the stress flux tends to zero.
We retain the exact weights of the two null stresses.
Take $\lambda=\lambda_D$, $k=1+\lambda$, $t_1=-3$ and
$t_2=1-\lambda$. Since $x\le1$ in the stated region, we have
$t-kx=u-\lambda x\ge t_1$ and $t+kx=v+\lambda x\le t_2$.
The triangle thus contains the region, and
$\sigma\le\int_{T-4D}^T h_c\,\dd s$ throughout.
The preceding ray construction applies to the whole interval
$[T-4D,T-\lambda D]$ for each sufficiently small $D$.
Repeat the continuity argument with cutoff constant $1/8$.
The clock bounds \eqref{eq:weightedclock} and \eqref{eq:tipclock}
remain uniform as $k$ decreases to one, since the flux estimates
use only monotonicity of $\eta$ along the sides.

On the lower timelike edge, contracting the current with
$(-1,k)$ gives the outward stress flux per unit $x$,
\[
 \frac{2r^2}{\Omega^2}
 \left[\lambda b X+(k+1)a_0Y-
             \big(\lambda a_0+(k+1)b\big)Z\right].
\]
For the upper edge, interchange $(X,b)$ and $(Y,a_0)$.
Since $Z=\Omega^2D^2n/4$ and
$(XY)^{1/4}=(\Omega D/2)\sqrt{n+2b_0 n^2}$, we obtain
\[
 Z\le CD(XY)^{1/4}\le CD\lambda^{-1/4}(\lambda X+Y)^{1/2}.
\]
By Young's inequality the flux on the lower edge is at least
$c_* r^2(\lambda X+Y+Z)-C r^2D^2/\sqrt\lambda$ for some fixed
$c_*>0$. Along this edge $\dd u/\dd x=\lambda$ and
$\dd v/\dd x=k+1$, so the derivative of the mass satisfies
$|\lambda m_u+(k+1)m_v|\le C r^2(\lambda X+Y+Z)$.
The reflected bounds hold on the upper edge. The divergence
estimate now gives
\[
 2m(P)/r(P)\le C(\sigma^2+x_*^2D^2/\sqrt\lambda)
\]
with a uniform constant. In the focusing argument this affects
only the estimate on the half of each ray farther from the axis.
Since $x_*$ is bounded and $D^2/\sqrt\lambda\to0$, the continuity
argument again extends the bounds to the full triangle.
\end{proof}

\section{Uniform bounds on shells away from the center}\label{sec:shells}
We return to the physical variables of Section~\ref{sec:conefields}.
A shell with fixed label $N$ encloses the same particles
throughout the collapse. How close can it come to the center
if the arrival times of outgoing light rays at infinity remain
bounded?

\begin{theorem}[Fixed material shells]\label{thm:shell}
Under the strip hypothesis, for every $0<\nu\le N_b$ there are
constants $r_\nu>0$ and $C_\nu<\infty$ such that on
$\nu\le N\le N_b$,
\[
 R\ge r_\nu,\qquad \rho\le C_\nu,\qquad |U|+|\Gamma|+W+W^{-1}\le C_\nu .
\]
The surface radius stays bounded. No bound on the central
compression is assumed.
\end{theorem}
We first estimate the influx of particles through small spheres.
The two families of sound rays then allow us to bound the enthalpy
and the radial motion separately.

\subsection{A lower bound on the radius of a material shell}
On any regular cone $N(q,r)=O(r^3)$ as the physical radius
$R=r$ tends to zero. The implied constant may diverge as
$q\uparrow q_*$. We prove the weaker but uniform estimate
\[
 \sup_{q_0\le q<q_*}N(q,r)=o(r)\qquad (r\downarrow0).
\]

The same fluid that crosses a sphere focuses outgoing light.
With $K_0=1/(2b_0)$ we have $n/h\le K_0$, so
\eqref{eq:clocklabel} and \eqref{eq:mass} give
\[
 N_R=4\pi R^2 n/W,\qquad
 (\log B)_R=4\pi Rnh/W^2,\qquad
 N_R^2\le 4\pi K_0 R^3(\log B)_R .
\]
Inward motion increases $N$ at fixed $R$. The speed bound
$\pa_qR|_N\ge-BF_g/2\ge-B/2$ and the identity
$N_q=-N_R\,\pa_qR|_N$ imply
\[
 (N_q)_+\le B N_R/2,\qquad
 (N_q)_+^2\le \pi K_0 R^3 B B_R .
\]
Even if $B_R$ is large, $B^2$ increases by at most one along a
cone. For $0<r<M_b$ the annulus $[r,2r]$ lies entirely in the
fluid, so the Cauchy--Schwarz inequality gives
\[
 \int_r^{2r}(N_q)_+\,\dd R
 \le\left(\pi K_0\int_r^{2r} R^3\dd R
                   \int_r^{2r} B B_R\dd R\right)^{1/2}
 \le\sqrt{15\pi K_0/8}\ r^2 .
\]
Integrate in $q$ from $q_1$ to $q_2$, with
$q_0\le q_1<q_2<q_*$. The radial average of $N$ on the annulus is
at most $N(q_1,2r)$ on the first cone and at least $N(q_2,r)$ on
the second. Hence
\begin{equation}\label{eq:inward}
 N(q_2,r)\le N(q_1,2r)+\sqrt{15\pi K_0/8}\,(q_2-q_1)r .
\end{equation}
For fixed $q_1$, regularity gives $N(q,r)=O_{q_1}(r^3)$ uniformly
on $[q_0,q_1]$. Dividing \eqref{eq:inward} by $r$, taking the
supremum over $q_1<q_2<q_*$ and then taking the upper limit as
$r\downarrow0$, we obtain
\[
 \limsup_{r\downarrow0}\ \sup_{q_0\le q<q_*}\frac{N(q,r)}r
 \le\sqrt{15\pi K_0/8}\,(q_*-q_1).
\]
Letting $q_1\uparrow q_*$ proves the uniform $o(r)$ bound.
We may therefore choose $r_\nu>0$ so that $N(q,r_\nu)<\nu$ on
every cone. Every shell with $N\ge\nu$ stays outside this sphere.

\subsection{Density and velocity along incoming sound rays}\label{sec:in}

A sound ray moves inward or outward relative to the fluid. In
either case its areal radius may increase if the fluid moves
outward fast enough. In this subsection and the next, $s$ is a
sign, with $s=+1$ for the outgoing direction and $s=-1$ for the
incoming direction. We use the characteristic fields $K_s$ and
the enthalpy variable $E$ defined by
\[
 K_s=V+s c e,\qquad
 E=\exp(2\operatorname{arctanh}c)=\frac{1+c}{1-c}=(1+c)^2 h .
\]
Then $h\le E\le4h$. To see why $E W^s$ is useful along $K_s$,
let $\mathfrak a=g(\nabla_V V,e)$ and
$\mathfrak b=g(\nabla_e V,e)$ denote the radial acceleration
and radial expansion. Since $\dd\log E=c\,\dd\log n$,
Euler's equation and particle conservation give
$K_s\log E=-c(\mathfrak b+2U/R)-s\mathfrak a$.
Equation~\eqref{eq:hess} gives
\[
 \nabla^2 R(V,V)=-m/R^2-4\pi Rp,\quad
 \nabla^2 R(e,e)=m/R^2-4\pi R\rho,\quad \nabla^2 R(V,e)=0.
\]
Differentiating $W=(V+e)R$ yields
$K_s\log W=\mathfrak a+s c\mathfrak b+
\nabla_o^2 R(K_s,V+e)/W$. The acceleration and radial expansion
therefore cancel in $K_s\log(EW^s)$, leaving
\begin{equation}\label{eq:soundflux}
 K_s\log(E W^s)=-\frac{2cU}{R}
 -\frac{s}{W}\left[(1-sc)\frac m{R^2}+4\pi R(p+s c\rho)\right].
\end{equation}
\sub{The surface term and the incoming bound}
The constants $C_\nu$ may depend on $\nu$, the star and the
initial cone. In the incoming direction $K_-q=(1+c)/(BW)$.
Using $2UW=W^2-F_g$ in \eqref{eq:soundflux} gives, on $N\ge\nu$,
\[
 \frac{K_-\log(E/W)}{K_- q}=
 \frac{B}{1+c}\left[\frac{c(1-W^2)}R
        +\frac{(1-c)m}{R^2}+4\pi R(p-c\rho)\right]\le C_\nu .
\]
Here $p/\rho=c^2/(2-c^2)\le c$, $Bm\le M_b$ and $R\ge r_\nu$.
Since $K_sN=s\,4\pi R^2 n c$, tracing an incoming ray backward
takes us to larger shell labels. On any compact interval of $q$,
the slope $K_-R/K_-q=BW(U-c\Gamma)/(1+c)$ stays bounded on
$N\ge\nu$ and extends continuously to the surface. The ray
therefore reaches the initial cone or first meets the surface,
where $c=0$. At that first contact we need only an upper bound
on $E/W$. No continuation of the ray through vacuum is required.

At the surface $E_b=1$, and the pressure force points outward or
vanishes. To check the sign, put $f=R-R_b(q)$. Since
$R_b'=B_bW_bU_b$ and $e(q)=-1/(BW)$, we have
$(ef)_b=\Gamma_b+R_b'/(B_bW_b)=W_b>0$.
An integral curve of $-e$ starting at the surface thus enters
the fluid. For local existence, extend this continuous vector
field across the surface and use the fact that it points strictly
inward there. Along the curve $\log h$ starts at zero and is
nonnegative.
Its derivative $-e\log h=\mathfrak a$ has a continuous one-sided
limit, so $\mathfrak a_b\ge0$.

In the interior $VW=\mathfrak a W-m/R^2-4\pi Rp$.
Integrating along a shell at fixed $0<N<N_b$ gives
\[
 W(q,N)-W(q_0,N)=
 \int_{q_0}^q \big[BW(\mathfrak a W-m/R^2-4\pi Rp)\big](q',N)
      \,\dd q' .
\]
The integrand is jointly continuous in $q'$ and $N$ up to the
surface on each compact interval $[q_0,q]$. We can therefore pass
to the limit $N\uparrow N_b$ under the integral. It follows that
$W_b$ is differentiable even though we assume no differentiability
of the velocity across the vacuum boundary.
Since $B_b=1$ and $R_b>2M_b$, we obtain
\[
 \frac{\dd W_b}{\dd q}
 =W_b(\mathfrak a_b W_b-M_b/R_b^2)\ge-\frac{W_b}{4M_b} .
\]
Integrating the inequality for $\dd\log W_b/\dd q$ over the
finite Bondi time interval bounds $1/W_b$. Thus $E/W$ is bounded
at the surface and, by compactness, on the part of the initial
cone with $N\ge\nu$. Integrating the incoming estimate from
either boundary gives $E/W\le C_\nu$ throughout $N\ge\nu$.

\subsection{Mass growth along outgoing sound rays}\label{sec:out}

The incoming estimate still allows $W$ and $h$ to grow together.
It does, however, bound $\Stress_{RR}=(n/h)(h/W)^2$ on $N\ge\nu$
since $n/h\le K_0$. This also gives a bound on the mass.
Indeed, $m\le M_b$ for $R\ge2M_b$ by Section~\ref{sec:conefields}.
For $r_\nu\le R<2M_b$ with $N(q,R)\ge\nu$, every shell between
radii $R$ and $2M_b$ has label at least $\nu$. On this interval,
\eqref{eq:masscone} gives $m_R\ge-4\pi R\Stress_{RR}m$.
Integrating inward from $2M_b$ yields
\[
 m(q,R)\le M_b\exp\left(4\pi\int_R^{2M_b}
                         z\Stress_{RR}(q,z)\,\dd z\right).
\]
Hence $m$ and $|F_g|$ are bounded on $N\ge\nu$.

How does the enclosed mass change as an outgoing sound
ray crosses a fixed range of shell labels? Fix $0<2\nu<N_b$.
Write $Y=EW$, and let $A_\nu$ and $M_\nu$ be upper bounds for
$E/W$ and $m$, respectively, on $N\ge\nu$. Then $Y\le A_\nu W^2$.
Consider an interior point $P$ with $N(P)\ge2\nu$ and
\[
 Y(P)>\max\left\{A_\nu,\ \sup_{N\ge\nu}Y(q_0,N)\right\}.
\]
At $P$ we have $W>1$. Wherever $W>1$,
$U=(W^2-F_g)/(2W)>0$ since $F_g\le1$. All terms on the
right-hand side of \eqref{eq:soundflux} for $s=+1$ are then
nonpositive.

Trace the outgoing sound ray backward from $P$. As long as
$W>1$, $Y$ is nondecreasing in the backward direction. If $W$
first fell to one while $N\ge\nu$, we would have
$Y\ge Y(P)>A_\nu$, contradicting $Y\le A_\nu W^2$.
Thus throughout this segment $Y\ge Y(P)$ and
$W\ge\sqrt{Y(P)/A_\nu}$. The choice of $Y(P)$ rules out contact
with the initial cone. Also $K_+q=(1-c)/(BW)>0$ and $K_+N>0$
in the interior. Tracing the ray backward keeps $N\le N(P)<N_b$,
away from the vacuum boundary. Continuation on the compact
region $q_0\le q\le q(P)$, $\nu\le N\le N(P)$ therefore
brings the ray to $N=\nu$.

By \eqref{eq:mass}, the mass gain per unit increase in enclosed
particle number along the future-directed ray satisfies
\begin{equation}\label{eq:massgain}
 \frac{K_+m}{K_+N}
 =\frac{(\rho-p/c)W+(\rho+p/c)F_g/W}{2n}
 \ \ge\ \tfrac38 W-C_\nu .
\end{equation}
Indeed, $(\rho-p/c)/n=1-c/[2(1+c)]\ge3/4$, whereas
$(\rho+p/c)/n\le C h$ and $h/W$ is bounded.
Integrating along the ray from label $\nu$ to $2\nu$ gives
\[
 M_\nu\ge m|_{N=2\nu}-m|_{N=\nu}
    \ge\nu\left(\tfrac38\sqrt{Y(P)/A_\nu}-C_\nu\right).
\]
This bounds $Y(P)$ independently of $P$. At all remaining
interior points with $N\ge2\nu$, the threshold itself bounds $Y$.
Continuity at each regular $q$ extends the bound to the surface.

Given any $0<\nu_0\le N_b$, choose $0<2\nu<\nu_0$. The two
estimates bound $E/W$ and $EW$ on $N\ge\nu_0$, including the
surface. Their product bounds $E^2$ and hence $\rho$.
As $E\ge1$, they also bound $W$ and $W^{-1}$. The identities
$2U=W-F_g/W$ and $2\Gamma=W+F_g/W$ give the bounds on $U$
and $\Gamma$. In particular, $R_b'=B_bW_bU_b$ is bounded on
the finite interval of Bondi time, so $R_b$ stays
bounded. This proves Theorem~\ref{thm:shell}.\hfill$\square$

These bounds on the fluid variables do not preclude blowup
of their derivatives at the onset of a shock.

\section{Curvature blowup and the central endpoint}\label{sec:endpoint}

A geodesic can cross many material shells on its way to a
singularity. If the enclosed particle number $N$ tends to zero
along the geodesic, must the area $4\pi R^2$ of the corresponding
spheres also tend to zero? Even when $R\to0$, showing that the
geodesic and the center have the same chronological past requires
a causal argument. Can every event in the chronological past of
the geodesic send a signal to the center before $T$? We call the
components of $\Rm$ in a parallel orthonormal frame along the
geodesic the \emph{parallel curvature}.

\begin{theorem}[Localization of parallel curvature blowup]\label{thm:pp}
Assume the strip hypothesis and extend $N$ by $N_b$ in the exterior.
Let $\lambda$ be a future-directed causal geodesic. Assume that
$\lambda$ has finite proper time if it is timelike and finite
affine length if it is null. Suppose that a tail of $\lambda$
lies in the strip, possibly in the exterior, and that
$q\uparrow q_*$ along this tail.
If the parallel curvature is unbounded toward the endpoint, then
$N\to0$ and $R$ has a finite limit. If this limit is positive,
then $m\to0$ and the parallel curvature is absolutely integrable
along the tail with respect to proper time or affine parameter,
as appropriate. In this case both sound directions point toward
increasing $R$ along a sequence of points on the geodesic
approaching the endpoint.
\end{theorem}

Unbounded but integrable curvature is compatible with
Definition~\ref{def:visible}. To check the hypotheses on the
geodesic tail, consider a globally hyperbolic development and let
$\lambda$ witness a visible curvature endpoint $P$. Suppose the
first vertex $o_0$ of the strip belongs to $P$. Then a tail of
$\lambda$ lies in $I^+(o_0)$, hence in the open strip by
Lemma~\ref{lem:diamonds}. The argument in
Section~\ref{sec:geodesic} bounds $R$ along this tail using
the finite parameter length and the upper bound on $q$.
In particular, it applies before we know that $q\to q_*$.

If $q$ stayed bounded away from $q_*$, the bound on $R$ would
confine the tail to a compact part of the strip. By strong
causality the geodesic would then have a future endpoint there,
as in Lemma~\ref{lem:diamonds}. Near this point choose a regular
chart with a temporal coordinate $t$
increasing toward the future. For the tangent $X=\dd\lambda/\dd a$,
causality gives
$|X|\le C\,\dd t/\dd a$ in the Euclidean coordinate norm.
Thus $\int |X|\,\dd a<\infty$. Since the connection is continuous,
parallel transport and its inverse stay bounded by Gronwall's
inequality. The curvature is locally bounded, including its
one-sided limits at the surface, as we verify below. This
contradicts the assumed blowup of the parallel curvature. Hence
$q\uparrow q_*$. The argument uses $o_0\in P$ in addition to the
condition $P\cap\Omega_0\ne\varnothing$ in
Definition~\ref{def:visible}.

\subsection{Localization by enclosed particle number}\label{sec:geodesic}

Complete the null pair $L,\underline L$ of
Section~\ref{sec:conefields} to a frame by adjoining an
orthonormal angular basis. The Euclidean norm of the curvature
components in this frame satisfies
\begin{equation}\label{eq:curv}
 |\Rm|_{\rm frame}\le C\left(m/R^3+nh/W^2+n+nh W^2\right).
\end{equation}
Indeed, the angular sectional curvature is $2m/R^3$. For the
sectional curvature $K_o$ of the orbit space, we have
$\Ric(V,V)=-K_o-2\nabla_o^2R(V,V)/R$. Thus \eqref{eq:hess}
and Einstein's equation give $K_o=2m/R^3-4\pi(\rho+p)$.
For the mixed components
$-\nabla_o^2R/R$, use \eqref{eq:hess}, $\rho-p=n$ and
$2nh\le nh/W^2+nh W^2$. In vacuum only the mass term remains.
At the surface $m\to M_b$, $n\to0$ and $W$ has a finite positive
limit on each regular cone. Thus the curvature components
have matching one-sided limits there. Wherever $N$ is bounded
away from zero, the shell estimates bound the right-hand side
of \eqref{eq:curv} uniformly.
The radial null frame is $C^1$ across the surface by
Section~\ref{sec:conefields}. We must still control the boost
between this frame and a parallel one.

\sub{Crossing a fixed range of shell labels}
Let $a$ denote proper time for a timelike geodesic and an affine
parameter for a null geodesic. Write $X$ for its tangent and set
$\epsilon_0=-g(X,X)\in\{0,1\}$. A dot denotes differentiation
with respect to $a$. Since $R+q/2$ is nondecreasing and $q$ is
bounded, $R$ would tend to infinity if it were unbounded.
The surface radius stays bounded by Theorem~\ref{thm:shell},
so the geodesic would eventually remain in the Schwarzschild
exterior. There the conserved energy $\mathcal E_0$ and angular
momentum $\ell$ give
\[
 \dot R^2=\mathcal E_0^2-F_g(\epsilon_0+\ell^2/R^2)
 \le\mathcal E_0^2 .
\]
Thus the geodesic cannot escape to infinity over a finite
parameter interval. Both $R+q/2$ and $q$ are therefore bounded
and nondecreasing, so $R$ has finite total variation and a
finite limit.

Suppose $\limsup N>0$. Choose $0<2\nu<N_b$ so that $N>2\nu$
at arbitrarily late times. In the band $\nu\le N\le2\nu$ the
surface radius bounds $R$ from above. Theorem~\ref{thm:shell}
then bounds $N_R=4\pi R^2 n/W$ and $N_q=-N_R BWU$.
Each full crossing of this band requires
$\int(|\dot R|+\dot q)\,\dd a\ge\nu/C$. Since only finitely many
such crossings are possible, $N\ge\nu$ on a tail. On this tail
$R$ is bounded away from zero.

\sub{Parallel transport}
Write $X=\alpha L+\beta\underline L+X_{\rm ang}$.
The coefficients $\beta=B\dot q/2$ and $\alpha=\dot R+F_g\beta$
are nonnegative. Both are integrable since $q$ and $R$ have
finite total variation and the factors $B$ and $F_g$ are bounded.
Causality gives $|X_{\rm ang}|\le2\sqrt{\alpha\beta}$.
The orbit connection satisfies
$\nabla_L L=(\log B)_R L$ and
$\nabla_{\underline L}L=B^{-1}(BF_g)_R L$.
In the latter coefficient the terms containing $\Stress_{RR}$
cancel in $F_g(\log B)_R+2m/R^2-2m_R/R$ by
\eqref{eq:mass}--\eqref{eq:masscone}. Including the
angular component gives
\[
 \nabla_X L=
 \big[\alpha(\log B)_R+\beta(2m/R^2-4\pi Rn)\big]L
 +X_{\rm ang}/R .
\]
The radial coefficient is integrable by Theorem~\ref{thm:shell}
and the vacuum equations. The angular term is integrable since
$|X_{\rm ang}|\le\alpha+\beta$ and $R$ stays away from zero.
As we approach the surface from the interior, $(\log B)_R\to0$
and $B^{-1}(BF_g)_R\to2M_b/R_b^2$. These limits agree with the
exterior values. This calculation uses no bound on $B_q$.
Metric compatibility fixes the radial part of
$\nabla_X\underline L$, whose angular part is $-F_gX_{\rm ang}/R$.
Project the geodesic onto the unit sphere and choose a parallel
orthonormal frame along the projected path. Divide the frame
vectors by $R$. Their covariant derivatives along the
geodesic have no angular component, and metric compatibility
makes the radial components of these derivatives integrable.
Gronwall's inequality bounds the change of frame and its inverse.
Equation~\eqref{eq:curv} would then bound the parallel curvature,
a contradiction. This proves $N\to0$.

\subsection{Vanishing particle number at positive radius}\label{sec:annulus}

A sphere of fixed area could enclose fewer and fewer particles
as the inner shells spread out. To show that the enclosed mass
also tends to zero, we must control the energy of these particles.
Recall $E=(1+c)/(1-c)$ and $K_\pm=V\pm c e$ from
Section~\ref{sec:in}.

\sub{A bound along incoming sound rays away from the axis}
Fix $r_0>0$. We claim that $E/W\le C(r_0)$ in the fluid for
$R\ge r_0$, however small $N$ may be. For $R\ge r_0/2$, the
estimate in Section~\ref{sec:in} gives
$(K_-\log(E/W))/(K_-q)\le C(r_0)$
since $Bm\le M_b$. Suppose $E/W\to\infty$ along a sequence with
$R\ge r_0$. Regularity on compact intervals of $q$ forces
$q\to q_*$. From each point trace the incoming sound ray back
to a fixed late cone, the surface or $R=r_0/2$, whichever it
meets first. Integrating the bound over the finite range of $q$
shows that $E/W\to\infty$ uniformly along these segments.
Regularity on the fixed cone and the surface bounds in
Theorem~\ref{thm:shell} exclude the first two possibilities.

A ray traced back to $R=r_0/2$ would have to travel outward
by at least $r_0/2$ in the future direction. Since $K_-\eta=h\ge1$,
\[
 K_-R=\frac{1+c}{2(E/W)}-\frac{BF_g}{2}K_-q
 \le\frac{K_-\eta}{E/W}+C(r_0)K_-q .
\]
On each cone $\eta$ lies between its central and surface values.
The proof of Proposition~\ref{prop:clock} therefore bounds the
range of $\eta$ on the strip. On a segment from $q_1$ to $q_2$,
the outward displacement is at most
\[
 \frac{\eta(q_2)-\eta(q_1)}{\inf_{\rm segment}(E/W)}
       +C(r_0)(q_2-q_1),
\]
where $\eta$ is evaluated along the ray. Choose the fixed cone
so late that the second term is less than $r_0/4$. The first
term tends to zero along the sequence, a contradiction.

Integrating \eqref{eq:mass} along the cone to the surface gives
$-\log B=\int_N^{N_b}(h/(RW))(q,N')\,\dd N'$.
Since $h/W\le E/W$ and $R$ increases along the cone, $B$ is
bounded away from zero for $R\ge r_0$. The inequality
$Bm\le M_b$ then bounds $m$ and $|F_g|$ there.

\sub{Uniform decay of mass at small particle number}
On the initial cone, regularity at the center gives $F_g>0$
for all sufficiently small shell labels. Along each such shell
$F_g$ remains positive. At a first zero we would have $U=W/2>0$
and $V F_g=(2m/R^2+8\pi R p)U>0$, whereas the derivative at
a first zero would be nonpositive. In particular, $m\le r_0/2$
wherever $R\le r_0$ on these shells.

For $R>r_0$ we use the fact that a shell can gain mass only
while contracting. Indeed, in the interior $\pa_q m|_N\ge0$
implies $U\le0$ by \eqref{eq:mass}, hence $W\le1$. At such points
\[
 \pa_N m|_q=\frac{m_R}{N_R}
 =\tfrac12(W+F_g h/W)\le C(r_0).
\]
Regularity at the axis also bounds this derivative on the
initial cone for small labels. Choose $C$ larger than both bounds.
On $[q_0,q_2]\times[0,N_2]$ with $q_2<q_*$ and $N_2$ small,
the function $m-r_0/2-CN$ is negative on the initial cone and
the axis. At a positive maximum we would have $R>r_0$.
Taking the two partial derivatives from the left gives
$\pa_q m|_N\ge0$ and $\pa_N m|_q\ge C$ even at the upper
right corner, contradicting our choice of $C$.
Thus $\sup_q m(q,N)\le r_0/2+CN$. First send $N\downarrow0$
and then $r_0\downarrow0$ to obtain uniform decay.

\sub{Evacuation of an annulus}
On every compact annulus of positive radii, $N_R=4\pi R^2n/W$
is bounded in the fluid since $2b_0 n/W\le E/W$. Extending $N$
by $N_b$ in the vacuum gives a $C^1$ function across the surface,
since $N_R$ and $N_q=-N_R BWU$ both tend to zero there on compact
intervals of $q$. The estimate $(N_q)_+\le BN_R/2$ of
Section~\ref{sec:shells} therefore holds throughout the annulus.
For each fixed $R$ the function $N-Cq$ is nonincreasing, with $C$
independent of $R$ on the annulus. Hence
$N_*(R)=\lim_{q\uparrow q_*}N(q,R)$ exists. The uniform Lipschitz
bound in $R$ gives continuity of $N_*$ and uniform convergence
on the annulus.

If $N\to0$ along a path with $q\uparrow q_*$ and $R\to R_*>0$,
then $N_*(R_*)=0$. By radial monotonicity $N_*=0$ on $(0,R_*]$.
Consequently $N,m\to0$ uniformly on every $[r_0,R_*]$ with
$0<r_0<R_*$.

\subsection{Integrability of curvature at positive limiting radius}

Suppose $R\to R_*>0$ along the geodesic in Theorem~\ref{thm:pp}.
Since $N\to0$, a tail of the geodesic lies in the fluid, with
$m\to0$, $F_g\to1$ and $E/W$ bounded. Since $h\le E$ and
$n/h\le1/(2b_0)$, the null stress component
$nh/W^2=(n/h)(h/W)^2$ in \eqref{eq:curv} stays bounded.
Rapid outward motion could still amplify
the opposite component $nhW^2$.

\sub{Parallel frames at large fluid velocity}
As before, $\alpha$ and $\beta$ are integrable because $R$ and
$q$ have finite total variation and $B$ and $F_g$ are bounded. Since
$(\log B)_R=4\pi Rnh/W^2$, the only term in the formula for
$\nabla_X L$ that needs a new bound is $n\beta$. We use the
fluid clock. The bound $1/W\le E/W$ keeps $W$ away from zero, so
\[
 \dot\eta=h(\alpha/W+\beta W)\ge C^{-1}n\beta .
\]
The finite range of $\eta$ gives $\int n\beta\,\dd a<\infty$,
and the parallel transport argument of Section~\ref{sec:geodesic}
applies.

Since $X$ is parallel and the change of frame is bounded,
$\alpha$ and $\beta$ are bounded as well.
Moreover, $\beta$ is bounded away from zero. For timelike
or nonradial geodesics this follows from
$4\alpha\beta=\epsilon_0+\ell^2/R^2$, where $\ell=R|X_{\rm ang}|$
is conserved by spherical symmetry. For incoming radial null
geodesics it follows from $X=\beta\underline L$ and the bound
on the inverse change of frame. A radial null tangent cannot
switch between null directions off the axis, and the outgoing
direction would make $q$ constant. Thus $\int n\,\dd a<\infty$.

\sub{The remaining null stress}
By \eqref{eq:mass}--\eqref{eq:masscone},
\[
 Lm=2\pi R^2(n+F_g nh/W^2),\qquad
 \underline Lm=-2\pi R^2(F_g n+nh W^2).
\]
The first expression is integrable along the geodesic. The
second is eventually nonpositive. Integrating
$\dot m=\alpha Lm+\beta\underline Lm$ and using $m\to0$
therefore gives $\int(-\beta\underline Lm)\,\dd a<\infty$.
The lower bounds on $\beta$ and $R$ yield
$\int nh W^2\,\dd a<\infty$. By \eqref{eq:curv},
$\int|\Rm|_{\rm pp}\,\dd a<\infty$.

The term $nhW^2$ must be unbounded. Otherwise $n$ and hence
the parallel curvature would be bounded. Since $h\le CW$, we must
have $W\to\infty$ along a sequence of points approaching the
endpoint. Even a sound signal directed inward in the fluid
frame then moves toward larger radii. Indeed,
$(1-c)W=(1+c)/(E/W)$ is bounded away from zero, so
\[
 U-c\Gamma=\tfrac12[(1-c)W-(1+c)F_g/W]>0
\]
for sufficiently large $W$. Here $\Gamma>0$, so $U+c\Gamma>0$
as well. This proves Theorem~\ref{thm:pp}.\hfill$\square$

\subsection{Velocity growth on an evacuated annulus}\label{sec:evac}

How fast must the fluid move to empty an annulus?
Define $R_e=\sup(\{R>0:N_*(R)=0\}\cup\{0\})$. The bound on the
surface radius makes $R_e$ finite. By continuity and monotonicity
of $N_*$, the set of positive radii where it vanishes is $(0,R_e]$.
If the geodesic in Theorem~\ref{thm:pp} has a positive limiting
radius $R_*$, then $R_e\ge R_*$. In this subsection $a$ and $b$
denote fixed radii.

\begin{theorem}[Velocity on an evacuated annulus]\label{thm:evac}
Under the strip hypothesis, suppose $R_e>0$. Fix $0<a<b<R_e$
and set $\tau(q)=\int_q^{q_*} B(z,a)\,\dd z\asymp q_*-q$.
Then uniformly for $a\le R\le b$ as $q\uparrow q_*$,
\begin{equation}\label{eq:fan}
 n(q,R)\longrightarrow0,\qquad
 \sqrt{\tau(q)}\,U(q,R)\longrightarrow\sqrt{(R_e-R)/2}.
\end{equation}
In particular,
\[
 \lim_{q\uparrow q_*}\tau(q)\int_a^b U^2\,\dd R
                   =\tfrac12\int_a^b(R_e-R)\,\dd R>0 .
\]
Consequently, a geodesic as in Theorem~\ref{thm:pp} cannot
have a positive limiting radius if $U$ is square-integrable
with respect to $\dd q\,\dd R$ up to $q_*$ on every compact
annulus of positive radii that lies in
the fluid for all sufficiently late $q$.
\end{theorem}

\begin{proof}
An outgoing sound ray crosses shells in order of increasing
particle number. It must therefore leave any annulus on which
the shell labels tend uniformly to zero. We use its travel time
to determine the leading term of $H=EW$ at the starting point.
The travel time of the incoming sound ray from the same point
bounds $I=E/W$ there. Together these estimates allow us to recover
the density and the velocity separately.

For $R\ge a/2$ in the fluid, Section~\ref{sec:annulus} gives
$I\le C_0$ and bounds $B^{-1}$, $m$ and $|F_g|$. Constants with
subscript $a$ may depend on this lower bound for the radius
and on the fixed strip. Both rays start at $(q,R)$ with
$R\in[a,b]$. All $o(1)$ estimates are uniform in the starting
radius as $q\uparrow q_*$. Since $K_\pm q=(1\mp c)/(BW)$ and
$K_\pm R=U\pm c\Gamma$, the radial speeds with respect to $q$ are
\begin{equation}\label{eq:flights}
 \frac{K_+R}{K_+q}=\frac B2(H^2/E-F_g),\qquad
 \frac{K_-R}{K_-q}=\frac B2(E/I^2-F_g).
\end{equation}
Wherever these speeds are positive, \eqref{eq:mass} gives
\begin{equation}\label{eq:acmass}
 \frac{K_\pm m}{K_\pm R}=4\pi R^2
                \frac{\pm c\rho\Gamma-pU}{U\pm c\Gamma}.
\end{equation}

\textit{A lower bound for $H$.}
Choose $b<d<R_e$. If the outgoing ray starts sufficiently late,
it cannot reach $R=a/2$ since its slope is at least $-1/2$. It
must reach $R=d$ before $q_*$. Indeed, $[a/2,d]$ eventually
lies in the fluid and $N\to0$ uniformly there. If the ray
remained in this annulus, regularity on compact intervals of $q$
would allow us to continue it to every later cone. Then $N$
would tend to zero along the ray, contradicting $K_+N>0$.

Whenever $H>C_0$, we have $W^2=H/I>1$, hence $U>0$ and
$K_+\log H\le0$ by \eqref{eq:soundflux}. Until the ray first
reaches $d$, the labels are small and $F_g>0$. Thus
\eqref{eq:flights} bounds the speed by
$\max(C_0,H_{\rm start})^2/2$, where the subscript denotes
evaluation at $(q,R)$. To cover a distance of at least $d-b$
in time at most $q_*-q$, we must therefore have
\[
 H_{\rm start}^2\ge 2(d-b)/(q_*-q)
\]
for all sufficiently late starts. Varying $a$ and $b$ gives
$H\gtrsim(q_*-q)^{-1/2}$ on each compact subinterval of $(0,R_e)$.

\textit{Outgoing travel time.}
Continue along the outgoing ray from $(q,R)$ as long as $H$
exceeds a large fixed threshold, even beyond $d$.
Since $W^2\ge H/C_0$, we have $U\asymp W$ and $R$ increases.
By Theorem~\ref{thm:shell}, choosing the threshold sufficiently
large restricts $N$ to the range of small labels where $0<F_g\le1$.
Here $K_+R=U+c\Gamma\ge U\gtrsim W$ and
$(p+c\rho)/W^2\le (n/h)(h/W)^2\le C_a$.
Dividing \eqref{eq:soundflux} by $K_+R$ gives
\[
 0\le-\frac{K_+\log H}{K_+R}
 \le C_a\left(c+\frac m{W^2}+\frac{p+c\rho}{W^2}\right)\le C_a .
\]
The bound on the surface radius limits the increase in $R$,
so integration gives $H\ge c_a H_{\rm start}$ for a fixed
$c_a>0$. If the ray starts sufficiently late, this estimate
precludes both a first drop to the threshold and contact with
the surface, where $H$ remains bounded. The ray thus continues
up to $q_*$ with a finite limiting radius $R_+$.

As the starting time tends to $q_*$, $H\to\infty$ uniformly
along these rays. Theorem~\ref{thm:shell} then gives $N=o(1)$
and the mass estimate of Section~\ref{sec:annulus} gives $m=o(1)$.
Along each fixed ray the label increases from a positive value.
Since the radius stays in a compact subinterval of $(0,\infty)$,
uniform convergence of $N$ and continuity of $N_*$ give
\[
 0<N(q,R)\le \lim_{z\uparrow q_*}N(z,R(z))=N_*(R_+).
\]
Here $R(z)$ is the radius along the ray. As the starting time
$q$ tends to $q_*$, the uniform bound $N=o(1)$ along the rays
gives $N_*(R_+)=o(1)$. Thus $R_+>R_e$ for each such ray, yet
$R_+\to R_e$ uniformly over the starting annulus, since
$N_*(R_e+\varepsilon)>0$ for each $\varepsilon>0$.

We now sharpen the estimate on $H$. Since $\Gamma\ge U>0$,
\eqref{eq:acmass} and the calculation in \eqref{eq:massgain} give
\[
 \frac{K_+m}{K_+R}\ge 4\pi R^2\frac{c\rho-p}{1+c}
                       \ge \frac{3\pi a^2}{2}\,c n .
\]
The mass is uniformly $o(1)$, so $\int c n\,\dd R=o(1)$
along the ray. For the cold law, $c^2=2b_0 n/(1+2b_0n)$ gives
\[
 c^3\le 2b_0 c n,\qquad n\le c^2/(2b_0)+cn,\qquad
 E-1=2c+4b_0(1+c)n .
\]
Since the radial interval has bounded length, H\"older's
inequality and the first bound give $\int c\,\dd R=o(1)$.
The other two relations then give $\int(n+c+E-1)\,\dd R=o(1)$. Since
$(p+c\rho)/W^2\le C_a n$,
integrating the bound on the logarithmic derivative gives
$H/H_{\rm start}=1+o(1)$ uniformly along the entire ray.

At a point $(z,r')$ on the ray, with $z$ the cone time,
\[
 0\le\log\frac{B(z,r')}{B(z,a)}
       =\int_{N(z,a)}^{N(z,r')}\frac h{RW}\,\dd N
       \le C_a N(z,r')=o(1).
\]
This estimate allows us to use the same time variable $\tau$
at every radius in the annulus. Integrating the reciprocal of
the first speed in \eqref{eq:flights} gives
\begin{equation}\label{eq:outtime}
 H_{\rm start}^2\tau(q)
 =\int_R^{R_+}\frac{2B(z,a)}{B(z,r')}
 \left(\frac{H_{\rm start}}H\right)^2
 \frac{E\,\dd r'}{1-F_g E/H^2}
 =2(R_e-R)+o(1).
\end{equation}
Here $E/H^2=1/(HW)\to0$ uniformly, and $E-1$ tends to zero
in radial $L^1$.

\textit{Incoming travel time.}
For sufficiently late $q$, even the incoming sound rays move
outward on $[a,d]$. Indeed,
$H\gtrsim(q_*-q)^{-1/2}$ and $I\le C_0$ imply $W\to\infty$
and $E/I^2=W/I\to\infty$ uniformly. Thus
$U-c\Gamma=\frac12(1-c)W(1-F_g I^2/E)\asymp(1-c)W$.
As long as the ray remains in $[a,d]$, we have
$0<U-c\Gamma\le\Gamma$ and $(1-c)^{-1}\le E$.
Using these bounds in \eqref{eq:acmass} and \eqref{eq:soundflux}
gives
\[
 -\frac{K_-m}{K_-R}\ge 4\pi a^2 c n,\qquad
 \left|\frac{K_-\log I}{K_-R}\right|
 \le C_a\left(cE+\frac{E}{W^2}(m+p+c\rho)\right).
\]
Since the mass decreases along the ray from a starting value
of $o(1)$ and remains nonnegative, the first bound again gives
$\int(n+c+E-1)\,\dd R=o(1)$. In the second bound,
$E/W^2=I/W\to0$ uniformly. Also $cE\le c+E-1$ and
\[
 \frac{E(p+c\rho)}{W^2}\le n\frac hE I^2\le C_0^2 n .
\]
The integral of the absolute value of the logarithmic derivative
is therefore $o(1)$. In particular, $I/I_{\rm start}=1+o(1)$
uniformly on every such segment, whether or not the ray has
reached $d$.

If a sufficiently late incoming ray never reached $d$, it would
continue to every later cone within $[a,d]$. The bound on
$I/I_{\rm start}$ would keep $I$ bounded away from zero along
this particular ray.
Thus $E^2=HI\to\infty$. Since $E\le4h$ and
$p=(h-1)^2/(4b_0)$, eventually $p\gtrsim E^2$. At cone time
$z$ the rate of mass loss would satisfy
\[
 -\frac{K_-m}{K_-q}
 =4\pi R^2\frac{BW}{1+c}(pU+c\rho\Gamma)
 \gtrsim E^2W^2=H^2\gtrsim(q_*-z)^{-1}.
\]
The integral of this lower bound diverges, contradicting
$m\ge0$. Hence the ray reaches $d$, and its travel time gives
\[
 \tau(q)\ \ge\ I_{\rm start}^2\int_R^d
 \frac{2B(z,a)}{B(z,r')}\left(\frac I{I_{\rm start}}\right)^2
 \frac{\dd r'}{E(1-F_g I^2/E)}
 =I_{\rm start}^2[2(d-R)+o(1)] .
\]
Here we used the same estimate on $B$ as for the outgoing ray
and the convergence $1/E\to1$ in radial $L^1$. Since $HI=E^2$
at the common starting point, \eqref{eq:outtime} gives
\[
 1\le E_{\rm start}^4\le
 \frac{2(R_e-R)+o(1)}{2(d-R)+o(1)} .
\]
At fixed $d$ we have $d-R\ge d-b>0$. Thus
\[
 \limsup_{q\uparrow q_*}\sup_{a\le R\le b} E(q,R)^4
 \le 1+\frac{R_e-d}{d-b}.
\]
Letting $d\uparrow R_e$ gives $E\to1$ and $n\to0$ uniformly
on $[a,b]$. Now \eqref{eq:fan} follows from \eqref{eq:outtime},
$W=H/E$ and $2U=W-F_g/W$.
Since $\tau(q)\asymp q_*-q$, the integral of $U^2$ over the
annulus and the remaining interval of $q$ diverges.
\end{proof}

What does an observer at fixed areal radius $R\in[a,b]$ and
fixed angles see? By the estimate on $B$ and the limit $F_g\to1$,
the observer's remaining proper time satisfies
\[
 \int_q^{q_*} B(z,R)\sqrt{F_g(z,R)}\,\dd z\sim\tau(q).
\]
The observer measures the fluid speed $U/\Gamma$, which approaches
one from below since $\Gamma^2-U^2=F_g$. The divergent quantity
$U=VR$ measures the change in areal radius per unit of
\emph{fluid} proper time. Weighting $U^2$ by the vanishing
density could conceal the divergence of its integral. Whether a
star can develop such an evacuated annulus remains open.

\subsection{When a geodesic and the center have the same past}\label{sec:identify}

Let $\lambda$ be a future-directed causal geodesic with a tail
in the strip along which $q\uparrow q_*$. Every sufficiently late
cone from the center meets $\lambda$. If $p\ll\gamma_c(s)$, some
later central event thus lies in the causal past of a point of
$\lambda$. The push-up property gives
$I^-(\gamma_c)\subseteq I^-(\lambda)$. For the reverse inclusion,
we ask whether light sent inward from a slightly smaller radius
on the same cone can reach the axis before $q_*$.

If the geodesic eventually stays off the axis, then $\dot q>0$
on that tail. Indeed, $\dot q=0$ would force an outgoing null
tangent with zero angular momentum. Conservation of angular
momentum and continuity of the nonzero tangent would then keep
the geodesic on the outgoing branch and hence on a single cone,
contrary to $q\uparrow q_*$. Write $R_\lambda(q)$ for its radius.
The incoming null slope is $-b/2$, where $b=BF_g$. We measure
the separation of the geodesic and an incoming ray in the
variable $R^{1-\mu}$, $0\le\mu<1$. The rate at which this
separation can decrease is controlled by
\begin{equation}\label{eq:amu}
 A_\mu(q)=\tfrac12\sup_{0<R\le R_\lambda(q)}
                       [b_R(q,R)-\mu b(q,R)/R]_+ .
\end{equation}
Here $b_R$ denotes differentiation at fixed $q$. Regularity and
positivity of $b$ near the axis make $A_\mu$ locally bounded.

\begin{proposition}[Central identification]\label{prop:id}
Under the strip hypothesis, let $\lambda$ be as above and
suppose $R\to0$ along $\lambda$. If $\lambda$ meets the axis at
arbitrarily late times, then $I^-(\lambda)=I^-(\gamma_c)$.
If $\lambda$ eventually stays off the axis, the same conclusion
holds provided that for some $\mu\in[0,1)$ and some late $q_1$,
\begin{equation}\label{eq:gapcost}
 \liminf_{q\uparrow q_*} R_\lambda(q)^{1-\mu}
              \exp\left(\int_{q_1}^q A_\mu(z)\dd z\right)=0 .
\end{equation}
In particular, it suffices that $A_\mu\in L^1(\dd q)$, or that
$F_g\ge f_0>1/2$ between the axis and the geodesic on all late cones.
\end{proposition}
\begin{proof}
Given $p\in I^-(\lambda)$, choose a sufficiently late point
$z\in\lambda$ with $p\ll z$. Any subsequent visit to the axis
gives $p\in I^-(\gamma_c)$. Otherwise, move slightly inward
along the outgoing generator through $z$, remaining in the open
set $I^+(p)$. From the resulting point send an incoming null ray
and denote its radius by $R_i(q)$. While $0<R_i<R_\lambda$,
we have $R_i'=-b(q,R_i)/2$ and $R_\lambda'\ge-b(q,R_\lambda)/2$,
where primes denote differentiation with respect to $q$. Thus
$Y=R_\lambda^{1-\mu}-R_i^{1-\mu}$ satisfies
\[
 Y'\ge-\frac{1-\mu}{2}
 \int_{R_i}^{R_\lambda}R^{-\mu}(b_R-\mu b/R)\,\dd R
 \ge-A_\mu Y .
\]
Hence $Y\exp(\int_{q_1}^q A_\mu)$ is positive and nondecreasing
from the time of emission. The radius of the ray remains strictly
less than that of $\lambda$, so the ray can be continued on compact
intervals of $q$ until it meets the axis. If it remained off the axis
until $q_*$, the inequality $Y\le R_\lambda^{1-\mu}$ would
contradict \eqref{eq:gapcost}. Thus $p\in I^-(\gamma_c)$.

For the criterion in terms of $F_g$, the radial equations give
$b_R=B(2m/R^2-4\pi Rn)$, hence $R b_R/b\le(1-F_g)/F_g$
wherever $F_g>0$. With $\mu=(1-f_0)/f_0\in[0,1)$, the assumed
lower bound on $F_g$ gives $A_\mu=0$.
\end{proof}

Theorem~\ref{thm:weakgeom} controls $2m/R$ on compact subsets
of the open rescaled past cone. Applying that estimate here would
require knowing where $\lambda$ lies relative to the cone.

\sub{When does the endpoint have a material representative?}
In a globally hyperbolic development, suppose that the
chronological past $P$ of a geodesic witnessing visibility
contains the first vertex $o_0$. Any material representative of
$P$ has a tail in $I^+(o_0)$, hence in the open strip by
Lemma~\ref{lem:diamonds}. Its label $N$ is constant there. If
the label were positive, Theorem~\ref{thm:shell} would bound the
density along the representative, contrary to the required
density blowup. Thus the representative must follow the center.
It must reach arbitrarily late central times,
since the density stays bounded on compact intervals before $T$.
Consequently, if the central fluid worldline starts in the
initial star, $P$ admits a material representative exactly when
\[
 P=I^-(\gamma_c)\qquad\text{and}\qquad
 \rho_c(s)\to\infty\quad(s\uparrow T).
\]
Indeed, when both conditions hold, the central worldline itself
is a representative.

In particular, if the witnessing geodesic has a positive limiting
radius as in Theorem~\ref{thm:pp}, then $P$ has no material
representative. The past $P$ contains $I^-(\gamma_c)$. It also contains
events in the strip just to the timelike past of the geodesic,
with $q$ arbitrarily close to $q_*$ and $R$ bounded away from
zero. For $q$ sufficiently close to $q_*$, no signal from such
an event can reach the center before $T$. It would have to stay
in the strip, where $\dd R\ge-\dd q/2$ would require $2R\le q_*-q$.

\subsection{Density inversion for a geodesic with the central past}\label{sec:shared}

A geodesic witnessing visibility of the central endpoint may
encounter unbounded curvature off the axis. Even in this case we
can detect density inversion in the region that receives light
from the center and can send it back before $T$. For late $s_0$
define
\[
 \Delta_{s_0}=\bigcup_{s_0<t<T}
 \bigl(J^+(\gamma_c(s_0))\cap J^-(\gamma_c(t))\bigr).
\]
Throughout this subsection we assume the strip hypothesis and
global hyperbolicity. By Lemma~\ref{lem:diamonds} the diamonds
in this union lie in the strip, with $q\ge q(s_0)$ and
$R\le(q_*-q)/2$. For sufficiently late $s_0$ they lie in the
fluid, and Theorem~\ref{thm:shell} gives
$\sup_{\Delta_{s_0}}N\to0$ as $s_0\uparrow T$.
Thus $F_g>0$ by Section~\ref{sec:annulus} and
$\Gamma=(W^2+F_g)/(2W)>0$.

\sub{Geodesics with the central past}
A null geodesic may lie on the boundary of its own chronological
past. To include this case, let $\lambda$ be any future-directed
causal geodesic with $I^-(\lambda)=I^-(\gamma_c)$. For fixed
late $s_0$, equality of the two pasts places a tail of $\lambda$
in $I^+(\gamma_c(s_0))$, hence in the open strip by
Lemma~\ref{lem:diamonds}. Each point $z$ of that tail is the
limit of a sequence of points $z_i\ll z$ in this chronological
future. Since $z_i\in I^-(\lambda)=I^-(\gamma_c)$, each $z_i$
lies in $\Delta_{s_0}$. Thus the tail lies in
$\overline{\Delta_{s_0}}$ within the regular strip, even for
a null witness. The bounds $q\ge q(s_0)$ and $2R\le q_*-q$
extend to this closure by continuity. Letting $s_0\uparrow T$ gives
$q\to q_*$ and $R\to0$ along $\lambda$.

\sub{Clock levels in central diamonds}
Consider the diamond with vertices $\gamma_c(s_0)$ and
$\gamma_c(t)$. On each intervening cone, the incoming light ray
to the upper vertex determines the largest radius in the diamond.
Indeed, by Lemma~\ref{lem:diamonds}, every return path stays
in the strip. A path starting farther out stays strictly outside
the incoming ray up to $q(t)$. To see this, write $Z$ for the
radius of the path minus the ray's radius at the same $q$.
While $Z>0$ we have $\dd Z\ge-C Z\,\dd q$ along the path, since
$\dd R\ge -BF_g\,\dd q/2$ and $(BF_g)_R$ is bounded on compact
regions of the regular strip. Thus $Z$ cannot vanish.
Conversely, every point at a smaller radius on the cone lies
in the diamond, since its outgoing generator meets that ray.

To compare densities on a single level of the fluid clock, follow
$-e$ inward. Since
$(-e)q=1/(BW)$, the slope is
\[
 \frac{\dd R}{\dd q}=-BW\Gamma=-B(F_g+W^2)/2<-BF_g/2 .
\]
The radius decreases faster than it would along an incoming null
ray at the same event. Comparing the two slopes shows that the
path stays in the diamond even if it starts on the boundary.
Continuation in this compact diamond brings the path to the axis
no later than $q(t)$. Along the reverse path, $R$ increases strictly and
therefore identifies the comparison sphere uniquely.

\begin{lemma}[Curvature in late central diamonds]\label{lem:ppdiamond}
If $\rho$ is bounded on some $\Delta_{s_0}$, every future-directed
causal geodesic $\lambda$ with $I^-(\lambda)=I^-(\gamma_c)$ has
bounded parallel curvature on a tail.
\end{lemma}
\begin{proof}
On each of the clock levels just described,
$\dd m/\dd R=4\pi R^2\rho$ by \eqref{eq:mass}. Integration from
the axis gives $m\le(4\pi/3)R^3\sup_{\Delta_{s_0}}\rho$.
Since $2R\le q_*-q(s_0)$ throughout $\Delta_{s_0}$, we can
increase $s_0$ to ensure $F_g\ge1/2$. Set $q_1=q(s_0)$.

\textit{Fluid velocity.}
Bounded density gives $1\le E\le E_0$ and $c\le c_{\max}<1$.
Along outgoing sound rays, \eqref{eq:soundflux} gives
\[
 \frac{K_+\log(EW)}{K_+q}
 =\frac{B}{1-c}\left[
 \frac{c(F_g-W^2)}R-(1-c)\frac m{R^2}-4\pi R(p+c\rho)\right].
\]
The term containing $1/R$ has a favorable sign for both large
and small values of $EW$. When $EW\ge E_0$, we have $W\ge1$ and
the right-hand side is nonpositive. When $EW\le1/2$, we have
$W\le1/2$ and $F_g-W^2>0$, so $m=O(R^3)$ gives a lower bound
$-CR$ for the right-hand side.

Trace each outgoing sound ray back to $q_1$ or the axis.
It remains in the causal past of the upper vertex and, while
$q\ge q_1$, in the causal future of the lower vertex. Compactness
of the diamond allows continuation. The initial cone is regular
and $W=1$ at the axis. Integrate the two inequalities on the
intervals where $EW$ exceeds $E_0$ or falls below $1/2$,
respectively. Since the range of $q$ is finite, $EW$ stays
bounded above and away from zero. This bounds $W,W^{-1},U,\Gamma$.
By continuity these bounds extend to the tail of $\lambda$ in
the closure of $\Delta_{s_0}$.

\textit{Parallel frames.}
The unit tangent of an observer at fixed areal radius and
fixed angles is the normalized Kodama vector~\cite{Kodama},
\[
 K=(\Gamma V-Ue)/\sqrt{F_g}=(B\sqrt{F_g})^{-1}\pa_q .
\]
The boost from the fluid frame is bounded, since
$-g(K,V)=\Gamma/\sqrt{F_g}$. Thus \eqref{eq:curv} bounds the
curvature in an orthonormal frame with time axis $K$.

In this frame $|\nabla K|\le CR$. Indeed, on the orbit space
$(\sqrt{F_g}K)^\flat$ is the Hodge dual of $\dd R$ up to sign.
The volume form is parallel, and \eqref{eq:hess} gives
$\nabla_o^2R=O(R)$. Differentiating $F_g=|\nabla R|^2$ gives
the same bound for $\dd F_g$. Angular derivatives of $K$ vanish
since $KR=0$. The parity of the fields in a signed radial
coordinate ($U$ odd, $\Gamma$ even) gives a $C^1$ extension of
$K$ across the axis.

For $X=\dd\lambda/\dd l$ with affine parameter $l$, the
nonnegative measure
\[
 -g(K,X)\,\dd l=B\sqrt{F_g}\,\dd q+\dd R/\sqrt{F_g}
\]
has finite integral. Indeed, $q$ and $R+q/2$ are bounded and
nondecreasing, so $R$ has finite total variation, and
$1/2\le F_g\le1$. A geodesic tangent to the axis stays there
by uniqueness. The isotropy argument in the proof of
Corollary~\ref{cor:centralinv} bounds its curvature.
All other axis crossings are isolated. The identity holds on
both sides of each crossing. Since $q$ and $R$ are continuous,
neither differential has an atom at the crossing. For a parallel
future-directed unit timelike vector $Z_0$, we have
\[
 \left|\frac{\dd}{\dd l}\log[-g(K,Z_0)]\right|
 \le C R[-g(K,X)],
\]
since the Euclidean norm of a causal vector in this frame is at
most $\sqrt2$ times its absolute time component. Integration
bounds the boost and hence the parallel curvature.
\end{proof}

\begin{theorem}[Inversion at a visible central endpoint]\label{thm:shared}
Assume the strip hypothesis of Section~\ref{sec:escape},
global hyperbolicity and $C^2$ regularity of the metric and
fluid near the central worldline. If $I^-(\gamma_c)$ is a
visible curvature endpoint, then there exist times $s_j\uparrow T$
and spheres of radii $R_j\downarrow0$, each on the fluid clock
level through $\gamma_c(s_j)$, such that
\[
                  \rho(\eta_c(s_j),R_j)>\rho_c(s_j).
\]
In particular, the density cannot be radially nonincreasing
throughout the central diamonds on every sufficiently late
clock level.
\end{theorem}
\begin{proof}
If $\rho_c$ is unbounded as $s\uparrow T$, then by
Proposition~\ref{prop:clock} and Corollary~\ref{cor:clockinv}
the center is a strict local density minimum at arbitrarily late
times. Each such central event lies in the interior of a diamond
with earlier and later central vertices. We may therefore choose
comparison spheres inside these diamonds with radii tending to zero.

If $\rho_c$ remains bounded, a geodesic witnessing visibility
must still have unbounded parallel curvature. By the contrapositive of
Lemma~\ref{lem:ppdiamond}, the density is unbounded on each
sufficiently late $\Delta_{s_0}$. Choose points in these sets
whose densities tend to infinity as $s_0\uparrow T$. Their radii
tend to zero, and their clock levels meet the center between
$s_0$ and $T$. Passing to a subsequence proves the claim.
Along this sequence, the ratio of the density on the comparison
sphere to the central density tends to infinity. The sign of the
density Hessian at the center remains undetermined.
\end{proof}

\section{What remains to be proved for a cold star}\label{sec:questions}

\subsection{Pressure and compression on two time scales}

Suppose the strip hypothesis holds and we have identified the
visible endpoint with the chronological past of the central
worldline. Does a singular fluid profile survive the rescaling?
Under the hypotheses below, two estimates at the center are
necessary and sufficient for a strong central profile.
Recall that $a=\dd\log n_c/\dd y$ and $\Pi=D^2(h_{RR}/h)_c$,
where $y=\log(D_0/D)$.

\begin{corollary}[Two tests at the central endpoint]\label{cor:route}
Assume the strip hypothesis for the cold law and the central
$C^2$ regularity of Section~\ref{sec:pressure}. Suppose the
central fluid worldline $\gamma_c$ starts in the initial star
and $P=I^-(\gamma_c)$ is a visible curvature endpoint.
Then $\gamma_c$ has the strong profile property with
$\rho_c\to\infty$ if and only if there exist $y_0$ and $L>0$
such that
\begin{align}
 \lim_{\ell\downarrow0}\ \sup_{\substack{y\ge y_0\\0\le r\le\ell}}
 \left|\int_y^{y+r}\Pi(z)\,\dd z\right|&=0,\label{eq:open1}\\
 \liminf_{y\to\infty}\int_y^{y+L}a(z)\,\dd z&>0.\label{eq:open2}
\end{align}
Thus \eqref{eq:open1} and \eqref{eq:open2} suffice for $P$
to be matter-driven. They are also necessary for $P$ to be
matter-driven under global hyperbolicity or, more generally,
whenever the strip contains all sufficiently late central diamonds.
\end{corollary}
\begin{proof}
The ray construction in the proof of Theorem~\ref{thm:weakgeom}
verifies the local condition on radar triangles in
Section~\ref{sec:cold}. The charts agree on overlaps by
uniqueness of the two radial light rays. The strip hypothesis
provides the interior regularity required in
Proposition~\ref{prop:low}. The cold law satisfies
\eqref{eq:stiff} and $h\gtrsim\sqrt\rho$, and
Proposition~\ref{prop:clock} gives $\int^T h_c\,\dd s<\infty$.
Thus Proposition~\ref{prop:primitive}(iii) shows that
\eqref{eq:open1} is equivalent to boundedness and uniform
continuity of $a$ on a half-line. Boundedness of $a$ then
implies $D^2\rho_c\to0$ by Lemma~\ref{lem:clock}. Together
with the gain condition \eqref{eq:open2}, these are precisely
the conditions in Theorem~\ref{thm:axis}(b).

Since the central worldline starts in the star and has past $P$,
it provides the required material representative when both tests
hold. For necessity, suppose $P$ is matter-driven and the strip
contains all late central diamonds. Global hyperbolicity ensures
this inclusion by Lemma~\ref{lem:diamonds}. By
Proposition~\ref{prop:clock}, any material representative with
the strong profile property eventually coincides with the central
worldline. The two trajectories then have the same remaining
proper time and admit the same rescalings at all sufficiently
late times. Hence both tests must hold at the center itself.
\end{proof}

The first test controls the net effect of pressure focusing on
short intervals of logarithmic time. Inward and outward contributions
can cancel. The second requires that, from every sufficiently
late starting time, the particle density increase by at least a
fixed factor greater than one over the next fraction $1-e^{-L}$
of the remaining lifetime.
Given the first test, the signed lower bound \eqref{eq:pos}
implies the second by Proposition~\ref{prop:mean}.

\subsection{What the central equation alone allows}

The following examples show that neither test implies the other
at the level of the central equation. In fixed units and for
large $y$, we prescribe either the central particle density or
its logarithmic derivative $a$. We then compute $\Pi$ from
\eqref{eq:raychaudhuri}, with $\Q$ given by the cold law.
Whether any of these histories occurs in the evolution of a
regular star remains open.

\lead{Slow compression.}
For $n_c=y^2$ the enthalpy integral is finite, $D^2\rho_c\to0$
and $a=2/y$. The first test holds, but the gain factor
$(y+L)^2/y^2$ tends to one for every fixed $L$. In fact
\[
 \Pi=\frac{2}{3y}-\frac{10}{9y^2}-\Q,\qquad
 \Q=O(e^{-2y}y^4).
\]
Thus $\Pi$ is eventually positive and its integral diverges,
yet its mean tends to zero. Even persistent inward pressure
focusing can be too weak to sustain a singular limit.

\lead{Rapid oscillations.}
Take $a=\alpha+\epsilon\sin(y^2)$ with $0<\epsilon<\alpha<1$.
The positive lower bound on $a$ gives uniform gain, and convergence
of $\int^\infty\sin(y^2)\,\dd y$ gives $n_c\sim C D^{-\alpha}$.
Consecutive maxima and minima of $a$ differ by $2\epsilon$,
but their separation in $y$ tends to zero. Thus $a$ is not
uniformly continuous. Since $a$ is bounded and $\Q\to0$,
\eqref{eq:raychaudhuri} makes $a-3\mathcal P$ Lipschitz.
Hence $\mathcal P$ cannot be uniformly continuous, and the first
test fails.

\lead{Narrow pulses.}
The averaged pressure bound in Proposition~\ref{prop:primitive}(i)
allows the compression rate $a$ to be unbounded. For a nonconstant
$\psi\in C_c^\infty(0,1)$, set
\[
 \log n_c(y)=\alpha y+\sum_{j\ge2}j^{-1}\psi(j^2(y-j)),
                         \qquad 0<\alpha<1 .
\]
The derivative of the $j$th pulse is $j\psi'(j^2(y-j))$.
Its squared $L^2$ norm is $\int_0^1|\psi'|^2$. At most two pulses
meet any unit interval. Thus $a$ has a uniform local $L^2$ bound
although it is unbounded. Here $n_c\sim D_0^\alpha D^{-\alpha}$
and $\Q\to0$. For each fixed $L>0$, the gain integral in
\eqref{eq:open2} tends to $\alpha L$. To see why \eqref{eq:open1}
fails, fix $z\in(0,1)$ with $\psi'(z)\ne0$. Across
$[j,j+z/j^2]$ the change in $a$ is $j\psi'(z)$, whereas the change
in $a-3\mathcal P$ is bounded uniformly in $j$ by the local
$L^2$ estimate and \eqref{eq:raychaudhuri}. Thus the increments
of $\mathcal P$ on these shrinking intervals are unbounded.
Integrating \eqref{eq:raychaudhuri} against the square of the
translated cutoff as in Proposition~\ref{prop:primitive}(i)
gives the lower bound on the weighted pressure integral.

Under the hypotheses of Corollary~\ref{cor:route}, if the central
density is unbounded, Corollary~\ref{cor:clockinv} gives
$\int^\infty\Pi_+\,\dd y=\infty$. A strong central profile requires
a positive lower mean of $\Pi_+$ by Corollary~\ref{cor:pressuremean}.
The example of slow compression shows why divergence of the integral
alone cannot establish this mean bound.

\sub{The initial slice}
A late slice of a collapsing solution need not be close to
equilibrium. For example, consider a sequence of slices whose
volume radii $L_{\rm cand}$ are bounded below by a positive
constant. Suppose that on each slice $K(o)=k_0g_\Sigma(o)$ at
an interior point $o$, with $k_0\to+\infty$ along the sequence.
Suppose that for arbitrarily large $k_0$ we can map a maximal
reference slice ($\operatorname{tr}_{\bar g_\Sigma}\bar K=0$)
to the corresponding slice at a cost
$d<\sqrt3$ in \eqref{eq:cost}. After pullback to the reference
slice, set
$a_0=\sup_{\bar\Omega_0}|g_\Sigma-\bar g_\Sigma|_{\bar g_\Sigma}\le d$
in physical units. Then $g_\Sigma\le(1+a_0)\bar g_\Sigma$ gives
$L\ge L_{\rm cand}/\sqrt{1+a_0}$ by volume comparison. At the
matched point $o$ we have $|\bar g_\Sigma|_{\bar g_\Sigma}=\sqrt3$,
and $\bar K$ is orthogonal to $\bar g_\Sigma$. The triangle
inequality gives
\[
 d\ \ge\ a_0+L|K-\bar K|_{\bar g_\Sigma}(o)
 \ \ge\ a_0+Lk_0(\sqrt3-a_0)\ \ge\ \sqrt3
\]
for all sufficiently large $k_0$, since $Lk_0\ge1$ uniformly.
This contradicts $d<\sqrt3$. Thus, under the stated volume
bound, sufficiently large isotropic contraction at one point
precludes a close match to any maximal reference slice.

\sub{From the observer back to the center}
Definition~\ref{def:visible} gives a sequence of signals reaching
future null infinity. It leaves open whether all sufficiently
late outgoing cones from the center form a regular strip. Even
if such a strip exists, a geodesic witnessing visibility may
have a tail in the strip with $q\uparrow q_*$ and a positive
limiting radius. In that case $U$, the rate of change of areal radius
with respect to fluid proper time, must grow on the evacuated
annuli as in \eqref{eq:fan}. If the limiting radius is zero, we
must still identify the chronological past of the geodesic,
for instance by establishing \eqref{eq:gapcost}.
Theorem~\ref{thm:evac} and Proposition~\ref{prop:id} separate
these two difficulties.

Under the strip hypothesis, the geometric estimates in
Theorem~\ref{thm:weakgeom} require no compression bound.
If $\rho_c\to\infty$, uniformly bounded oscillation
of $\log n_c$ on unit intervals of logarithmic time suffices
for the $C^1$ metric bound and the curvature bound in
Theorem~\ref{thm:dini}. A uniform Dini modulus for $\log n_c$ in
logarithmic time gives the full $C^2$ estimate. For a visible
central endpoint satisfying the hypotheses of
Corollary~\ref{cor:route}, the problem is to derive
\eqref{eq:open1} and \eqref{eq:open2} from the evolution of the
initial star or to find a collapse in this class for which at
least one test fails.

Beyond spherical symmetry, the necessary conditions of
Proposition~\ref{prop:tests} still apply. Reconstructing the
fluid would also require information about the angular dependence
of the incoming waves, which a single central history cannot
capture.

\appendix
\section{The obstruction at zero limiting sound speed}\label{sec:zero}

If $\kappa=0$, the limiting fluid is dust. Its particles travel
on straight lines in Minkowski spacetime. When an infinitesimal
ball focuses isotropically at $t=1$, its three principal lengths
shrink in proportion to $1-t$. Conservation of mass then forces
the density to grow too fast for the rescaled Ricci curvature
to vanish.

\begin{proposition}[Obstruction at $\kappa=0$]\label{prop:dust}
Suppose $p_E\to0$ in $C^1_{\loc}((0,\infty))$. Let $\gamma_c$ be
a regular central fluid worldline in a spherically symmetric classical
Einstein--Euler solution, with finite proper lifetime $T$ and
$\rho_c(s)\to\infty$ as $s\uparrow T$. Then $\gamma_c$ cannot have
the strong profile property of Definition~\ref{def:profile}.
\end{proposition}

\begin{proof}
Suppose $\gamma_c$ has the strong profile property. Given any
sequence $D_j\downarrow0$, pass to a subsequence along which
we obtain a strong profile. Contracting the flat dust equation
$\partial_a(ZV_*^a V_*^b)=0$ with $(V_*)_b$ gives
$\partial_a(ZV_*^a)=0$, hence $V_*^a\partial_a V_*^b=0$ since
$Z>0$. In the chosen frame the central particle starts at rest,
so $X(t)=(t,0)$ and $V_*^0(t,0)=1$ for $0\le t<1$.

The charts in Definition~\ref{def:profile} need not respect
spherical symmetry. We use isotropy only at the origin, where
the spatial part of $\nabla^{g_j}V_j$ commutes with every
rotation of the chosen spatial frame. It is therefore a scalar
multiple of the identity. The Christoffel
symbols tend to zero, $V_j\to V_*$ in $C^1$ and
$V_*(0,0)=(1,0,0,0)$. Thus the coordinate
velocity $v^i=V_*^i/V_*^0$ satisfies
$\partial_{x^k}v^i(0,0)=b\,\delta^i_k$ for some $b\in\RR$.

Fix $0<t_1<1$. By continuous dependence on the initial position
and compactness of the central trajectory over $[0,t_1]$, particles
starting sufficiently near the origin remain in the domain up to
and including $t_1$. Their trajectories are $\mathcal X(t,\xi)=\xi+t\,v(0,\xi)$.
At $\xi=0$ the differential of the flow is $(1+bt)I$. Its
determinant stays positive since the $C^1$ flow is locally
invertible and starts at the identity. The continuity equation for $ZV_*^0$
in coordinate time gives
\[
 Z(t,0)=\frac{Z(0,0)V_*^0(0,0)}
              {V_*^0(t,0)\det\partial_\xi\mathcal X(t,0)}
       =(1+bt)^{-3}.
\]
Finiteness for $t<1$ and divergence as $t\uparrow1$ force $b=-1$.
Convergence along the rescaled central trajectory now gives
\[
 \frac{\rho_c(T-D_j/2)}{\rho_c(T-D_j)}
            \longrightarrow Z(1/2,0)=8 .
\]
The value $8$ is independent of both the original sequence and
the limiting profile. If the ratio failed to tend to $8$, we
could choose a sequence along which it stayed bounded away
from $8$, contradicting the subsequence argument.
Hence for $\delta_D=D^2\rho_c(T-D)$ we have
$\delta_{D/2}/\delta_D\to2$. Iterating
$\delta_{D/2}\ge(3/2)\delta_D$ for small $D$ contradicts
Proposition~\ref{prop:tests}(i).
\end{proof}

\sub{Changing the law above the initial density range}
Fix a marked equilibrium for the cold law \eqref{eq:cold}.
Since $\max\bar w<1$, the values of $w$ remain uniformly below
one in a sufficiently small neighborhood of the equilibrium in
Definition~\ref{def:star}. On the cold branch this bounds the
initial densities. Choose $\rho_0$ above this bound and a smooth
cutoff $0\le\chi\le1$ equal to one up to $\rho_0$ and zero above
$2\rho_0$. With $p_{\rm cold}$ from \eqref{eq:cold}, set for $\rho>0$
\[
 p'(\rho)=\chi(\rho)p_{\rm cold}'(\rho)
            +(1-\chi(\rho))(\rho_0/\rho)^2,\qquad p(0)=0 .
\]
Then $0<p'\le1$ and $0\le p\le\rho$. The initial branch,
equilibrium and physical vacuum surface are unchanged. At high
density $p'$ is integrable and tends to zero, so $p$ stays
bounded and $p_E\to0$ in $C^1_{\loc}((0,\infty))$.

Since $\kappa=0$, the modified law lies outside the scope of
Conjecture~\ref{conj}. Proposition~\ref{prop:dust} excludes a
strong central profile for this law. It remains open whether a
visible endpoint can occur and, if so, whether it can have a
material representative other than the central worldline. The
uniqueness argument in Proposition~\ref{prop:clock} uses the boundedness of $n/h$. Here
\[
 \frac{\dd}{\dd\rho}\log\frac n\rho
     =-\frac{p}{\rho(\rho+p)}=O(\rho^{-2}) .
\]
Thus $n/\rho$ has a finite positive limit, and
$n/h=n^2/(\rho+p)\to\infty$.

M\"uller zum Hagen, Yodzis and Seifert~\cite{MYS} report naked
shell crossings in spherical fluid balls with bounded pressure.
Bounded pressure implies $p/\rho\to0$ but need not imply $p'\to0$.
Our argument assumes that the center remains regular for $s<T$
and leaves open the possibility of shell crossings elsewhere.

\section{First corrections to the flat wave}
\label{sec:corrections}

At fixed $D$, increasing the central density brings the sound cone
closer to the light cone and strengthens Ricci focusing. Can the
resulting corrections to the fluid variables cancel? We compare
the cold fluid with a stiff fluid in Minkowski spacetime. By
matching their normalized central enthalpies throughout the
observation interval, we remove any error due to slow convergence
of the central trace.

\subsection{Independent effects of curvature and sound speed}\label{sec:response}

Assume the cold law \eqref{eq:cold} and the local hypotheses of
Theorem~\ref{thm:axis} or Proposition~\ref{prop:low}. Suppose the
central worldline has the strong profile property and $n_c\to\infty$.
Fix a full closed radar triangle $K=\mathcal T_{X_*}$ as in
Section~\ref{sec:bootstrap}. We use the maximum norm on pairs.
For a regular radial wave with $\phi_t(t,0)=P(t)$,
Section~\ref{sec:wave} gives the null derivatives
\[
 \mathscr W_s[P](t,x)=\tfrac12\int_{-1}^1(1-s\mu)P(t+\mu x)\,\dd\mu,
 \qquad s=\pm1 .
\]
Write $n_*=n_c(T-D)$ and $h_*=h(n_*)$. The two small parameters are
\[
 \epsilon_D=1-c_c^2(T-D)=h_*^{-1},\qquad
 \delta_D=D^2\rho(n_*).
\]
We use $L,r,\beta$ and $v_f=\tanh\beta$ as in
Sections~\ref{sec:radar} and~\ref{sec:sound}. Set
\begin{equation}\label{eq:matched}
\begin{aligned}
 N_D&=n/n_*, & P_D(t)&=h_c(T-D+Dt)/h_*,\\
 A_{s,D}&=(h/h_*)e^{s\beta}, & \widehat W^D_s&=\mathscr W_s[P_D],\\
 \mathcal B_{s,D}&=A_{s,D}-\widehat W^D_s, & q_D&=\log(r/x).
\end{aligned}
\end{equation}
We suppress the sign index when referring to a pair, as in
$A_D=(A_{+,D},A_{-,D})$. A subscript $C^k$ on a remainder
specifies the norm on $K$. At $x=0$ we set $r/x=1$ by
continuity. We take the null components of the normalized
enthalpy current in the orthonormal radar frame, so that
$A_{s,D}=(h/h_*)(V_D^{\hat t}+sV_D^{\hat x})$.
At the center the radial velocity vanishes, so both components
equal $P_D$. The difference $\mathcal B_D$ measures the error
that develops between the axis and the sphere of radar radius $x$.

\sub{Propagation of a source from the axis}
For a continuous source pair $S$ on $K$, consider
\begin{equation}\label{eq:resolver}
 (\mathscr L Y)_s:=(\pa_x+s\pa_t)Y_s-(Y_{-s}-Y_s)/x=S_s,
 \qquad Y_s(t,0)=0 .
\end{equation}
We require $Y$ to be continuous on $K$ and to solve the integral
equations along the rays of slope $\dd t/\dd x=s$ for $x>0$.
There is a unique such pair $Y=\mathscr R S$, and
\[
 \|Y\|_{C(\mathcal T_X)}\le X\|S\|_{C(K)}
 \qquad(0\le X\le X_*).
\]

Indeed, prescribe zero data at $x=b$ for $0<b<X_*$ and extend
the solution by zero to $x<b$. Since $1/x$ is bounded on $x\ge b$,
an exponential series majorizes the successive differences in
the iteration along the rays. The iterates therefore converge
uniformly. The comparison argument of Section~\ref{sec:comparison}
gives the stated bound uniformly in $b$. For two initial radii
$b,b'$, the difference of the solutions satisfies the homogeneous
equation for $x>\max(b,b')$. Starting the comparison at the
larger radius bounds the norm of the difference by $\max(b,b')\|S\|_{C(K)}$
on all of $K$. We may therefore pass to the uniform limit as
$b\downarrow0$ in the integral equations on each segment with
$x>0$. The same comparison proves uniqueness, which in turn
implies linearity of $\mathscr R$.

If $Y=0$, the integral of $S_s$ vanishes on every interior
segment of a ray of slope $s$. Averaging over shrinking
segments gives $S=0$ in the interior, hence on all of $K$ by
continuity. This injectivity of $\mathscr R$ allows us to distinguish
the two corrections by examining their sources.

\sub{The two sources}
Choose a subsequence along which the translates of the compression
rate $a$ converge to $f$ as in Section~\ref{sec:wave}. Write $F=F_f$,
$W_s=\mathscr W_s[F]$, $N=\sqrt Z$,
$\beta_*=\tfrac12\log(W_+/W_-)$ and $v_*=\tanh\beta_*$.
With $m$ denoting the rescaled mass, we will show that
$(m/r^3,L,q_D)/\delta_D$ converges to $(M,\ell,Q)$.
The limiting stress tensor $\Stress_*$ of the stiff fluid
determines these coefficients through
\begin{equation}\label{eq:metriccoef}
\begin{aligned}
 M(t,x)&=4\pi\int_0^1 z^2(\Stress_*)_{tt}(t,zx)\,\dd z,\\
 \ell_{uv}&=M/2-2\pi Z,\qquad \ell(t,0)=\ell_x(t,0)=0,\\
 Q(t,x)&=\int_0^1\big[\ell(t,zx)-(zx)^2M(t,zx)\big]\,\dd z .
\end{aligned}
\end{equation}
Here $u=t-x$ and $v=t+x$. The two axial conditions determine
$\ell$ by integration along the null rays. The change in the
geometry enters through derivatives of $\ell$ and $Q$. The
change in sound speed couples to the rate of compression
$V_*\log N$. More precisely, set
\begin{equation}\label{eq:twosources}
\begin{aligned}
 S^g_s&=Q_x(W_{-s}-W_s)
       -\left(\frac{2Q_t}{v_*+s}+s\ell_t+\ell_x\right)W_s,
  &\mathcal G&=\mathscr R S^g,\\
 S^h_s&=-s V_*\log N, &\mathcal H_1&=\mathscr R S^h .
\end{aligned}
\end{equation}

Only convergence on the signed radial extension of $K$ is
needed. To include the local solutions of Theorem~\ref{thm:tube},
we give alternative hypotheses that impose no conditions on
the rest of the cone. Suppose a single spherically symmetric
solution of the Einstein--Euler equations with the cold law
\eqref{eq:cold} and the regularity of Proposition~\ref{prop:low}
admits rescaled radar charts on a neighborhood of $K$ for all
sufficiently small $D$. Assume $n_*\to\infty$ and $\delta_D\to0$.
Suppose also that every sequence $D\downarrow0$ has a
subsequence along which
\[
 (L,r)\to(0,x)\quad\text{in }C^2,\qquad
 (N_D,\beta)\to(N,\beta_*)\quad\text{in }C^1
\]
on the signed radial extension of $K$. Here a positive $C^1$ axial
trace $F$ determines $N$ and $\beta_*$ as above. If the axial
interval contains zero, normalization gives $F(0)=1$.

\begin{theorem}[First corrections and their independence]\label{thm:response}
Under either set of hypotheses, take any subsequence with the
stated convergence to the profile determined by $F$. Along this
subsequence we have
\begin{align}
 g_D&=\mink+2\delta_D\big[\ell(-\dd t^2+\dd x^2)
                   +Q x^2\dd\omega^2\big]+o_{C^2}(\delta_D),
                    \label{eq:metricexp}\\
 \mathcal B_D&=\delta_D\mathcal G+\epsilon_D\mathcal H_1
                   +o_{C^0}(\delta_D+\epsilon_D).\label{eq:fluidexp}
\end{align}
We measure the metric in Cartesian coordinates. If $F$ is
nonconstant on the axial interval of $K$, the responses
$\mathcal G$ and $\mathcal H_1$ are linearly independent.
If every limiting trace is nonconstant there, then for all
sufficiently small $D$,
\begin{equation}\label{eq:sharpmatch}
 \|\mathcal B_D\|_{C(K)}\asymp\delta_D+\epsilon_D
                         \asymp D^2 n_*^2+n_*^{-1}.
\end{equation}
In particular, the estimate holds if the axial interval contains
$[0,1-e^{-L_{\rm g}}]$ for some $L_{\rm g}>0$ satisfying the
gain condition in Theorem~\ref{thm:axis}, or if all traces are
powers $F(t)=(1-t)^{-\alpha}$ with $\alpha>0$.
\end{theorem}

\begin{proof}
Under the reconstruction hypotheses, the convergence of $(L,r)$
and $(N_D,\beta)$ assumed in the local formulation follows from
Sections~\ref{sec:convergence} and~\ref{sec:low}, since
$\dd\log n=c^{-1}\dd\zeta$ and $c\to1$ uniformly. In either case
the identity $h/h_*=\epsilon_D+(1-\epsilon_D)N_D$ gives
$A_D\to W$ in $C^1$. Likewise, the rescaled stress tensor on
the orbit space, divided by $\delta_D$, tends to $\Stress_*$ in
$C^1$.

\lead{Linearizing the geometry.}
To see that the mass vanishes to third order at the center, set
$a_D(t,x)=r(t,x)/x$ and write the mass equation of
Section~\ref{sec:bootstrap} in the form
\[
 \frac{m}{\delta_D r^3}
 =4\pi\int_0^1 z^2\frac{a_D(t,zx)^2}{a_D(t,x)^3}
       \frac{(E r_x-Jr_t)(t,zx)}{\delta_D}\,\dd z .
\]
Since $a_D=\int_0^1r_x(t,zx)\,\dd z\to1$ in $C^1$, the integral
converges to $M$ in $C^1$ up to the axis. The mixed null equation gives
$L_{uv}/\delta_D\to M/2-2\pi Z$ in $C^1$. We integrate from
the axis $u=v$, where $L_u=L_v=0$, and differentiate the
resulting integrals once to obtain $L/\delta_D\to\ell$ in $C^2$.

In the equations for $r_{uv}$ and $r_{ii}$, $i=u,v$, write
$m/r^2=r(m/r^3)$. All second derivatives of $(r-x)/\delta_D$
then converge in $C^1$. Since $r=r_t=0$ and $r_x=1$ on the
axis, $(r-x)/\delta_D$ converges in $C^3$ on the signed radial
extension of $K$.
In particular, $r_t=O(\delta_D)$. Taking the positive square root in
$r_x^2=e^{2L}(1-2m/r)+r_t^2$ identifies the limit
$(r_x-1)/\delta_D\to\ell-x^2M$. Averaging in $x$ yields
$(a_D-1)/\delta_D\to Q$ and hence $q_D/\delta_D\to Q$ in $C^2$.
For a $C^2$ metric and a $C^1$ fluid, the regularity of the radar
coordinates in Proposition~\ref{prop:low} justifies these
differentiations.

The radial and tangential metric coefficients are even and
agree on the axis, as do their first variations. Thus
$P=e^{2L}-a_D^2-2\delta_D(\ell-Q)$ satisfies $P=P_x=0$ on
the axis and $\|P\|_{C^2}=o(\delta_D)$. Integrating in $x$ gives
$P=x^2o(\delta_D)$ and $\pa P=x\,o(\delta_D)$ uniformly on $K$.
The Cartesian projector estimate of Section~\ref{sec:convergence}
and the extension argument in Section~\ref{sec:low} now give
\eqref{eq:metricexp}.

\lead{An exact equation on the light rays.}
We can compare the two fluids along the same light rays even
though their sound speeds differ. The Euler identities of
Section~\ref{sec:sound} and $\dd\log h=c^2\dd\log n$ give
\[
 (V_D+s e_D)\log A_{s,D}
 =-(V_D+s e_D)L-2V_D\log r-(1-c^2)V_D\log n .
\]
The cold law gives $(h/h_*)(1-c^2)=\epsilon_D$ exactly.
To orient both equations toward increasing $x$, use
$V_D+s e_D=s e^{s\beta-L}(\pa_x+s\pa_t)$. In the radial part
of the area term we use the identity
\[
 -2s e^{-s\beta}\sinh\beta\,A_{s,D}=A_{-s,D}-A_{s,D}.
\]
Thus the contribution from $\log x$ in $\log r=\log x+q_D$
is precisely the coupling in $\mathscr L$. We obtain
\begin{equation}\label{eq:exactresponse}
\begin{aligned}
 (\mathscr L A_D)_s={}&(q_D)_x(A_{-s,D}-A_{s,D})\\
 &-\left(\frac{2(q_D)_t}{v_f+s}+s L_t+L_x\right)A_{s,D}
       -s\epsilon_D e^L V_D\log N_D .
\end{aligned}
\end{equation}
On the right, dividing the sum of the first two terms by
$\delta_D$ gives a quantity that converges uniformly to $S^g_s$.
The last term divided by $\epsilon_D$ converges uniformly to
$S^h_s$. By \eqref{eq:flat},
$\mathscr L\widehat W^D=0$, so $\mathcal B_D$ has the same
source as $A_D$ and zero axial data. Applying the bounded operator
$\mathscr R$ gives \eqref{eq:fluidexp}. The remainder is small
relative to the sum of the two scales. If the scales decay at
different rates, the remainder may still exceed the smaller
correction.

\lead{Independence.}
Averaging the equations for the two signs cancels the acoustic
source exactly.
The average of the geometric source remains nonzero arbitrarily
close to the axis. Indeed, for each $t$ in the interior of the
axial interval,
\begin{equation}\label{eq:distinguish}
 \frac{S^g_++S^g_-}{2}
 =-N\cosh\beta_*(\ell_x+v_*\ell_t)
 =-\frac{16\pi}{3}F(t)^3 x+o(x).
\end{equation}
The first equality follows from $W_s/(v_*+s)=sN\cosh\beta_*$.
For the second, $M(t,0)=4\pi F^2/3$ and $\ell_{tt}(t,0)=0$
give $\ell_{xx}(t,0)=-4\ell_{uv}(t,0)=16\pi F^2/3$.

If $F$ is nonconstant, the axial value
$S^h_s(t,0)=-sF'(t)/F(t)$ is nonzero for some $t$. Hence the
sources are linearly independent, and injectivity of $\mathscr R$
gives the same conclusion for the responses. The gain condition
implies $F(1-e^{-L_{\rm g}})>F(0)=1$, and the power law
$F(t)=(1-t)^{-\alpha}$ is strictly increasing for $\alpha>0$.
For a constant trace the limiting fluid is at rest with constant
$N$. Then $\mathcal H_1=0$ and the expansion alone cannot give a
lower bound of order $\epsilon_D$ when $\delta_D=o(\epsilon_D)$.

Finally, from any sequence of scales we can extract a subsequence
along which the axial traces converge and
$\delta_D/(\delta_D+\epsilon_D)\to\vartheta\in[0,1]$. Along this
subsequence \eqref{eq:fluidexp} gives
\[
 \frac{\mathcal B_D}{\delta_D+\epsilon_D}
 \longrightarrow\vartheta\mathcal G+(1-\vartheta)\mathcal H_1 .
\]
If every limiting trace is nonconstant, all these limits are
nonzero. Thus the norm of the quotient can tend neither to zero
nor to infinity along any sequence of scales. The cold law gives
the second comparison in \eqref{eq:sharpmatch}.
\end{proof}

\sub{Integral formulas for smooth traces}
For a smooth source pair $S$, write $I=(S_++S_-)/2$, $J=(S_+-S_-)/2$.
Then $(\mathscr R S)_s=a_0-s b_1$ with
\begin{align*}
 a_0(t,x)&=\frac1{2x}\int_0^x\int_{t-x+z}^{t+x-z}
    [z I_x(\tau,z)+2I(\tau,z)-z J_t(\tau,z)]\,\dd\tau\,\dd z,\\
 b_1(t,x)&=\frac1{x^2}\int_0^x z^2[(a_0)_t(t,z)-J(t,z)]\,\dd z .
\end{align*}
Indeed, \eqref{eq:resolver} requires $(a_0)_x-(b_1)_t=I$ and
$(b_1)_x+2b_1/x=(a_0)_t-J$. The first integral solves
$(\pa_x^2-\pa_t^2)(x a_0)=x I_x+2I-x J_t$ with zero Cauchy
data at $x=0$. The second gives the required equation for $b_1$.
Together these imply $\pa_x[x^2((a_0)_x-(b_1)_t-I)]=0$.
The expression in parentheses stays bounded as $x\downarrow0$,
so the constant of integration is zero. For a smooth trace $F$,
\eqref{eq:distinguish} and parity give
\[
 \mathcal G_s=-\frac{8\pi}3 F^3x^2+O(x^3),\qquad
 (\mathcal H_1)_s=-\frac{sF'}{3F}x+O(x^2).
\]
Near the center, curvature contributes equally to the two null
components at quadratic order. Where $F'\ne0$, the leading
acoustic corrections are linear in radius and have opposite signs.
For the wave \eqref{eq:Phi}, the respective coefficients at
$t=0$ are $-8\pi/3$ and $-2s/9$.

\sub{Density and rapidity for a prescribed trace}
Set $Y=\delta_D\mathcal G+\epsilon_D\mathcal H_1$ and
$\widehat\beta_D=\tfrac12\log(\widehat W^D_+/\widehat W^D_-)$.
The ratio of the two components of $A_D$ is $e^{2\beta}$, and
their product determines the normalized density through
$\rho/\rho(n_*)=(A_{+,D}A_{-,D}-\epsilon_D^2)/(1-\epsilon_D^2)$.
Expanding both expressions along the chosen subsequence gives,
uniformly on $K$,
\begin{align*}
 \rho/\rho(n_*)-\widehat W^D_+\widehat W^D_-
  &= W_-Y_++W_+Y_-+o(\delta_D+\epsilon_D),\\
 \beta-\widehat\beta_D
  &=\tfrac12(Y_+/W_+-Y_-/W_-)+o(\delta_D+\epsilon_D).
\end{align*}
The linear map from $(Y_+,Y_-)$ to the two leading terms has
determinant $-1$. Its inverse is bounded on $K$ since $W_\pm$
are positive and continuous. If every limiting trace is
nonconstant on the axial interval, the same subsequence argument
shows that the joint error in normalized energy density and
rapidity has the sharp order given by \eqref{eq:sharpmatch}.

To compare $A_D$ directly with $W$, we must add
$\mathscr W[P_D-F]$ to the right side of \eqref{eq:fluidexp}.
For the exact power law $n_*=A D^{-2/3}$, we have
$P_D=(1-\epsilon_D)F+\epsilon_D$. Writing $\mathbf1=(1,1)$, we get
\begin{equation}\label{eq:balancedexp}
 \frac{A_D-W}{D^{2/3}}\longrightarrow
 b_0 A^2\mathcal G+\frac{\mathcal H_1+\mathbf1-W}{2b_0 A}.
\end{equation}
If the power law holds only asymptotically, as in
\eqref{eq:nrate} with $\alpha=2/3$, the error in the central
history can dominate both corrections.

\subsection{Optimal approximation by a flat stiff fluid}\label{sec:optimal}
For $n_*\sim A D^{-\alpha}$ with $0<\alpha<1$, the two terms
$D^2 n_*^2$ and $n_*^{-1}$ in \eqref{eq:sharpmatch} decay with
exponents $2-2\alpha$ and $\alpha$, respectively. They balance
at $\alpha=2/3$. Multiplying $D^{-2/3}$ by a slowly varying factor
can preserve the logarithmic growth exponent of $n_*$ while
preventing an $O(D^{2/3})$ error bound.
\begin{corollary}[Optimal rate and recovery of the prefactor]\label{cor:optimal}
Assume the hypotheses of \eqref{eq:sharpmatch} and suppose the
axial interval of $K$ contains $0$. Put $y=\log(D_0/D)$ and,
in fixed units, let
\[
 \mu_-=\liminf_{D\downarrow0}\frac{\log n_*}{y},\qquad
 \mu_+=\limsup_{D\downarrow0}\frac{\log n_*}{y}.
\]
Then $\|\mathcal B_D\|_{C(K)}\gtrsim D^{2/3}$ and
\begin{equation}\label{eq:optimal}
 \sup\{\gamma\ge0:\|\mathcal B_D\|_{C(K)}=O(D^\gamma)\}
     =\min\{\mu_-,2-2\mu_+\}\le\tfrac23 .
\end{equation}
Equality in the last inequality holds precisely when
$\log\rho_c(T-D)/y\to4/3$. The error is $O(D^{2/3})$ precisely
when $n_*\asymp D^{-2/3}$. Finally, $D^{-2/3}\mathcal B_D$
converges in $C(K)$ if and only if $n_*\sim A D^{-2/3}$ for some
$0<A<\infty$. Its limit is then
\[
 b_0 A^2\mathcal G+(2b_0 A)^{-1}\mathcal H_1\ne0,\qquad
 F(t)=(1-t)^{-2/3}.
\]
\end{corollary}
\begin{proof}
Set $z_D=D^{2/3}n_*$. Equation~\eqref{eq:sharpmatch} gives
\[
 D^{-2/3}\|\mathcal B_D\|_{C(K)}\asymp z_D^2+1/z_D .
\]
The function $z\mapsto z^2+1/z$ has a positive minimum on
$(0,\infty)$. Its value at $z_D$ remains bounded exactly when
$z_D$ stays in a compact subinterval of $(0,\infty)$.
The supremum in \eqref{eq:optimal} is
$\liminf_{D\downarrow0} -y^{-1}\log\|\mathcal B_D\|_{C(K)}$.
Replacing the norm by $\max(D^2n_*^2,n_*^{-1})$ changes its
logarithm by $O(1)$, giving the formula. Since $\mu_-\le\mu_+$,
the supremum equals $2/3$ exactly when $\mu_-=\mu_+=2/3$.
The criterion for the energy density follows from $\rho_c\sim b_0n_*^2$.

To see how the limit determines the prefactor, suppose the pair
$D^{-2/3}\mathcal B_D$ converges in $C(K)$. Its norm is then
bounded, so $z_D$ stays in a compact subinterval of $(0,\infty)$.
From any sequence of scales, extract a subsequence with
$z_D\to z>0$ and limiting trace $F$. By \eqref{eq:fluidexp},
the limit of the pair is the image under $\mathscr R$ of
$b_0z^2 S^g+(2b_0z)^{-1}S^h$.
By injectivity, this continuous source is independent of the
subsequence. Average its components to eliminate $S^h$. For
each $t$ in the interior of the axial interval, the radial
derivative of the average at $x=0$ is $-16\pi b_0z^2 F(t)^3/3$
by \eqref{eq:distinguish}. As $t\to0$, this derivative tends to
$-16\pi b_0z^2/3$ since $F(0)=1$. Thus every subsequence gives
the same $z$, even when zero is an endpoint of the interval.
We differentiate only the average of the recovered source at the
axis, so uniform convergence of the rescaled pair suffices.

Conversely, if $z_D\to A>0$, comparing the scales $D$ and
$D(1-t)$ gives $F(t)=(1-t)^{-2/3}$ along every convergent
subsequence. Thus \eqref{eq:fluidexp} gives the asserted limit
as $D\downarrow0$.
\end{proof}

\sub{Optimization over radial waves}
Let $\Delta_D$ be the infimum of
$\|A_D-\mathscr W[P]\|_{C(K)}$ over all positive $C^1$ traces $P$
on the axial interval. Then
\begin{equation}\label{eq:bestflat}
 \tfrac12\|\mathcal B_D\|_{C(K)}
 \le \Delta_D\le \|\mathcal B_D\|_{C(K)} .
\end{equation}
Indeed, the error on the axis alone is $\|P-P_D\|_\infty$.
Since $\mathscr W$ has norm one,
\[
 \|\mathcal B_D\|_{C(K)}
 \le \|A_D-\mathscr W[P]\|_{C(K)}+\|P-P_D\|_\infty
 \le 2\|A_D-\mathscr W[P]\|_{C(K)} .
\]
Taking the infimum over $P$ gives the lower bound, and
choosing $P=P_D$ gives the upper bound. Thus optimizing over
all traces at each scale can reduce the uniform error by at most
a factor of two compared with matching the central enthalpy.
This comparison uses both null components in the same radar
frame and includes the entire axial interval in the norm.

\sub{One wave at all scales}
Fix $\gamma=2/3$, $F(t)=(1-t)^{-\gamma}$ and $W=\mathscr W[F]$.
Achieving the optimal rate with this single wave requires
tighter control of the central history. Under the hypotheses
of Theorem~\ref{thm:response}, with zero in the interior of
the axial interval, we have
\begin{align}
 \|A_D-W\|_{C(K)}=O(D^\gamma)
  &\iff n_*=A D^{-\gamma}+O(1),\label{eq:fixedbound}\\
 D^{-\gamma}(A_D-W)\ \text{converges in } C(K)
  &\iff n_*=A D^{-\gamma}+B+o(1),\label{eq:fixedlimit}
\end{align}
for some $A>0$ and, in the second line, $B\in\RR$. The limit is
\begin{equation}\label{eq:fixedcoef}
 b_0 A^2\mathcal G+
 \frac{\mathcal H_1+(1+2b_0 B)(\mathbf1-W)}{2b_0 A}.
\end{equation}

To prove necessity, observe that either condition on the left implies
$\|A_D-W\|_{C(K)}=O(D^\gamma)$. Set $k(D)=D^\gamma h_*$
and choose $l_0>0$ so that $t=1-e^{-l}$ lies in the axial
interval for $0\le l\le l_0$. Evaluating the error on the axis
gives, uniformly over this range of $l$,
\[
 \frac{k(e^{-l}D)}{k(D)}-1
  =e^{-\gamma l}\big[P_D(1-e^{-l})-F(1-e^{-l})\big]=O(D^\gamma).
\]
Set $q=e^{-l_0}$. To compare $k(D)$ with its value at any
smaller scale, sum the logarithms of these ratios over steps of
length $l_0$ in logarithmic time and a final partial step.
The change in $\log k$ is bounded in absolute value by
$C D^\gamma\sum_{j\ge0}q^{j\gamma}$. Hence $\log k$ has a finite
limit and $k(D)=k_0+O(D^\gamma)$ with $k_0>0$. Solving for
$n_*$ gives $n_*=A D^{-\gamma}+O(1)$ with $A=k_0/(2b_0)$.
If $D^{-\gamma}(A_D-W)$ converges, evaluating it on the axis
at time $1-q$ gives a limit for
\[
 \frac{k(qD)-k(D)}{D^\gamma}
   =k(D)q^\gamma\,\frac{P_D(1-q)-F(1-q)}{D^\gamma}.
\]
In the telescoping sum
\[
 \frac{k_0-k(D)}{D^\gamma}
 =\sum_{j\ge0} q^{j\gamma}
   \frac{k(q^{j+1}D)-k(q^jD)}{(q^jD)^\gamma}
\]
each quotient has a limit and the quotients are uniformly
bounded. Dominated convergence therefore gives a limit on the
left. Since $h_*=1+2b_0n_*$, this determines $B$.

Conversely, either assumption on $n_*$ determines the limiting
trace on the axial interval. In the second case,
\[
 P_D-F=D^\gamma\frac{1+2b_0 B}{2b_0 A}(1-F)+o(D^\gamma)
\]
uniformly there. In the first case, the same calculation gives
$P_D-F=O(D^\gamma)$. We substitute these estimates into
$A_D-W=\mathcal B_D+\mathscr W[P_D-F]$ and apply
\eqref{eq:fluidexp} to prove both converses and obtain \eqref{eq:fixedcoef}.

\sub{Matching the central particle density}
For the cold law, enthalpy is an affine function of particle
density. We can therefore compare the errors for the enthalpy
and particle currents. Repeating the derivation of
\eqref{eq:exactresponse} for the particle current gives the
same geometric terms with $N_D e^{s\beta}$ in place of $A_{s,D}$.
The axial trace is now $N_D(t,0)$ and the last term is
$(1-c^2)N_D e^L e_D(\log N_D)$, since
$\dd\log n-\dd\log h=(1-c^2)\dd\log n$. Along any subsequence
converging to a profile, the two normalized currents have the
same limit, so their leading geometric responses agree.
Since $(1-c^2)N_D/\epsilon_D=N_D/(h/h_*)\to1$,
the acoustic response $\mathscr R S^n$ replaces $\mathcal H_1$, with
\[
 S^n_s=e_*\log N,\qquad e_*=\sinh\beta_*\,\pa_t+\cosh\beta_*\,\pa_x.
\]
For $F=d^{-\alpha}$, $d=1-t$, $0<\alpha<1$, Taylor expansion gives
\[
 S^n_s=\frac{\alpha(3-\alpha)}{9d^2}x+O(x^3),\qquad
 S^g_+-S^g_-=-\frac{256\pi}{27}F^2F'x^2+O(x^4).
\]
For the first expansion, use
$\phi_t=F+F''x^2/6+O(x^4)$ and $\phi_x=F'x/3+O(x^3)$ in
$N^2=\phi_t^2-\phi_x^2$ and retain the time derivative in $e_*$.
Since $\sinh\beta_*=-\phi_x/N$, the coefficient of $x$ in
$e_*\log N$ is $F''/(3F)-4(F'/F)^2/9$.
For the second expansion, \eqref{eq:metriccoef}
gives $\ell=(8\pi/3)F^2x^2+O(x^4)$ and
$Q=(4\pi/9)F^2x^2+O(x^4)$. The difference of the two geometric
sources is $-2N\cosh\beta_*(\pa_t+v_*\pa_x)(\ell+2Q)$.
Near the axis, for $x>0$, the particle source has two equal,
nonzero components, whereas the geometric source has unequal
components. Hence the two responses are again independent. If
every limiting trace is a power law of this form, the error in
the particle current has the same sharp order in this radar frame.

\subsection{When a power law has a constant prefactor}\label{sec:prefactor}

Density ratios at comparable scales need not detect a slowly
varying factor, even one that grows without bound. Can we detect
such a factor from the pressure history? Assume the hypotheses
of Theorem~\ref{thm:select}, the cold law and \eqref{eq:pick}
with $p_*=\alpha/3-\alpha^2/9$ for $0<\alpha<1$. Fix a sufficiently
large $Y$ and set
\[
 \nu=1-2\alpha/3,\qquad
 P(y)=\int_Y^y(\Pi-p_*)\,\dd z,\qquad
 H(y)=\int_Y^y e^{-\nu(y-z)}P'(z)\,\dd z .
\]
Both integrals measure departures from the limiting pressure
focusing. The primitive $P$ gives equal weight to equal
intervals of logarithmic time. In $H$ the weight decreases by
a factor of $e$ with each step of length $1/\nu$ backward in
logarithmic time.

\begin{proposition}[Accumulated pressure and drift]\label{prop:prefactor}
Suppose the integral defining $P(y)$ converges as $y\to\infty$,
possibly only conditionally.
Then $n_*\sim A D^{-\alpha}$ for some $A>0$ if and only if
$H\in L^2(Y,\infty)$. If $H\notin L^2(Y,\infty)$, then
\begin{equation}\label{eq:drift}
 \log(D^\alpha n_*)\sim\frac3\nu\int_Y^y H(z)^2\,\dd z
                  \longrightarrow+\infty .
\end{equation}
An integrable bound on the left side of \eqref{eq:pick} suffices
for convergence of $P$ and the existence of a constant prefactor.
\end{proposition}
\begin{proof}
By Theorem~\ref{thm:select}, $w=a-\alpha\to0$. Hence
$\log n_*=\alpha y+o(y)$ and
$\Q\lesssim e^{-(1-\alpha)y}$ for large $y$, so $\Q\in L^1$.
Subtracting the equilibrium relation at $\alpha$ from
\eqref{eq:raychaudhuri} and then integrating in $y$, we obtain
\begin{align}
 w'+\nu w &=w^2/3+3P'+3\Q,\notag\\
 \nu\log(D^\alpha n_*)&=C+3P-w+
                 \tfrac13\int_Y^y w^2+3\int_Y^y\Q .\label{eq:driftid}
\end{align}
On the right of \eqref{eq:driftid}, only $\int w^2$ can diverge.
Oscillations that cancel in $P$ may still contribute to this
integral. For any $\eta>0$ and $B>Y$, we have
\[
 \|w-3H\|_{L^2(Y,B)}\le C_\eta+\eta\|w\|_{L^2(Y,B)} .
\]
Indeed, variation of constants gives an exponentially decaying
initial term. Convolution with $e^{-\nu z}\mathbf1_{z\ge0}$
maps $L^1$ to $L^2$. This controls the contribution of $\Q$ on
the entire half-line and that of $w^2$ on any fixed initial
compact interval. For sufficiently large $y$,
$w^2/3\le\eta\nu|w|$ since $w\to0$. The kernel has $L^1$ norm
$1/\nu$, which gives the estimate uniformly in $B$.
Taking $\eta<1$ and using the reverse triangle inequality shows
that $w\in L^2$ exactly when $H\in L^2$. If these norms are
infinite, divide the estimate by $\|w\|_{L^2(Y,B)}$, let
$B\to\infty$ and then let $\eta\downarrow0$. This gives
$\int_Y^y w^2\sim9\int_Y^y H^2$, proving \eqref{eq:drift}.

For the last assertion, put
$e(y)=\sup_{0\le l\le1}|P(y+l)-P(y)|$ and suppose $e\in L^1$.
Fix $y\ge Y+1/2$. For $0\le l\le1/2$ and $u\in[y-1/2,y]$,
both $y$ and $y+l$ belong to $[u,u+1]$, so
$|P(y+l)-P(y)|\le 2e(u)$. Average this
bound over $u$. For $1/2<l\le1$, split the increment at $y+1/2$
and apply the bound to both parts. This gives
\[
 e(y)\le4\int_{y-1/2}^{y+1/2}e(z)\,\dd z\longrightarrow0.
\]
The derivative of the moving average $\int_0^1P(y+t)\,\dd t$
is $P(y+1)-P(y)$, whose absolute value is bounded by $e(y)$.
Thus the moving average has a finite limit. Since it differs
from $P(y)$ by at most $e(y)\to0$, the same holds for $P$.

Split the integral for $H(y+1)$ at $y$.
On $[y,y+1]$, integrate by parts using the primitive $P(z)-P(y)$.
This gives $|H(y+1)-e^{-\nu}H(y)|\le 2e(y)$. Integrating the
inequality in $y$ from $Y$ to $B$ and using $e^{-\nu}<1$, we obtain
\[
 (1-e^{-\nu})\int_Y^B |H|
 \le \int_Y^{Y+1}|H|+2\int_Y^B e .
\]
Thus $H\in L^1$. Since $P$ is bounded, integration by parts
in the definition of $H$ shows that $H$ is bounded as well.
Consequently $H\in L^2$.
\end{proof}

\subsection{Local solutions with different density exponents}\label{sec:realization}

Can these different rates occur in solutions of the coupled
equations? We prescribe the particle density on the timelike
axis and solve outward. Local existence near each regular axial
event gives no uniform control of the radial extent of the domain
as $D\downarrow0$. To obtain a strong profile in the coordinates
below, we need a domain whose radius is at least a fixed positive
multiple of the remaining proper time $D$.

\begin{theorem}[Analytic solutions around the center]\label{thm:tube}
Prescribe a positive real-analytic particle density
$n_c(T-D)=n_*(D)$ on $0<D<d_0$ with $n_*\to\infty$ and
$D^2\rho(n_*)\to0$ as $D\downarrow0$. Suppose the normalized traces
\begin{equation}\label{eq:tubehist}
 f_D(t)=n_*(D(1-t))/n_*(D)
\end{equation}
extend holomorphically to a common disc about zero for all
sufficiently small $D$ and converge there locally uniformly to
$(1-t)^{-\alpha}$, where $0<\alpha<1$.
Then there exist $d_1>0$, $0<c_1<1$ and a spherically symmetric
analytic solution of the Einstein--Euler equations with the cold
law \eqref{eq:cold} and the prescribed central history. In polar
areal coordinates with central proper time $s$, the solution
is defined on the tube
\[
 0<T-s<d_1,\qquad 0\le R<c_1(T-s).
\]
The center is regular for $s<T$ and $\int^T h_c\,\dd s<\infty$.
As $s\uparrow T$, the central curvature diverges while the
compactness $2m/R$ tends to zero uniformly in $R$ on the tube.
The central worldline has the strong profile property. In the
rescaled polar coordinates $t=(s-T+D)/D$, $x=R/D$, the metric
and normalized fluid converge smoothly as $D\downarrow0$ to the
flat metric and the fluid profile determined by the potential
\eqref{eq:powerpotential} on compact subsets of $|\bx|<c_1(1-t)$,
$t<1$. The expansions and sharp estimate of
Theorem~\ref{thm:response} hold on sufficiently small fixed
radar triangles about the base point.
\end{theorem}

Taking $n_*(D)=A D^{-\alpha}$ with $A>0$ gives
$\rho_c(T-D)\sim b_0 A^2D^{-2\alpha}$ for every $0<\alpha<1$.
Thus every energy density exponent in $(0,2)$ is compatible
with the strong profile property. The construction in
Appendix~\ref{sec:tubeproof} covers only an inner portion of
the past cone. It remains open whether these local solutions
extend to developments from regular data on the full base of
that cone and whether light emitted in the tube can reach infinity.

\sub{Different central histories with the same limiting wave}
Consider $n_*=A D^{-2/3}y^\sigma$ for large $y=\log(D_0/D)$,
with $\sigma\in\RR$. Then $a=2/3+\sigma/y$, and
\eqref{eq:raychaudhuri} gives
\[
 \Pi=\frac{14}{81}+\frac{5\sigma}{27y}+O(y^{-2}),\qquad
 \frac{\delta_D}{\epsilon_D}\sim 2b_0^2 A^3 y^{3\sigma}.
\]
All these histories yield the same limiting wave \eqref{eq:Phi}.
Since $F'(0)>0$, the two responses are independent even on the
small triangles of Theorem~\ref{thm:tube}. The gravitational correction
dominates for $\sigma>0$ and the sound-speed correction dominates
for $\sigma<0$. Whenever $\sigma\ne0$, the supremum $2/3$
in \eqref{eq:optimal} is not attained. For fixed $0<t<1$ and
$l=-\log(1-t)$,
\[
 P_D(t)-F(t)=\frac{\sigma l F(t)}{y}+O(y^{-2}).
\]
For $\sigma\ne0$, matching the central history leaves a much
smaller error.

The identity \eqref{eq:driftid} uses only the central equation
and thus holds on the tube. To isolate its quadratic term, take
\[
 a(y)=\frac23+\frac{\sin y}{\sqrt y}+\frac{3}{10y}.
\]
The oscillatory term has a convergent integral, so
$D^{2/3}n_*\sim C y^{3/10}$ with $C>0$. Integration by parts
gives $\int_Y^y(a-2/3)^2=\tfrac12\log y+C'+o(1)$. The logarithmic
terms cancel in \eqref{eq:driftid} since $(5/9)(3/10)=1/6$. Thus
$\int_Y^\infty(\Pi-14/81)$ converges even though the density
prefactor diverges and the gravitational correction dominates
in $\mathcal B_D$.

Theorem~\ref{thm:tube} applies to both examples. Choose branches
of the logarithm and square root that are real for real $t$ near
zero. Then
\[
 \log f_D(t)=\int_0^{-\log(1-t)}a(y+z)\,\dd z ,
\]
and $a(y+z)\to2/3$ uniformly on bounded complex discs in $z$.
This gives the required holomorphic convergence in
\eqref{eq:tubehist}.

\section{Analytic solutions with prescribed central density}\label{sec:tubeproof}

The radial velocity vanishes at the center by symmetry. Its
first radial derivative there measures the fractional rate of
change of the radius of an infinitesimal material ball. Once
we prescribe the central particle density, conservation of
particle number fixes that derivative. The field equations then
determine the higher radial derivatives. In a related expansion,
Giamb\`o and Magli~\cite[Section~3, after (28)]{GM} show that,
for a given equation of state, one free function remains. They
leave open whether their series converges. Here we use central
proper time and areal radius to prove convergence on a neighborhood
of uniform size in units of $D$.

\subsection{A radial system in polar areal coordinates}
In physical units, with areal radius $R$ and mass $m$, write
\[
 g=-e^{2\psi}\dd s^2+J^{-1}\dd R^2+R^2\dd\omega^2,\qquad
 J=1-2m/R,\qquad
 V=e^{-\psi}\cosh b\,\pa_s+\sqrt J\sinh b\,\pa_R .
\]
Here $b$ is the rapidity in the polar frame. The condition
$\psi(s,0)=0$ makes $s$ the proper time at the center. In this
appendix $t=(s-s_0)/D$ and $x=R/D$ are rescaled polar coordinates
about $s_0=T-D$. Set $N=n/n_*(D)$, $\epsilon=\epsilon_D=h_*^{-1}$,
$\delta=\delta_D=D^2\rho(n_*)$ and
$H=h/h_*=\epsilon+(1-\epsilon)N$. In these units the normalized
equation of state is analytic near the limiting central state
$(N,\epsilon)=(1,0)$. Indeed,
\[
 \bar\rho=\frac{\rho}{\rho(n_*)}
    =\frac{2\epsilon N+(1-\epsilon)N^2}{1+\epsilon},
 \qquad \bar p=\frac{p}{\rho(n_*)}=\frac{(1-\epsilon)N^2}{1+\epsilon}.
\]
An observer at fixed areal radius measures the normalized energy
density $E=(\bar\rho+\bar p)\cosh^2 b-\bar p$ and radial stress
$S=(\bar\rho+\bar p)\sinh^2 b+\bar p$. We absorb the lapse into
the fluid variables by setting
\[
 P=e^\psi N\sinh b,\quad Q=e^\psi H\cosh b,\quad
 j=m/R,\quad B=\psi-\tfrac12\log J,\qquad J=1-2j .
\]
For $x>0$ the radial system is
\begin{equation}\label{eq:tubesys}
\begin{aligned}
 P_x+2P/x&=-\pa_t(J^{-1/2}N\cosh b),&
 Q_x&=-\pa_t(J^{-1/2}H\sinh b),\\
 j_x+j/x&=4\pi\delta x E,&
 B_x&=4\pi\delta x (E+S)/J .
\end{aligned}
\end{equation}
The first equation follows from particle conservation with
current $nV$ and volume factor $e^\psi J^{-1/2}R^2$ per unit
solid angle. For the second equation, use
\[
 hV^\flat=-h e^\psi\cosh b\,\dd s+hJ^{-1/2}\sinh b\,\dd R .
\]
As in Section~\ref{sec:pressure}, we impose the radial Euler
equation in the form $\dd(hV^\flat)=0$. The minus sign in the
equation for $Q_x$ comes from the time component of the one-form.
Regularity gives $P(t,0)=0$ and $b(t,0)=0$. Since
$N(t,0)=f_D(t)$ and $J(t,0)=1$, letting $x\to0$ in the first
equation gives
\[
 3P_x(t,0)=-f_D'(t),\qquad
 b_x(t,0)=-\frac{f_D'(t)}{3 f_D(t)} .
\]
In particular, $b_x(0,0)=-a(y)/3$, in agreement with the
contraction rate in Section~\ref{sec:example}.
The orbit space identities of Section~\ref{sec:bootstrap} give
\[
 \G^s{}_s=-2m_R/R^2,\qquad
 \G^R{}_R=2J\psi_R/R-2m/R^3 .
\]
Since $\Stress^s{}_s=-\rho(n_*)E$ and
$\Stress^R{}_R=\rho(n_*)S$, the diagonal equations read
\[
 m_R=4\pi R^2\rho(n_*) E,\qquad
 \psi_R=\frac{m/R^2+4\pi R\rho(n_*)S}{J}.
\]
In the expression for $B_R$, the terms in $m/R^2$ cancel
because $J_R=-2m_R/R+2m/R^2$. Rescaling now gives the second
line of \eqref{eq:tubesys}.

\subsection{Uniform convergence of the radial series}
With $s$ fixed by the central proper time, regularity leaves
only one free function in the axial data for $U=(P,Q,j,B)$.
In terms of $f_D$ from \eqref{eq:tubehist}, the data are
\[
 U(t,0)=U_0(t)=(0,\epsilon+(1-\epsilon)f_D(t),0,0).
\]
For fixed $j,B,\epsilon$, the Jacobian determinant of the change
of fluid variables is
\[
 \det\frac{\partial(P,Q)}{\partial(N,b)}
 =e^{2\psi}\big[\epsilon\sinh^2 b-(1-\epsilon)N\big]
 =e^{2\psi}H\cosh^2 b\,(\tanh^2 b-c^2),
 \qquad c^2=\frac{(1-\epsilon)N}{H}.
\]
The radial formulation degenerates at a sonic point. When
$j=B=b=0$ and $N=1$, the determinant is $-(1-\epsilon)$.
The analytic inverse function theorem gives a unique local
branch for $N,b$ as functions of $(P,Q,j,B,\epsilon)$ near
$(0,1,0,0,0)$. We choose the branches of $\sqrt J$ and $\log J$
that take the values $1$ and $0$ at $J=1$. Since $f_D(0)=1$,
the holomorphic convergence in \eqref{eq:tubehist} keeps the data
in this neighborhood on a smaller common disc. After a further
reduction of the radius, Cauchy's formula gives a uniform bound
on $U_0'$.

Set $W=U-U_0$. Since the diagonal matrix $\Lambda$ below
annihilates $U_0$, the equations become
\begin{equation}\label{eq:tuberec}
 W_x+x^{-1}\Lambda W=C(t,x,W)+B_1(t,x,W)W_t,
 \qquad \Lambda=\operatorname{diag}(2,0,1,0),\qquad W(t,0)=0 .
\end{equation}
To see where the time derivatives enter, define the column vectors
\[
 \mathcal A(U)=J^{-1/2}(N\cosh b,H\sinh b,0,0)^{\mathsf T},
 \qquad
 \mathcal E(U)=\big(0,0,E,(E+S)/J\big)^{\mathsf T}.
\]
For fixed $D$, the parameters $\epsilon$ and $\delta$ are
independent of $t$ and $x$. Substituting $U=U_0+W$ in the radial
system and applying the chain rule on the inverse branch gives
\[
 B_1=-D_U\mathcal A(U_0+W),\qquad
 C=4\pi\delta x\,\mathcal E(U_0+W)+B_1 U_0'(t).
\]
The entries of $B_1$ and $C$ are holomorphic and uniformly
bounded on a fixed polydisc in $(t,x,W)$ and converge on
compact subsets as $D\to0$. Multiplication by $x$ gives a
Fuchsian system with $x$ as the singular variable
(see \cite[Section~4]{AR}). We prove a uniform lower bound on
the radius of convergence directly.

Write $W=\sum_{k\ge1}W_k(t)x^k$. To recover component $i$ of
$W_k$, take the coefficient of $x^{k-1}$ on the right of
\eqref{eq:tuberec} and divide by $k+\Lambda_{ii}$. Only the
lower-order coefficients and their time derivatives enter.
Since $\Lambda_{ii}\ge0$, every divisor is at least $k$. We must
still control the repeated time derivatives.

Choose $r_0>0$ so that the closed polydisc of radius $r_0$ in
all six variables lies inside this common domain. Let $M_0\ge1$
bound the entries there. By Cauchy's estimate, each Taylor
coefficient of total degree $l$ has modulus at most $M_0 r_0^{-l}$. Thus
each entry is majorized coefficientwise by
\[
 \frac{M_0}{1-(t+x+z_1+\cdots+z_4)/r_0},
\]
where the $z_i$ stand for the components of $W$. Consider the
scalar problem
\[
 w_x=\frac{M_0(1+4w_t)}{1-(t+x+4w)/r_0},\qquad w(t,0)=0 .
\]
Along its characteristics $\xi=t+4w$ is constant. Equivalently,
\[
 \xi=t+4M_0\int_0^x\frac{\dd z}{1-(z+\xi)/r_0}.
\]
Take $|t|<r_0/8$ and $|x|<a_0=r_0/[64(1+M_0)]$.
For $|\xi|\le r_0/4$ the integrand has modulus at most two
along the straight segment from $0$ to $x$. The right side maps
the closed disc $|\xi|\le r_0/4$ into itself, since
$r_0/8+8M_0a_0<r_0/4$. Its derivative with respect to $\xi$
has modulus at most $16M_0a_0/r_0<1/4$. Iteration therefore
gives a holomorphic fixed point. Implicit differentiation
verifies the scalar equation for $w=(\xi-t)/4$, with
$|w|\le2M_0a_0<r_0/32$.

Write $w=\sum_{k\ge1}w_k(t)x^k$. The scalar equation gives
nonnegative Taylor coefficients in $t,x$ by induction on the
power of $x$. Suppose that $w_l(t)$ majorizes each component
of $W_l(t)$ coefficientwise for $l<k$. The
comparison persists after differentiation in $t$, since
differentiating a power series multiplies each coefficient by
a nonnegative integer. To compute the coefficient of $x^{k-1}$
we may truncate both $W$ and $W_t$ after $x^{k-1}$. Products
and sums preserve the comparison with the scalar right side,
where the factor four accounts for the four entries in each
matrix row. Dividing by $k+\Lambda_{ii}\ge k$ proves the
comparison at order $k$, including the initial step $k=1$.

Each component of $W$ is consequently bounded in absolute
value by $w(|t|,|x|)<r_0/32$. In particular,
$|t|+|x|+4w(|t|,|x|)<r_0$, so the geometric series used to
majorize the coefficients also converges after substitution.
All these series converge normally on smaller bidiscs.
We may therefore substitute the sums
into \eqref{eq:tuberec}, with $W/x$ extended across zero.
At each fixed radial order the recursion gives convergence
of every Taylor coefficient as $D\to0$. The common summable
majorant then gives locally uniform convergence. Cauchy's
formula extends this convergence to all derivatives.

It remains to check regularity at the center. Complex conjugation
preserves the equations and data. By uniqueness, the solution
is real for real $t,x$. The same argument shows that reflection
in $x$ changes the sign of $P$ and preserves $Q,j,B$. Thus $b$
is odd in $x$ and $N,\psi,J$ are even. The mass equation gives
$j=O(x^2)$. In Cartesian coordinates with $x=|\bx|$, the radial
correction to the spatial metric and the spatial components of
the velocity are, respectively,
\[
 (J^{-1}-1)\frac{x_i x_j}{x^2},\qquad
 \sqrt J\sinh b\,\frac{x_i}{x}.
\]
The quotients $(J^{-1}-1)/x^2$ and $\sinh b/x$ are analytic
in $t,x^2$, including at $x=0$. Cauchy's formula on smaller
discs gives convergence of these quotients with all derivatives,
hence smooth convergence through the axis in Cartesian coordinates.
We shrink the common bidisc so that $N,J>0$ on its real slice.

The two radial constraints give exact formulas
\[
 j=4\pi\delta x^2\!\int_0^1 z^2 E(t,zx)\,\dd z,\qquad
 B=4\pi\delta x^2\!\int_0^1 z\,\frac{E+S}{J}(t,zx)\,\dd z .
\]
Thus $j$ and $B$ are both $O(\delta x^2)$ uniformly on smaller
bidiscs. Write $\bar\rho_0,\bar p_0$ for the values of $\bar\rho$
and $\bar p$ at $N=f_D(t)$. The integrands are even in $x$.
Using $\psi=B+\tfrac12\log(1-2j)$, we obtain
\[
 j=\tfrac{4\pi}{3}\delta\bar\rho_0 x^2+O(\delta x^4),\qquad
 \psi=\tfrac{2\pi}{3}\delta(\bar\rho_0+3\bar p_0)x^2+O(\delta x^4).
\]
The quadratic term in the lapse involves the same combination
of density and pressure as the central Raychaudhuri equation.

\subsection{Constraint propagation and gluing of local solutions}
So far we have used the two diagonal Einstein equations on the
orbit space. To recover the mixed and angular equations, set
$K^\mu{}_\nu=\G^\mu{}_\nu-8\pi \Stress^\mu{}_\nu$ in physical
variables. The two fluid equations imply conservation of
stress-energy.
Indeed, $\dd p=n\,\dd h$ and $g(V,V)=-1$ give
\[
 \nabla_\mu\Stress^\mu{}_\nu
 =hV_\nu\nabla_\mu(n V^\mu)
     +n V^\mu[\dd(hV^\flat)]_{\mu\nu}=0 .
\]
By the contracted Bianchi identity, for $R>0$,
\[
 0=\nabla_\mu K^\mu{}_\nu
 =\frac{1}{\sqrt{|\det g|}}\pa_\mu
     \big(\sqrt{|\det g|}K^\mu{}_\nu\big)
       -\tfrac12 K^{\alpha\beta}\pa_\nu g_{\alpha\beta}.
\]
Spherical symmetry eliminates the mixed orbit--sphere components
and makes the two angular eigenvalues equal. Since
$K^s{}_s=K^R{}_R=0$, the time component reduces to
\[
 \pa_R(e^\psi J^{-1/2}R^2 K^R{}_s)=0 .
\]
Here $K^{\mu\nu}\pa_s g_{\mu\nu}=0$ because the orbit metric
is diagonal, the corresponding diagonal components of $K$
vanish and the angular metric is independent of $s$. The radial
flux is constant in $R$ and vanishes at $R=0$ since $K^R{}_s$
is bounded there. Thus $K^R{}_s=0$, and symmetry gives
$K^s{}_R=0$. The radial divergence equation now reduces to
$-2K^\theta{}_\theta/R=0$, proving the angular equation.
By continuity in Cartesian coordinates, all equations hold
on the axis.

We next show that solutions constructed at different scales
agree on overlaps. Choose $0<r_2<1/2$ so that the bidisc of
radius $2r_2$ lies strictly inside the common domain of
convergence. For each $s_0=T-D$ with $D$ sufficiently small,
restrict the solution to the rectangle $|s-s_0|<r_2D$,
$|R|<r_2D$. Any two overlapping rectangles share an open
interval on the axis. Choose $s'$ in
that interval and express both solutions in units of $D'=T-s'$
and $n_*(D')$. In these units the parameters in \eqref{eq:tubesys}
are $\epsilon_{D'}$ and $\delta_{D'}$ for both solutions.
Both have $N=1$ and $b=j=B=0$ at the chosen event, so they lie
on the same inverse branch near it. Their axial data agree on
an interval about $s'$, so the recursion in \eqref{eq:tuberec}
gives identical radial series. The solutions therefore agree near
$(s',0)$ and, by real analyticity, on the entire connected overlap.

Choose $d_1$ small enough that for every $0<D<d_1$ the rectangle
lies within the prescribed time interval and all the preceding
estimates hold. The union of these rectangles contains the tube
$0<T-s<d_1$, $0\le R<c_1(T-s)$ for any fixed $0<c_1<r_2$. Indeed,
at each time $s$ we can use the rectangle centered at $s$ itself.

Integrating the mass equation gives $j=O(\delta_D x^2)$ in each
rectangle. Thus $2m/R$ tends uniformly to zero on the tube as
$s\uparrow T$, while $\Ric(V,V)_c=4\pi(\rho_c+3p_c)$
diverges. Since $a(y)=f_D'(0)\to\alpha<1$, we have
$n_*=\exp(\alpha y+o(y))$ and the central enthalpy integral
is finite.

\subsection{Convergence in polar and radar coordinates}
At $\delta=\epsilon=0$ the limiting recursion gives $j=B=0$.
The fluid equations reduce to $P_x+2P/x=-Q_t$ and
$Q_x=-P_t$. Thus $Q=\phi_t$ and $P=-\phi_x$ for a radial
free wave with $\phi_t(t,0)=(1-t)^{-\alpha}$. On the rectangle
$|t|,|x|<r_2$, both $t\pm x$ lie in the larger interval
$(-2r_2,2r_2)$ on the axis. Since the limiting equations hold
on the larger bidisc, we can integrate along both rays as in
Section~\ref{sec:wave}. The normalization $\phi(0,0)=0$ gives
$\phi=(1-\alpha)^{-1}-\Phi_\alpha$ with $\Phi_\alpha$ as in
\eqref{eq:powerpotential}. In particular, $N^2=Q^2-P^2=Z$.

So far we have proved convergence near $t=0$. To reach any
fixed $t_0<1$, recenter at the scale $D'=D(1-t_0)$ and write
$t'=(t-t_0)/(1-t_0)$, $x'=x/(1-t_0)$. Since $a\to\alpha$,
integration over a fixed interval of logarithmic time gives
$n_*(D')/n_*(D)\to(1-t_0)^{-\alpha}$. By homogeneity of
\eqref{eq:powerpotential}, this is precisely the factor relating
the two wave gradients. In particular, the normalized energy
density $Z_D=\rho/\rho(n_*(D))$ transforms as
\[
 Z_D(t,x)=\frac{\rho(n_*(D'))}{\rho(n_*(D))}
                   Z_{D'}(t',x'),\qquad
 \frac{\rho(n_*(D'))}{\rho(n_*(D))}\longrightarrow(1-t_0)^{-2\alpha}.
\]
At a given event, the rescaled metric and velocity have the
same components in the two charts. The factors from the coordinate
dilation cancel those from the rescalings of the fields. Thus
the limits agree on overlaps.

The domains $1-d_1/D<t<1$, $|\bx|<c_1(1-t)$ exhaust
$\OO=\{t<1,\ |\bx|<c_1(1-t)\}$. Since $c_1<r_2$, finitely
many recentered rectangles cover each compact subset, giving
smooth convergence
\[
 (g_D,V_D,\rho/\rho(n_*))\longrightarrow
 \bigl(\mink,-\nabla_{\mink}\phi/\sqrt Z,Z\bigr).
\]
In Cartesian spatial coordinates the rescaled polar maps have
the required frame normalization at the origin. The central
curves are $(\sigma,0)$, at distance
$c_1(1-\sigma)/\sqrt{1+c_1^2}$ from $\partial\OO$, and
$Z(\sigma,0)=(1-\sigma)^{-2\alpha}$. This proves the strong
profile property.

For the correction estimates, both legs of each radar signal
must remain inside the tube. On a signed diameter take
$|t|,|x|\le a$ with $3a<r_2$ and $a<c_1(1-3a)$. From $(t,x)$
integrate the two null equations
\[
 \frac{\dd t_\pm}{\dd z}
    =\pm e^{-\psi(t_\pm,z)}J(t_\pm,z)^{-1/2},\qquad
 t_\pm(x)=t
\]
back to $z=0$. For sufficiently small $D$, the slopes have
absolute value at most two, so $|t_\pm|\le3a$ throughout and
$|z|<c_1(1-t_\pm)$. Smooth convergence of the coefficients
implies that the central readings $u=t_+(0)$ and $v=t_-(0)$
converge smoothly to $t-x$ and $t+x$, respectively. Reflection
interchanges the readings.

The map $(t,x)\mapsto((u+v)/2,(v-u)/2)$ fixes the origin.
Write this map as $\mathrm{Id}+E_D$. For small $D$, the
Lipschitz constant of $E_D$ is less than $1/2$. For each
$|w|\le a/2$, the map $z\mapsto w-E_D(z)$ is then a
contraction of the closed ball $|z|\le a$ into itself. Its
unique fixed point gives the inverse at $w$. By implicit
differentiation, the inverses converge smoothly to the identity.
Their time components are even in the radial variable and
their radial components are odd. In radar coordinates $r$ is
the signed polar radius $x$ composed with the inverse map.
The radial metric coefficient determines $e^{2L}$. Since the
coordinate change tends smoothly to the identity, the ratio
of the radial component of the velocity to its time component
tends to $P/Q$, where
$P=-\phi_x$ and $Q=\phi_t$ are the limiting polar variables. Hence
\[
 N_D\to\sqrt{Q^2-P^2},\qquad
 \beta\to\tfrac12\log\frac{Q+P}{Q-P}.
\]
Since $W_s=Q+sP$, these are precisely the limits in
Theorem~\ref{thm:response}. All the fields converge smoothly
on the signed extension of each sufficiently small fixed radar
triangle. Since $F'(0)=\alpha>0$, the two corrections are linearly
independent there. This completes the proof of
Theorem~\ref{thm:tube}.\hfill$\square$

\section{Visibility and curvature in other collapse models}\label{sec:examples}

A light ray emerging from a singularity can become trapped farther
out. Even if it escapes, can a sequence of signals emitted along
a single incomplete causal geodesic reach infinity by a fixed
retarded time while the curvature in a parallel frame diverges
at the emission events?
Definition~\ref{def:visible} requires such a sequence. For a
finite dust cloud we can follow these signals from the regular
center to infinity.

\subsection{Light from the regular center of a dust cloud}\label{sec:dust}

Consider the smooth, finite Lema\^itre--Tolman--Bondi dust clouds
studied by Ortiz and Sarbach~\cite[Theorems~1 and~2]{OS}. The authors
scale the initial density by $\mu^2$ and the initial radial
velocity by $\mu$. For sufficiently small $\mu>0$, the earliest
outgoing radial ray from the central singularity crosses the
surface at areal radius $R>2M$, where $M$ is the total mass.

This ray is a generator of the Cauchy horizon. Let $s$ denote
dust proper time measured from the initial slice and label each
shell by its initial areal radius $\chi$.
Write $\mathcal E_d(\chi)$ for the shell's specific energy.
In these coordinates an outgoing radial ray satisfies
\[
 \frac{\dd s}{\dd\chi}
   =\frac{R_\chi}{\sqrt{1+2\mathcal E_d(\chi)}} .
\]
Let $T$ be the central focusing time. A ray emitted from the
regular center at $0<s<T$ starts strictly below the horizon
generator $s=s_H(\chi)$ in the $(\chi,s)$ plane.
Uniqueness for the ray equation prevents the earlier ray from
meeting the generator at any $\chi>0$. To see that the earlier ray
reaches the surface, let $\chi_s$ be the surface label.
Choose $0<\epsilon<\chi_s$ small enough that the earlier ray is
defined up to $\epsilon$. The region $\epsilon\le\chi\le\chi_s$,
$0\le s\le s_H(\chi)$ is compact and regular. There are no shell
crossings, and the generator passes each shell before it focuses.
Once the earlier ray reaches $\chi=\epsilon$, it stays in this
region because $s$ increases along the ray and the ray remains
below the generator. The continuation theorem for ordinary
differential equations therefore extends the ray to $\chi_s$.
It crosses the collapsing surface at a larger radius than the
generator does.

Outside $2M$, Schwarzschild retarded time increases along the
timelike surface and remains constant along each outgoing radial
ray. The finite retarded time at which the generator crosses the
surface is an upper bound for the arrival times of all earlier
rays at $\Iplus$.
This comparison uses only the region up to the Cauchy horizon.

To compute the curvature at emission, write $m(\chi)$ for the
Misner--Sharp mass and use the dust equations
\[
 \dot R^2=2m/R+2\mathcal E_d,\qquad 4\pi\rho R^2R_\chi=m_\chi .
\]
At each fixed regular time, smoothness at the center gives
\[
 R=a_d(s)\chi+O(\chi^3),\quad m=m_3\chi^3+O(\chi^5),\quad
 \mathcal E_d=e_2\chi^2+O(\chi^4),\qquad m_3>0 .
\]
Taking $\chi\to0$ at fixed $s$ gives
$\dot a_d^2=2m_3/a_d+2e_2$ and $4\pi\rho_c=3m_3/a_d^3$.
This order of limits requires no uniformity in the expansions
as $s$ approaches the focusing time $T$.
On the collapsing branch the mass term dominates as $a_d\downarrow0$,
so $\dd(a_d^{3/2})/\dd s\to-3\sqrt{2m_3}/2$. Consequently
\[
 a_d^3\sim\tfrac92 m_3(T-s)^2,\qquad
 (T-s)^2\rho_c\longrightarrow\frac{1}{6\pi} .
\]
The emitter at the center follows a timelike geodesic of finite
proper lifetime $T$. In a parallel tetrad with time axis $V$, the quantity
$\Ric(V,V)=4\pi\rho_c$ is a fixed contraction of the curvature
components. Its divergence forces the parallel-frame norm to
diverge. The initial center belongs to the chronological past of
this geodesic. Thus the geodesic meets both the curvature and the escape
conditions of Definition~\ref{def:visible}, yet $D^2\Ric(V,V)\to2/3$.
This excludes a strong profile along the central worldline.
Dust lies outside Conjecture~\ref{conj} because $p'=0$ everywhere.

For spatially flat homogeneous dust, the identity
$\rho_c=1/(6\pi D^2)$ holds exactly. In a finite homogeneous ball all shells focus
simultaneously, so sufficiently late rays from the center cannot
cross the surface outside $2M$. Thus the leading term in the
central density alone does not determine whether light escapes.

Our comparison of outgoing rays uses spherical symmetry. Nolan and
Debnath~\cite[Proposition~5]{ND} consider marginally bound,
axially symmetric Szekeres dust. Let $r$ and $F$ denote their
shell label and mass function. Under their regularity and
no-crossing assumptions, a strictly negative right derivative of
$F/r^3$ at $r=0$ guarantees an outgoing polar null geodesic from
the central singularity. The linear term in $F/r^3$ is absent
from the smooth spherical data above. Their result establishes local visibility.

\sub{What changes at a shell crossing?}
Naked shell crossings occur in spherical dust collapse~\cite{YSM,Nolan}.
At a crossing, the radial separation of neighboring shells tends
to zero while their areal radii remain positive. In marginally
bound dust,
follow a shell with $m>0$ and $m_\chi>0$ up to a crossing at
proper time $T$, where $R\to R_*>0$ and $R_\chi\to0$.
Differentiating $\dot R=-\sqrt{2m/R}$ with respect to $\chi$ gives
$\dot R_\chi\to-m_\chi/\sqrt{2mR_*}$. With $D=T-s$ on this shell,
\[
 R_\chi\sim \frac{m_\chi D}{\sqrt{2mR_*}},\qquad
 \rho\sim\frac{1}{4\pi D}\sqrt{\frac{2m}{R_*^3}} .
\]
Here $m$ is half the mass variable used by
Nolan~\cite[eqs.~(1)--(3)]{Nolan}. The density asymptotics give
the off-center entry in Table~\ref{tab:scaling}. The decay
$D^2\rho\to0$ alone settles neither the existence of a strong
profile nor the escape of light in bounded retarded time.

\subsection{The roles of pressure and the stellar surface}

\lead{Constant sound speed.}
Ori and Piran~\cite{OP} give numerical evidence for relativistic
Larson--Penston collapse. For $p=\kappa\rho$ with sufficiently
small $\kappa>0$, Guo, Had\v zi\'c and
Jang~\cite[Theorems~1.1--1.2]{GHJ} construct the self-similar
solution and embed its core in an asymptotically flat spacetime.
In their comoving time $\tau<0$, the central lapse $N_c$ is
constant and the central density is
$\rho_c=\Sigma(0)/(2\pi\tau^2)$, where $\Sigma(0)>0$ is the
central value of their similarity profile~\cite[eqs.~(2.19)
and (2.23)]{GHJ}. Thus $D=N_c|\tau|$ and
$D^2\rho_c=N_c^2\Sigma(0)/(2\pi)$. Both identities remain valid
after the core is embedded in the asymptotically flat spacetime.

The constant positive value of $D^2\rho_c$ excludes a strong
central profile by Proposition~\ref{prop:tests}(i).
Guo, Had\v zi\'c and Jang use the incompleteness of future null
infinity as their criterion for nakedness. Verifying the reception
condition in Definition~\ref{def:visible} would require a separate
argument. A constant positive sound speed also precludes the
surface behavior required by Definition~\ref{def:star}.

For spherically symmetric self-similar backgrounds, small
$C^{1,\alpha}$ perturbations of an external massless scalar
field~\cite{LZ} or of the initial conformal metric~\cite{LLZ} can
produce trapped surfaces. These instability results leave open
the fate of finely tuned data.

\lead{Sound speed at the surface.}
Harada~\cite[Sections~III--V]{Harada} reports numerical evidence
for naked singularities in some initially diffuse, highly
relativistic fluids with $1<\gamma\lesssim1.01$. His simulations
use thresholds for the central density contrast and the lapse.
The fluid starts at rest. Set the particle mass to one, so that
the rest-mass density $n$ equals the particle density. Let $R_s$
be the initial surface radius. The equation of state and the
initial density profile are
\[
 p=K_{\rm p} n^\gamma,\qquad \rho=n+p/(\gamma-1),\qquad
 n_{\rm initial}=n_0[1-(R/R_s)^2]\quad(0\le R\le R_s)
\]
with $K_{\rm p},n_0>0$. The particle density vanishes linearly at
the initial surface. The physical vacuum condition concerns the
squared sound speed, which satisfies
\[
 w=\frac{\dd p}{\dd\rho}
  =\frac{\gamma K_{\rm p} n^{\gamma-1}}
         {1+\gamma K_{\rm p} n^{\gamma-1}/(\gamma-1)}
  \sim C(R_s-R)^{\gamma-1}
 \quad (R\uparrow R_s) .
\]
On this time-symmetric slice, the outward normal derivative
$\partial_\nu R$ tends to $\sqrt{1-2M/R_s}>0$ at the untrapped
surface, where $M$ is the total mass. Differentiating the exact
expression for $w$ gives
$\dd w/\dd n\sim\gamma(\gamma-1)K_{\rm p}n^{\gamma-2}$.
Hence $|\pa_\nu w|\to\infty$ for $1<\gamma<2$, in violation of
the physical vacuum condition.

\lead{Counterrotating particles.}
In the marginally bound cluster of Harada, Iguchi and
Nakao~\cite{HIN}, the specific angular momentum equals four
times the Misner--Sharp mass. Kudoh, Harada and Iguchi~\cite{KHI}
analyze the timelike naked singularity at the center of this
cluster. In terms of their shell label $r$, the mass is
$F=F_3r^3+O(r^5)$ and the areal radius is
$R=(1-t/t_0)^{2/3}r+O(r^3)$, where $t$ is proper time at the
regular center and $t_0^2=2/(9F_3)$~\cite[eqs.~(4)--(5), (14),
(16)--(18)]{KHI}. At fixed $t<t_0$, $F/R=O(r^2)$.
Hence the ratio of tangential pressure to density,
$8F^2/(R^2+16F^2)$, vanishes at the center. Letting $r\to0$ in $4\pi\rho R^2R_r=F_r$ gives
\[
 \rho_c=\frac{3F_3}{4\pi(1-t/t_0)^2}
       =\frac{1}{6\pi(t_0-t)^2}.
\]
The central density thus agrees exactly with that of spatially
flat homogeneous dust at the same remaining proper time. Away
from the center, the tangential pressure is nonzero while the
radial pressure vanishes, so the stress tensor cannot have the
perfect-fluid form in \eqref{eq:EE}. The prescribed particle
momenta also fall outside the smooth kinetic model of
Appendix~\ref{sec:kin}.

\lead{Ingoing null dust.}
For the linear mass profile $m=\mu v$ in advanced time $v>0$,
the outgoing radial equation $\dd R/\dd v=(1-2m/R)/2$
admits a ray $R=bv$ when $2b^2-b+2\mu=0$. The discriminant
$1-16\mu$ explains the constant in the sufficient condition of
Wheeler~\cite[Proposition~3(i)]{Wheeler} for more general mass
profiles. Suppose $m(v)$ is continuous, nondecreasing and
piecewise $C^1$. Assume also that it vanishes for $v\le0$, is
positive for $v>0$ and is eventually constant. If
$\sup_{v>0}m(v)/v<1/16$, a one-parameter family of outgoing
radial rays from the singular origin reaches arbitrarily large
radii. The singularity is the \emph{past} endpoint of each such
ray. Definition~\ref{def:visible} requires a sequence of emissions
along a geodesic approaching its \emph{future} endpoint.
A single null stream also lacks a timelike rest frame.

\subsection{Scalar fields and vacuum tidal forces}

\lead{Continuous scaling.}
A massless scalar field with timelike gradient locally describes
a stiff fluid. Write its stress tensor as
$\Stress[\varphi]=\dd\varphi\otimes\dd\varphi
-\tfrac12 g\,g^{-1}(\dd\varphi,\dd\varphi)$.
In the self-similar region of Christodoulou's
examples~\cite{Chr}, the scalar takes the form
\[
 \varphi=\chi(-R/u)-k_\varphi\log(|u|/u_0)
\]
in an outgoing Bondi coordinate $u<0$. Changing the arbitrary
scale $u_0>0$ only shifts $\chi$ by an additive constant.
In the convention
$\G=8\pi\Stress[\varphi]$ used here, $k_\varphi=k/\sqrt{4\pi}$,
where $k\ne0$ is the amplitude in Singh's convention
$\G=2\Stress[\phi]$~\cite[eqs.~(1.1), (1.4)]{Singh}.
The central lapse is constant, so $D\propto|u|$. At the regular
center the spatial gradient vanishes by symmetry, and the unit
tangent $V$ to the central worldline satisfies
$|V\varphi|=|k_\varphi|/D$. Thus
\[
 D^2\rho_c=\tfrac12 D^2(V\varphi)^2
          =\tfrac12 k_\varphi^2=\frac{k^2}{8\pi}.
\]
This identity uses exact self-similarity. Singh~\cite{Singh} also
constructs approximately self-similar examples by tuning the data.

\lead{Discrete scaling.}
Suppose a discrete homothety preserves the center and scales $D$
by a factor $0<b<1$. The homothety preserves the covariant Einstein
tensor and maps the central unit tangent $V$ to $b$ times the unit
tangent at the image point. Thus $\rho_c=\Stress(V,V)$ satisfies
\[
 (b^jD)^2\rho_c(T-b^jD)=D^2\rho_c(T-D),\qquad j=0,1,\dots .
\]
Equivalently, $D^2\rho_c=P(\log(D_0/D))$, where $P$ has period
$-\log b$. Any nonzero value recurs at arbitrarily late times.
The curvature argument of Proposition~\ref{prop:tests}(i) applies
to any stress tensor. The rescaled Einstein tensor evaluated on
the time axis at the origin is $8\pi D^2\rho_c$.
Choose a sequence of scales at which the same nonzero value
recurs. Along this sequence, no subsequence of the rescaled
metrics can converge in $C^2$ to the Minkowski metric.
In Section~\ref{sec:pressure}, a periodic translation limit of
the compression rate gives discrete scaling of the normalized
fluid even though $D^2\rho_c\to0$.

Reiterer and Trubowitz~\cite{RT} give a computer-assisted proof
that a discretely self-similar solution of the Einstein--scalar
field equations exists near the past light cone.
Mart\'in-Garc\'ia and Gundlach~\cite{MG}
study the global critical solution numerically. Cicortas and
Kehle~\cite{CK} construct discretely self-similar data on the
past cone and an exterior with incomplete future null infinity.
The central scaling argument above requires an interior containing
the regular center.

\lead{Other scalar models.}
An and Wu~\cite{AW} construct spacetimes with incomplete future
null infinity and a singular inner Cauchy horizon from nonspherical
Einstein--scalar field data. Zheng~\cite{Zheng} constructs
spherically symmetric examples for the Einstein--Maxwell system coupled to
a charged scalar field, starting from one-ended asymptotically
flat $C^{1,\alpha}$ characteristic data. Neither model prescribes
an isolated barotropic star.

\lead{Vacuum.}
Shlapentokh-Rothman~\cite[Theorem~1.3 and Remark~1.2]{SR}
glues an interior to the exterior of Rodnianski and
Shlapentokh-Rothman~\cite{RSR}. On the complete asymptotically
flat initial cone, the metric has limited regularity in the null
direction ($C^{1,s}$ for some $s>0$). Future null infinity is
incomplete. In vacuum all curvature is Weyl curvature. If the
emission events in Definition~\ref{def:visible} lie in a vacuum
region of a stellar development, the Ricci tensor vanishes there
even as the curvature in a parallel frame diverges. Finding a
fluid worldline with the same chronological past as the emitting
geodesic would then require information beyond the local Ricci
tensor.

\section{Singular profiles in collisionless matter}\label{sec:kin}

In flat spacetime a freely moving particle conserves its momentum.
How, then, can the energy density of a collisionless gas diverge
in a flat limit? The answer depends on the momenta of the particles
entering the region of observation.

\subsection{Visibility in massless Vlasov collapse}

Rendall and Vel\'azquez~\cite[Section~7, eq.~(7.10)]{RV} study
spherically symmetric, asymptotically flat solutions with
measure-valued massless matter. They call the singularities in
these solutions \emph{veiled}.
The incomplete central geodesic lies inside a flat region
$r<y_0(-t)$, where $r$ is areal radius and $y_0>0$ is constant.
The curvature along this geodesic vanishes. Hence the central
geodesic cannot witness visibility in the sense of
Definition~\ref{def:visible}, regardless of whether light escapes
from nearby regions of large curvature.

Moschidis~\cite{Mos} has announced a spherically symmetric
solution of the massless Einstein--Vlasov system with a locally
naked singularity, finite total blueshift along its past null cone
and initial data of limited differentiability.
For smooth initial data describing massive particles, we ask
whether light from regions of arbitrarily large curvature can
reach infinity in bounded retarded time and, if so, what a
material observer would see.

\subsection{A profile condition for Einstein--Vlasov stars}

For uncharged particles of unit mass, replace $(w,v)$ in
Definition~\ref{def:star} by a nonnegative distribution
$f_0\in C_c^\infty(T^*\Sigma)$ on the initial cotangent bundle.
Retain the geometric conditions and impose the Einstein constraints
with the Vlasov source. Require the occupied region
$\Omega_0=\{x:\exists\,\xi\in T^*_x\Sigma,\ f_0(x,\xi)>0\}$
to be the interior of its closure, which must be diffeomorphic
to a closed ball. The fluid surface condition no longer applies. Fix a stationary Vlasov star of this type and
a common bound on the initial momentum support of the reference
star and its perturbations. Measure momenta by
$|\xi|_{g_\Sigma^{-1}}$ in each data set.

Use the length unit $L$ of \eqref{eq:cost} and the covector
$\eta=\xi/L$, so $|\eta|_{(L^{-2}g_\Sigma)^{-1}}=|\xi|_{g_\Sigma^{-1}}$.
Lift the spatial identification to the cotangent bundles to
compare the functions $(x,\eta)\mapsto f_0(x,L\eta)$. In
\eqref{eq:cost}, replace the two fluid norms by the $C^{k-1}$
norm of the difference between these functions over the
entire reference bundle. Divide this norm by $\|\bar f_0\|_\infty$. Use the dimensionless reference
metric and its connection for horizontal and vertical derivatives.

At any occupied event, the particle current $J$ determines a
bulk velocity even if no individual particle has that velocity.
In an orthonormal frame write the four-momentum as
$p=(\sqrt{1+|v|^2},v)$. Using the conventions of
Andr\'easson~\cite{Andreasson}, we define the current, stress
tensor, bulk velocity and rest-frame energy density of the
evolved distribution $f$ by
\[
 J^a=\int p^a f\,\frac{\dd^3v}{p^0},\qquad
 \Stress^{ab}=\int p^ap^b f\,\frac{\dd^3v}{p^0},\qquad
 V=\frac{J}{\sqrt{-g(J,J)}},\qquad \rho=\Stress(V,V).
\]
As a positive superposition of future-directed unit timelike
momenta, $J$ is future-directed and timelike. We take integral curves
of $V$ in the occupied region as candidates for material
representatives in the sense of Section~\ref{sec:visible}.
We retain the requirements of Definition~\ref{def:profile} on
the metric, the bulk fields and the trajectory. In place of the
fluid equation of state we impose the kinetic conditions below
along the same subsequence.

Vlasov transport preserves $f$ along characteristics. In particular,
$0\le f\le F$, where $F=\|f_0\|_\infty>0$.
At large momenta, the particle energy contributes one power of
momentum to the energy density and the volume element $\dd^3v$
contributes three. This suggests the momentum unit
$L_j=(E_j/F)^{1/4}$ at a base point of energy density $E_j$.
Andr\'easson~\cite[Section~3.6]{Andreasson} discusses the
role of large momenta in self-similar collapse.
Choose $g_j$-orthonormal tetrads $e_{a,j}$ converging in
$C^1_{\loc}$ to the standard tetrad. Measure spatial momenta in
the corresponding physical tetrads $D_j^{-1}\dd F_j(e_{a,j})$
and require
\[
 f_j(z,q)=F^{-1} f(F_j(z),L_j q)\longrightarrow f_*(z,q)
 \quad\text{in } C^1_{\loc}(\OO\times(\RR^3\setminus\{0\})).
\]
Here $z$ denotes a spacetime point in the rescaled chart and
$q$ the scaled spatial momentum. Set
$P_j=(\sqrt{L_j^{-2}+|q|^2},q)$. Since $p=L_jP_j$ and
$\dd^3v/p^0=L_j^2\,\dd^3q/P_j^0$, the tetrad components satisfy
\[
 \frac{\Stress^{ab}}{E_j}=\int P_j^a P_j^b f_j\,\frac{\dd^3q}{P_j^0},
 \qquad
 \frac{J^a}{F L_j^3}=\int P_j^a f_j\,\frac{\dd^3q}{P_j^0}.
\]
Since $L_j\to\infty$, the limiting momentum is $(|q|,q)$.
To control the tails of both integrals, we require that for
each $K\Subset\OO$,
\[
 \lim_{R\to\infty}\ \sup_{j,\,z\in K}
 \int_{|q|>R}(1+|q|)f_j(z,q)\,\dd^3q=0 ,
\]
where we take the supremum only over indices $j$ large enough
that $K\subset\OO_j$. Since $0\le f_j\le1$, the current integrand
near $q=0$ is bounded by a constant and the stress integrand by
$C(L_j^{-1}+|q|)$. Together with local convergence away from
zero momentum, these bounds give locally uniform convergence of
the rescaled moments to the massless moments $J_*,\Stress_*$.
In particular, $\Stress_*(V_*,V_*)=Z>0$. Thus at each event
$f_*$ is positive on an open set of nonzero momenta. Since
these momenta do not all point in the same direction, the
strict form of the triangle inequality gives
\[
 \left|\int\widehat q f_*\,\dd^3q\right|
   <\int f_*\,\dd^3q,\qquad \widehat q=q/|q|.
\]
It follows that $J_*$ is future-directed and timelike. Passing to the limit
in the normalized current gives $V_*=J_*/\sqrt{-\mink(J_*,J_*)}$.
The moment bounds give locally uniform convergence of the fields.
Convergence of $V_j$ and $Z_j$ in $C^1_{\loc}$ is a separate
assumption.

Write $\Gamma^i{}_{ab,j}$ for the spatial components of
$\nabla^{g_j}_{e_{a,j}}e_{b,j}$ in the rescaled tetrad.
The physical tetrad has connection coefficients
$D_j^{-1}\Gamma^i{}_{ab,j}$, since $D_j$ is constant in the chart.
Substituting $v=L_jq$ into the transport equation for $f/F$ and
dividing by $L_j/D_j$ gives
\[
 P_j^a e_{a,j}(f_j)
   -\Gamma^i{}_{ab,j}P_j^a P_j^b\,\partial_{q^i}f_j=0 .
\]
Here $e_{a,j}$ differentiates at fixed $q$. The rescaled
coefficients $\Gamma^i{}_{ab,j}$ tend to zero by $C^1_{\loc}$
convergence of the metric and tetrad. For $z=(t,\bx)$ and $q\ne0$,
we pass to the limit and divide by $|q|$ to obtain
\[
 (\partial_t+\widehat q\cdot\nabla_{\bx})f_*=0 .
\]

Fix $k\ge4$, an initial momentum bound and a marked stationary
Vlasov star satisfying this bound. Is there a neighborhood of
the star in the class of data above such that every visible
curvature endpoint in every maximal globally hyperbolic classical
development of these nearby data admits a material representative
with this profile property?

\subsection{Incoming energy in free transport}

Consider the limiting transport equation on the full open cone
$t+|\bx|<1$. A particle reaching $\bx=0$ at a time $0<t<1$
starts at $\bx=-t\widehat q$ at time zero. As $t\uparrow1$,
these starting points approach the rim $|\bx|=1$. Estimates on
compact subsets of the cone give no uniform control there.

Choose a smooth function $0\le\chi\le1$ with compact support in
$(0,\infty)$ and $\int |q|\,\chi(|q|)\,\dd^3q=1$. For $0<\beta<2$,
$|\bx|<1-t$ and $q\ne0$, set
\[
 f_*(t,\bx,q)=\chi\!\left(|q|(1-t+\widehat q\cdot\bx)^{\beta/4}\right).
\]
Both $q$ and $1-t+\widehat q\cdot\bx$ are constant along each
ray, so the distribution solves the transport equation. The
second quantity stays uniformly positive on compact subsets of
the cone, so the momentum support is locally bounded. Every
direction contributes to the current, which is therefore timelike.
At the center, isotropy forces the spatial current to vanish.
Using $|q|(1-t)^{\beta/4}$ as the radial momentum variable then
gives $Z(t,0)=(1-t)^{-\beta}$. The integral curve of $V_*$ through
the origin is $X(\sigma)=(\sigma,0)$, with $Z(X(0))=1$ and
$Z(X(\sigma))\to\infty$ as $\sigma\uparrow1$.

Arbitrarily large momenta are already present near the rim at
$t=0$, yet the total energy on the open base ball is finite.
At each point of this ball, use
$|q|(1+\omega\cdot\bx)^{\beta/4}$ as the radial momentum variable
in the direction $\omega=\widehat q$. The energy density per
unit solid angle is then $(1+\omega\cdot\bx)^{-\beta}/(4\pi)$. Slicing
the ball by the planes $\omega\cdot\bx=z$ and integrating over
directions yields
\[
 \int_{|\bx|<1}\Stress_*^{00}(0,\bx)\,\dd^3\bx
 =\pi\int_{-1}^{1}(1-z^2)(1+z)^{-\beta}\,\dd z .
\]
The cross-sectional area vanishes linearly at $z=-1$, so this
integral is finite precisely for $\beta<2$.

Could a nearly null current alone make the rest-frame energy
density diverge? For a general limiting distribution with timelike
current, write $J_*=J_*^0(1,u)$ and
$V_*=\gamma_u(1,u)$, where $\gamma_u^2=(1-|u|^2)^{-1}$.
Suppose $0\le f_*\le1$ and the momentum support lies in
$|q|\le M$. Using
$0\le1-u\cdot\widehat q\le2$ and
$\int\widehat q f_*\,\dd^3q=J_*^0u$, we obtain
\[
 \begin{aligned}
 Z&=\gamma_u^2\int |q|(1-u\cdot\widehat q)^2 f_*\,\dd^3q\\
  &\le 2M\gamma_u^2\int(1-u\cdot\widehat q) f_*\,\dd^3q
   =2M J_*^0\le \tfrac{8\pi}{3}M^4 .
 \end{aligned}
\]
The factor $1-|u|^2$ from the angular integral cancels the
square of the Lorentz factor. The last inequality uses
$0\le f_*\le1$. The bound remains uniform as $|u|\to1$.

Every characteristic reaching the center at $t\in(0,1)$ remains
inside the cone when traced back to time zero. A uniform bound
on the momentum support of $f_*(0,\bx,\cdot)$ for $|\bx|<1$
would therefore rule out this blowup. Like the waves in
Section~\ref{sec:autonomy}, the free transport solution retains
information about the initial data arbitrarily close to the rim.
Whether a collapsing Einstein--Vlasov star can produce this
solution of the limiting transport equation remains open.

\end{document}